\documentclass[11pt,letterpaper]{article}
\usepackage[margin=1in]{geometry}
\usepackage[T1]{fontenc}
\usepackage{lmodern}
\usepackage{amsmath,amssymb,amsthm,mathtools}
\usepackage{microtype,xcolor,booktabs,array}
\usepackage{enumitem}
\usepackage[font=small,labelfont=bf,skip=6pt]{caption}
\usepackage{tikz}
\usetikzlibrary{arrows.meta,positioning,calc,fit,backgrounds,decorations.pathreplacing,patterns}
\usepackage{pgfplots}
\pgfplotsset{compat=1.18}
\definecolor{ink}{RGB}{14,68,86}
\definecolor{figblue}{RGB}{0,90,156}
\definecolor{figorange}{RGB}{196,78,0}
\definecolor{figgrey}{RGB}{107,107,107}
\makeatletter
\def\@part[#1]#2{%
  \refstepcounter{part}%
  \addcontentsline{toc}{part}{\thepart\texorpdfstring{\enspace---\enspace}{ \textemdash\ }#1}%
  {\parindent\z@\raggedright\interlinepenalty\@M\normalfont
   \Large\bfseries\partname\nobreakspace\thepart\enspace---\enspace #2\par}%
  \nobreak\vskip 1.5ex\@afterheading}
\renewcommand\part{\par\addvspace{3.5ex}\@afterindentfalse\secdef\@part\@spart}
\makeatother
\usepackage[hypertexnames=false,colorlinks,linkcolor=ink,urlcolor=ink,citecolor=ink,
 pdftitle={Explicit List-Recoverable Codes with Nearly Optimal List Size},
 pdfauthor={Fernando Granha Jeronimo}]{hyperref}
\usepackage{thmtools,thm-restate}
\newtheorem{theorem}{Theorem}[section]
\newtheorem{lemma}[theorem]{Lemma}
\newtheorem{corollary}[theorem]{Corollary}
\newtheorem{proposition}[theorem]{Proposition}
\theoremstyle{definition}
\newtheorem{definition}[theorem]{Definition}
\newtheorem{construction}[theorem]{Construction}
\theoremstyle{remark}
\newtheorem{remark}[theorem]{Remark}

\newcommand{\E}{\mathbb E}
\newcommand{\F}{\mathbb F}
\newcommand{\rk}{\operatorname{rk}}
\newcommand{\ag}{\operatorname{agr}}
\newcommand{\spn}{\operatorname{span}}
\newcommand{\KK}{\mathbb K}      
\newcommand{\TT}{\mathsf T}      
\newcommand{\AP}{\mathcal A}     
\newcommand{\arxiv}[1]{\href{https://arxiv.org/abs/#1}{arXiv:#1}}
\newcommand{\eccc}[2]{\href{https://eccc.weizmann.ac.il/report/20#1/#2/}{ECCC TR#1-#2}}
\newcommand{\question}[1]{\begin{center}\begin{minipage}{0.88\textwidth}\centering\itshape #1\end{minipage}\end{center}}
\allowdisplaybreaks[1]
\setlist{itemsep=2pt,topsep=4pt}

\title{Explicit List-Recoverable Codes with Nearly Optimal List Size \\ at Capacity}
\author{Fernando Granha Jeronimo\thanks{Department of Computer Science,
University of Illinois at Urbana-Champaign.
Email: \texttt{granha@illinois.edu}}}
\date{December 2026}

\begin{document}
\pagenumbering{gobble}
\maketitle

\begin{abstract}
We construct explicit capacity-achieving list-recoverable codes with
nearly optimal output list size. For $0<R<R+\varepsilon\le1$ and input
list size $\ell\ge1$, our codes have rate at least $R$ and are list
recoverable from agreement $R+\varepsilon$ with output list size
$\widetilde O(\ell/\varepsilon)$. At fixed rate this matches the
generalized Singleton lower bound $\Omega(\ell/\varepsilon)$ up to a single
logarithm in $1/\varepsilon$. The alphabet has size
$(\ell+1)^{\widetilde O(1/\varepsilon^3)}$, polynomial in $\ell$
for a fixed gap, which answers a question of Li and Shagrithaya.
Construction, encoding and list recovery take deterministic near-linear
time (in the block length) for fixed parameters.
\end{abstract}

\clearpage

\pagenumbering{roman}

\setcounter{tocdepth}{2}
\begingroup
\footnotesize
\makeatletter
\renewcommand*\contentsname{Table of Contents}
\renewcommand*\l@section[2]{%
  \addvspace{2pt}%
  \@dottedtocline{1}{0em}{2em}{\bfseries #1}{#2}}
\renewcommand*\l@subsection{\@dottedtocline{2}{2em}{2.8em}}
\renewcommand*\l@part[2]{\addvspace{7pt}\noindent{\bfseries Part #1}\par\nobreak}
\renewcommand*\@dotsep{2.5}
\makeatother
\tableofcontents
\endgroup
\clearpage

\pagenumbering{arabic}

\section{Introduction}\label{sec:intro}

A code $\mathcal C\subseteq\Sigma^n$ is \emph{$(\rho,\ell,L)$-list
recoverable} if, whenever each position $i$ is given a list
$S_i\subseteq\Sigma$ of at most $\ell$ candidate symbols, at most $L$
codewords $c$ satisfy $c_i\in S_i$ for at least a $1-\rho$ fraction of the
positions. The fraction of such positions is the \emph{agreement} of $c$
with the lists, $\ell$ is the \emph{input list size} and $L$ is the
\emph{output list size}. The case $\ell=1$ is list decoding. List recovery
is the form of decoding that composes: it is what an outer code needs when
an inner decoder hands it several candidates per position, and it has found
applications in complexity theory, compressed sensing, streaming algorithms
and cryptography; see~\cite{BCPZ,KRZ} for recent accounts and~\cite{DW} for
heavy hitters.

A code of rate $R$ cannot be list recovered with small lists from agreement
below $R$, and over a large enough alphabet agreement $R+\varepsilon$
suffices for every $\varepsilon>0$. A central quantitative question is how
small the output list size can be as a function of \emph{both} $\ell$ and
the gap $\varepsilon$ to capacity. Two benchmarks frame the answer. Over an
alphabet of size $(\ell+1)^{O(1/\varepsilon)}$, uniformly random codes
achieve $L=O(\ell/\varepsilon)$ with high probability (see~\cite{LS} and
Proposition~\ref{prop:random}). In the other direction, the generalized
Singleton bound of Brakensiek, Chen, Putterman and
Zhang~\cite[Theorem~3.2]{BCPZ} gives, asymptotically in the block length,
for fixed $0<R<1$ and sufficiently small $\varepsilon>0$,
\begin{equation}\label{eq:list-singleton}
 L=\Omega(\ell/\varepsilon),
\end{equation}
where the implicit constant may depend on $R$. This bound constrains all
codes, not just linear ones, and it does not arise from a restriction on
the alphabet size. The random-code order is therefore optimal, and the goal
is to attain it explicitly, over a small alphabet and with fast algorithms.

\paragraph{The linearity barrier.}
Explicit codes have a harder time. Folded Reed--Solomon codes, the first
explicit codes to reach capacity~\cite{GR}, are linear over their base
field, as are most of the algebraic and expander-based constructions that
followed, and a long line of work has determined what such codes can do.
Kopparty, Ron-Zewi, Saraf and Wootters~\cite{KRSW} showed that the output
lists of folded Reed--Solomon and multiplicity codes have constant size,
independent of the length. For $\ell\ge2$, Brakensiek, Chen, Dhar and
Zhang~\cite[Theorem~1.5]{BCDZ} obtained the bound
$(\ell/(R+\varepsilon))^{O(1+R/\varepsilon)}$ for random linear codes,
random Reed--Solomon codes and explicit folded Reed--Solomon and multiplicity
codes. Building on Chen and Zhang~\cite{CZ}, Li and
Shagrithaya~\cite[Theorem~5.1]{LS} proved that every linear code needs
$L\ge\ell^{\Omega(R/\varepsilon)}$ (see also~\cite[Fact~1.4]{BCPZ} for
additive codes). At fixed positive rate the exponents match up to constant
factors for small gaps. For each sufficiently small fixed gap this gives
a polynomial separation in $\ell$ from random codes. The lower bounds
of~\cite{LS,BCPZ} also explain why certain high-rate AEL architectures
limit the output list size.

\paragraph{Envelopes and pruning.}
The known route to nonlinear codes goes back to
Guruswami~\cite{Gur11}. Algebraic list decoders do not find the candidate
messages one at a time. They first find an \emph{envelope}, a
low-complexity object that contains all of them; here it is an affine space
of bounded dimension~\cite{Gur11,GW}. The same structure is available
for every code with the subspace-design property of Guruswami and
Xing~\cite{GX,GK}: the messages of all codewords that agree well with given
lists span a space of bounded dimension $r$. The candidates are then
\emph{pruned} from the envelope. If the message set is
restricted in advance to a set $A$ that meets every such space in at most
$c$ points, then at most $c$ candidates survive. Sets with this property are
called \emph{subspace evasive}. They were first studied by Pudl\'ak and
R\"odl~\cite{PR} in connection with Ramsey graphs and were introduced to
coding theory in~\cite{Gur11}. If $A$ has size at least $q^{(1-\eta)k}$
in a $k$-dimensional message space over $\F_q$, this restriction gives
list size at most $c$ and retains at least a $1-\eta$ fraction of the rate.

This program was carried out very recently by Brakensiek, Chen, Cheraghchi,
Goyal, Guruswami, Putterman and Zhang~\cite{B}. They constructed explicit
subspace-evasive sets whose intersection bound is within a logarithmic
factor of that of random sets, and obtained the first explicit
capacity-achieving codes whose output list size is polynomial in $\ell$
and $1/\varepsilon$. Their expander construction~\cite[Theorem~33]{B}
gives output list size $O((\ell/\varepsilon^2)\log(\ell/\varepsilon))$ over
a doubly exponential alphabet; their folded Reed--Solomon subcode
construction~\cite[Theorem~37]{B} gives the same list-size bound over
an alphabet that grows with the block length; and their algebraic-geometry
construction~\cite[Theorem~35]{B} gives polynomial output list size over an
alphabet of size $(\ell/\varepsilon)^{O(\ell/\varepsilon^2)}$.

These results overcome the linearity barrier, and their list size is within
a factor of order $(1/\varepsilon)\log(\ell/\varepsilon)$ of the random-code
bound. In the same paper the authors also announce an explicit evasive set
with the optimal order of intersection, $O(r/\eta)$, whose proof is to
appear separately~\cite[pp.~19--20]{B}.

\paragraph{The pruning barrier.}
With evasive sets of the optimal order, pruning gives list size
$O(\ell/\varepsilon^2)$, and there the approach stops. The bound is a
product of two factors:
\begin{equation}\label{eq:pruning}
 L\ \le\ \underbrace{O(\ell/\varepsilon)}_{\text{dimension of the envelope}}
 \ \times\ \underbrace{O(1/\eta)}_{\text{points per dimension}}
 \ =\ O(\ell/\varepsilon^2)\qquad\text{for }\eta=\Theta(\varepsilon).
\end{equation}
The envelope has dimension of order $\ell/\varepsilon$
(see Lemma~\ref{lem:hits}), and an evasive set of density exponent
$\eta=\Theta(\varepsilon)$, which is all that the rate allows, has of order
$1/\eta$ points per dimension, even when it matches the bound of random
sets exactly; by the converse in Appendix~\ref{sec:converse}, the leading term
of that bound cannot be improved. This compares guaranteed upper bounds; it is not a
lower bound for every code obtained by pruning. But reaching nearly linear
dependence on $1/\varepsilon$ calls for a different use of evasion.

\paragraph{The question.}
Li and Shagrithaya~\cite[Section~6, question~2]{LS} ask for more: output
list size $O_{\varepsilon}(\ell)$ at agreement $R+\varepsilon$, over an
alphabet of size polynomial in $\ell$ (for fixed rate and gap). The
random-code benchmark and the universal lower
bound~\eqref{eq:list-singleton} suggest a sharper quantitative question,
which is the focus of this paper:

\question{Can we explicitly construct rate-$R$ codes that are list
recoverable from agreement $R+\varepsilon$ with nearly optimal output
list size $\widetilde O(\ell/\varepsilon)$, simultaneously over an alphabet
of size polynomial in $\ell$ for fixed $R$ and $\varepsilon$?}

We answer this question affirmatively.

\subsection{Main result}\label{sec:intro-lr}

\begin{theorem}[Nearly optimal list size and polynomial alphabet]\label{thm:main}
Let $0<R<R+\varepsilon\le1$ and let $\ell\ge1$ be an integer.
For all sufficiently large $n$ there is an explicit code
$\mathcal C\subseteq\Sigma^n$ of rate at least $R$ that is
$(1-R-\varepsilon,\ell,L)$-list recoverable with
\[
    L=O\left(\frac{\ell}{\varepsilon}\log\frac{2}{\varepsilon}\right)
    \qquad\text{and}\qquad
    |\Sigma|\le(\ell+1)^{O(\varepsilon^{-3}\log^2(2/\varepsilon))}.
\]
The constants in these bounds are absolute. The code can be constructed,
encoded and list recovered deterministically in time
$\widetilde O_{R,\varepsilon,\ell}(n)$.
\end{theorem}

Thus $L=\widetilde O(\ell/\varepsilon)$ and
$|\Sigma|\le(\ell+1)^{\widetilde O(1/\varepsilon^3)}$. Here and below, the
soft notation hides only a factor $O(\log(2/\varepsilon))$ in the list size
and a factor $O(\log^2(2/\varepsilon))$ in the alphabet exponent, and no
dependence on $\ell$. The rate of a code $\mathcal C\subseteq\Sigma^n$ is
$n^{-1}\log_{|\Sigma|}|\mathcal C|$, and in running-time bounds
$\widetilde O(n)$ hides polylogarithmic factors in the length for fixed
parameters. Theorem~\ref{thm:main-refined} in
Section~\ref{sec:construction} is a refined form of the theorem, which
records how both bounds depend on the rate.

\paragraph{The list size.}
At fixed $0<R<1$, the generalized Singleton bound
\eqref{eq:list-singleton} requires $L=\Omega_R(\ell/\varepsilon)$ for
small gaps, uniformly over $\ell\ge1$. Theorem~\ref{thm:main} attains
this order up to the factor $O(\log(2/\varepsilon))$, with linear
dependence on $\ell$, so the exponent of $1/\varepsilon$ in the list size
is $1+o(1)$ as $\varepsilon\to0$. For comparison, the bounds
of~\cite[Theorems~33 and~37]{B} are
$O((\ell/\varepsilon^2)\log(\ell/\varepsilon))$, and the pruning
bound~\eqref{eq:pruning} is $O(\ell/\varepsilon^2)$. When
$R=O(\varepsilon)$ the logarithmic overhead disappears: the list size is
$O(\ell/\varepsilon)$ (Corollary~\ref{cor:ends}).

\paragraph{The alphabet.}
The alphabet is polynomial in $\ell$ at a fixed gap. Together with the
linear dependence of the list size on $\ell$, this answers the question
of~\cite[Section~6]{LS}. At a fixed interior rate, unlike the list size,
the alphabet exponent remains separated from the random-code guarantee by
more than logarithmic factors in the inverse gap;
Section~\ref{sec:overview-params} identifies the step of the proof that is
responsible. Near the two ends of the rate range the alphabet is much
smaller (Corollary~\ref{cor:ends}): it is
$(2\ell/\varepsilon)^{O(\log(2/\varepsilon))}$ when $R=O(\varepsilon)$ and
$(\ell+1)^{O(\varepsilon^{-1}\log^3(2/\varepsilon))}$ when
$1-R=O(\varepsilon)$. In both regimes the exponent is within
polylogarithmic factors in $1/\varepsilon$ of what every code needs: for
$\ell\ge2$ and bounded $L$, every code of rate at least $R$ that is
$(1-R-\varepsilon,\ell,L)$-list recoverable satisfies
$\log|\Sigma|\ge((R+\varepsilon)/\varepsilon)\log\ell-o(1)$ as $n\to\infty$
(Proposition~\ref{prop:alphabet-lower}). Table~\ref{tab:lr} compares both
parameters with earlier results at fixed positive $R$.

\paragraph{Running time and scope.}
The near-linear running time is for fixed parameters, and its dependence
on them is far from practical: the construction has very large thresholds
and parameter-dependent costs, including exhaustive searches for encoders
of constant size. In particular the running time is not uniform in $\ell$,
and the goal of Doron and Wootters~\cite[Goal~1]{DW}, who ask in the
zero-error setting for $O(n)$ encoding and $O(n\ell)$ recovery with linear
output size, remains open. Some earlier bounds, including the one for
random codes (Proposition~\ref{prop:random}), hold in the stronger
\emph{average-radius} sense, in which every $L+1$ distinct codewords have
mean agreement below $1-\rho$. We do not claim our bound in that sense.

\begin{table}[tbp]
\centering\small
\begin{tabular}{@{}lll@{}}
\toprule
Source & Output list size & Alphabet size\\
\midrule
Singleton bound~\cite{BCPZ} (lower bound) & $\Omega(\ell/\varepsilon)$ & any\\
Random codes & $O(\ell/\varepsilon)$ & $(\ell+1)^{O(1/\varepsilon)}$\\
Linear codes~\cite{LS,BCPZ} (lower bound) & $\ell^{\Omega(R/\varepsilon)}$ & any\\
Folded Reed--Solomon~\cite{BCDZ} &
 $(\ell/(R+\varepsilon))^{O(1+R/\varepsilon)}$ & grows with $n$\\
\cite[Theorem~33]{B} (expanders) &
 $O((\ell/\varepsilon^2)\log(\ell/\varepsilon))$ & $\exp\exp(O(\ell^2/\varepsilon^2))$\\
\cite[Theorem~37]{B} (folded RS) &
 $O((\ell/\varepsilon^2)\log(\ell/\varepsilon))$ & $(n\ell/\varepsilon^2)^{O(\ell/\varepsilon^2)}$\\
\cite[Theorem~35]{B} (AG codes) & $\operatorname{poly}(\ell/\varepsilon)$ &
 $(\ell/\varepsilon)^{O(\ell/\varepsilon^2)}$\\
\midrule
Theorem~\ref{thm:main} & $\widetilde O(\ell/\varepsilon)$ & $(\ell+1)^{\widetilde O(1/\varepsilon^3)}$\\
\bottomrule
\end{tabular}
\caption{List recovery at rate $R$ from agreement $R+\varepsilon$ with input
lists of size $\ell\ge2$, for fixed positive $R$ and small gaps. In the last
row the soft notation hides $O(\log(2/\varepsilon))$ in the list size and
$O(\log^2(2/\varepsilon))$ in the alphabet exponent. The random-code row is
probabilistic. The random-code and folded Reed--Solomon bounds hold even in
average radius; for the folding that this requires
see~\cite[Remark~4.8]{BCDZ}.}
\label{tab:lr}
\end{table}

\subsection{From pruning to separation}\label{sec:intro-idea}

Pruning bounds the number of candidates from above, by the size of the
intersection of the envelope with the restricted message set. We use the
restriction differently: it guarantees that every small set of distinct
messages spans a flat of dimension proportional to its size
(Lemma~\ref{lem:rank-density}). The following lemma converts this rank
into distinct values under linear maps. Say that linear maps
$\Psi_1,\ldots,\Psi_m$ have \emph{loss at most $\alpha$} on a vector space
$V$ if $\E_y\dim(U\cap\ker\Psi_y)\le\alpha\dim U$ for every subspace
$U\le V$, where $y$ is uniform in $[m]$. This is the inequality that
defines subspace designs.

\begin{lemma}[Separation; informal version of Lemma~\ref{lem:separation}]\label{lem:separation-informal}
Let $0<g\le1$, and let $T$ be a finite set of vectors such that every
subset $S\subseteq T$ spans an affine flat of dimension at least
$g(|S|-1)$. If linear maps $\Psi_1,\ldots,\Psi_m$ have loss at most
$c/\log(2/g)$ on the span of the differences of the elements of $T$, where
$c>0$ is a small absolute constant, then $\Psi_y$ takes at least
$\frac78|T|$ distinct values on $T$, on average over $y$.
\end{lemma}

In the construction we group the packets of an outer code into overlapping
\emph{clouds} and send to each cloud one linear combination of the rows of
each of its packets. The resulting \emph{labels} of the clouds are linear
maps of small loss, so by the lemma they take almost as many distinct
values on a set of messages as the set has elements. This is a lower bound
on the number of distinct labels, obtained before any received lists are
specified, rather than an upper bound on the number of candidate messages.
A second, short encoder then tests the labels of the clouds. For arbitrary
lists, fewer than $J=\widetilde O(\ell/\varepsilon)$ labels pass the test
at any one cloud, while the label of a codeword of agreement
$R+\varepsilon$ passes at all but a small fraction of the clouds. If $2J$
codewords had this agreement, more than $J$ distinct labels would pass at
some cloud. The extra factor of $1/\varepsilon$ in the pruning
bound~\eqref{eq:pruning} is thus replaced by a single logarithm, which is
the price of making the loss of the labels as small as the lemma requires.
Section~\ref{sec:overview} explains the argument.

\subsection{The evasive message set}\label{sec:intro-evasive}

The codes of Theorem~\ref{thm:main} restrict their messages to a binary
evasive set of the optimal order, with suitable encoding and membership
algorithms. Brakensiek et al.~\cite[pp.~19--20]{B} announced an explicit
construction of subspace-evasive sets attaining the optimal order
$O(r/\eta)$, found by GPT-6, with the construction and proof to appear
separately. To our knowledge, theirs is the first announcement of such a
construction, answering~\cite[Question~1]{B}. Their announcement precedes
the present work, and we do not claim priority for attaining this order.

To make the paper self-contained, Appendix~\ref{sec:graph} supplies a
construction with the properties that we need, summarized in
Lemma~\ref{lem:evasive-ingredient}. Since the details of the announced
construction are not yet available, we do not know how the two
constructions or their proofs are related.

Appendix~\ref{sec:graph} proves more than the order. The image of its
injection has at most $1+\lfloor(r-1)/\eta\rfloor$ points on every linear
subspace of dimension $r$, which is the bound that random sets with
deletions achieve (Theorem~\ref{thm:ses} and
Section~\ref{sec:evasion-context}), and Appendix~\ref{sec:converse} shows
that its leading term $r/\eta$ is optimal as $r\to\infty$ with
$\log(1/\eta)=o(r)$, for $N$ sufficiently large for each $r,\eta$
(Corollary~\ref{cor:asymptotic}). Our list-recovery results need neither
refinement: they use only the order of the bound
(Lemma~\ref{lem:rank-density} and the discussion after it).

\subsection{Further results}\label{sec:intro-further}

Part~\ref{part:further} contains two further results that arose from the
work on the proof of Theorem~\ref{thm:main}. Each is stated so that it can
be used on its own, and neither is needed for the theorem.

\paragraph{A grouping theorem.}
The first is an explicit way to group coordinates so that a weak,
hereditary form of distinguishability between objects becomes near-perfect
distinguishability of the joint labels of the groups. It describes what
grouping whole packets can do in our framework.

\begin{theorem}[Grouping into clouds; informal version of Theorem~\ref{thm:clouds}]\label{thm:clouds-informal}
For all $0<\delta,\kappa<1$ there is an explicit family of groups of
coordinates, called \emph{clouds}, in which every coordinate lies in
$O(\kappa^{-1}\log^2(2/\delta))$ clouds, with the following property. Let
$M\ge1$, and let every coordinate assign a label to each of $M$ objects.
If every nonempty set $T$ of objects receives on average at least
$1+\delta(|T|-1)$ distinct labels at a coordinate, then the tuples of
labels that the objects receive at the coordinates of a cloud take, on
average over the clouds, at least $(1-\kappa)M$ distinct values.
\end{theorem}

The number of clouds per coordinate does not depend on $M$ or on the
labels, and it is optimal up to a constant factor for small $\delta$ and
$\kappa$ (Proposition~\ref{prop:cloud-lower}). Its squared logarithm is
the reason why our construction sends projections of the packets to the
clouds instead (Section~\ref{sec:overview-separation}).

\paragraph{Binary subspace designs with packet width linear in the rank.}
The second result concerns subspace-design codes.
A linear encoder with coordinate maps $\varphi_1,\ldots,\varphi_n$ has
\emph{loss} $\beta$ through rank $r$ if
$\E_i\dim(W\cap\ker\varphi_i)\le\beta\dim W$ for every subspace $W$ of
messages of dimension at most $r$, where $i$ is uniform
(Definition~\ref{def:loss}). Codes of small loss are the subspace-design
codes of Guruswami and Xing~\cite{GX}. We construct such codes over the
binary field, with symbols that are \emph{packets} of bits.

\begin{restatable}[Explicit binary subspace designs]{theorem}{thmdesign}\label{thm:design}
Let $0<g<1/4$, $0<\rho<1-g$ and $r\ge1$. For all sufficiently large
lengths there is a binary linear code of rate at least $\rho$ and loss at
most $\rho+g$ through rank $r$, over packets of $O(r/g^3)$ bits.
Construction, encoding and inversion on the image take deterministic
near-linear time. If $\rho+2g\le1$, the same code supports deterministic
near-linear-time list recovery at agreement $\rho+2g$ from input lists of
size at most $gr/4$, and the qualifying messages span a space of dimension
less than $r$.
\end{restatable}

The dependence on the rank is optimal: the images of an $r$-dimensional
space of messages under the coordinate maps of such a code have mean
dimension at least $(1-\rho-g)r$, so its packets have at least
$(1-\rho-g)r$ bits. For comparison, the packet width in the construction
of Goyal, Guruswami and Hsieh~\cite[Theorem~1.1]{GGH} is
$q^{r^2}\operatorname{poly}(r,1/g)$ over $\F_q$. Liu~\cite{Liu} obtained
packet width linear in the rank using algebraic geometry codes, but with a
loss guarantee that approaches one as the rank grows at fixed field and
positive rate. Our construction achieves linear dependence on the rank
for fixed $g$ while attaining loss arbitrarily close to the rate, over the
binary field. A preliminary form of these designs has packets of
$O(r^3/g^4)$ bits or of any larger width
(Proposition~\ref{prop:wide}). The proof of Theorem~\ref{thm:main} does
not use these designs. It uses only their high-rate ingredient,
Lemma~\ref{lem:boost}, which is therefore placed in the preliminaries.

\subsection{Related work}\label{sec:related}

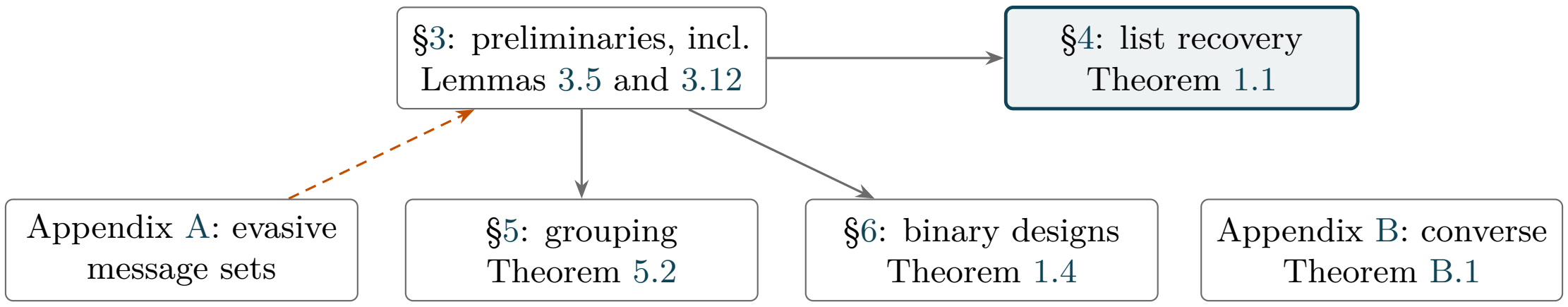
\begin{figure}[t]
\centering
\begin{tikzpicture}[font=\footnotesize, >={Stealth[length=5pt]},
  box/.style={draw=figgrey, rounded corners=2pt, align=center, inner sep=4pt,
              fill=white, minimum width=3.3cm, minimum height=0.95cm},
  main/.style={box, draw=ink, line width=0.9pt, fill=ink!7},
  dep/.style={->, semithick, draw=figgrey},
  weak/.style={->, semithick, draw=figorange, densely dashed}]
\node[box]  (prelim) at (3.75,0)    {\S\ref{sec:prelim}: preliminaries, incl.\\ Lemmas~\ref{lem:evasive-ingredient} and~\ref{lem:boost}};
\node[main] (main)   at (9.375,0)   {\S\ref{sec:construction}: list recovery\\ Theorem~\ref{thm:main}};
\node[box]  (ses)    at (0,-1.8)    {Appendix~\ref{sec:graph}: evasive\\ message sets};
\node[box]  (clouds) at (3.75,-1.8) {\S\ref{sec:clouds}: grouping\\ Theorem~\ref{thm:clouds}};
\node[box]  (design) at (7.5,-1.8)  {\S\ref{sec:design}: binary designs\\ Theorem~\ref{thm:design}};
\node[box]  (conv)   at (11.25,-1.8){Appendix~\ref{sec:converse}: converse\\ Theorem~\ref{thm:converse}};
\draw[dep]  (prelim) -- (main);
\draw[dep]  (prelim) -- (clouds);
\draw[dep]  (prelim) -- (design);
\draw[weak] (ses) -- (prelim);
\end{tikzpicture}
\caption{Dependencies. A solid arrow means that the results of one section
are used in another. Lemma~\ref{lem:evasive-ingredient} takes its evasive
message set from Appendix~\ref{sec:graph}; any explicit binary evasive set
of the optimal order with suitable encoding and membership algorithms could
be used instead (dashed arrow). Sections~\ref{sec:clouds}
and~\ref{sec:design} and Appendix~\ref{sec:converse} are not needed for
Theorem~\ref{thm:main}. Appendix~\ref{sec:fast} supplies the codes behind
Lemma~\ref{lem:boost}. Corollary~\ref{cor:asymptotic} also uses
Theorem~\ref{thm:ses}.}
\label{fig:deps}
\end{figure}

\paragraph{Subspace designs and expander-based codes.}
Subspace designs were introduced by Guruswami and Xing~\cite{GX} and
constructed explicitly by Guruswami and Kopparty~\cite{GK}. Brakensiek,
Chen, Dhar and Zhang~\cite{BCDZ} brought discrete Brascamp--Lieb
inequalities to list recovery. The redistribution technique of
Alon, Edmonds and Luby~\cite{AEL} is a standard way to obtain
capacity-achieving codes over constant-size alphabets with fast algorithms.
Jeronimo, Mittal, Srivastava
and Tulsiani~\cite{JMST} used it to construct explicit codes approaching the
generalized Singleton bound. Jeronimo and Shagrithaya~\cite{JS} gave a
construction attaining local properties of random linear codes. Brakensiek
et al.~\cite{BCDZdesign} derived local properties from subspace designs.
Goyal, Guruswami and Hsieh~\cite{GGH} constructed explicit subspace-design
codes over constant-size alphabets. Jeronimo and Shagrithaya~\cite{JSdesign}
also derived such codes from their framework for local coordinate-wise
linear properties. The binary design and recovery arguments, building
on~\cite{GGH}, are supplied in full in
Section~\ref{sec:design} and Appendix~\ref{sec:fast}. Our grouping is a graph-based
direct product in the sense of Alon, Bruck, Naor, Naor and
Roth~\cite{ABNNR}; see also Dinur, Harsha, Kaufman, Livni Navon and
Ta-Shma~\cite{DHKLT} for list decoding with double samplers. Kopparty et
al.~\cite[Theorem~6.3 and Appendix~E]{KRSW} split symbols into chunks to
separate inner length from output width in list recovery. In our
construction the primary encoder instead bounds the number of possibilities
for the rows of the packets as a function of their agreement, so that a
short auxiliary encoding of the labels of the clouds suffices, and the same auxiliary lists supply an
efficient decoder through the outer code.

\paragraph{Fast algorithms.}
Hemenway, Ron-Zewi and Wootters~\cite[Theorem~7.1]{HRW} gave
capacity-achieving codes with randomized $n^{1+o(1)}$-time list decoding.
Kopparty, Resch, Ron-Zewi, Saraf and Silas~\cite[Corollary~2]{KRRSS}
derandomized the tensor-code list-recovery method and obtained
capacity-achieving codes with deterministic $n^{1+o(1)}$-time list recovery.
For folded Reed--Solomon codes, Goyal, Harsha, Kumar and
Shankar~\cite{GHKSdec,GHKS} gave randomized near-linear-time algorithms
for list decoding and list recovery, and Ashvinkumar, Habib and
Srivastava~\cite{AHS} gave deterministic near-linear-time list decoding.
Srivastava and Tulsiani~\cite{STexp} obtained randomized near-linear-time
list recovery for expander-based codes. Goyal and Guruswami~\cite{GG}
give structure theorems and fast algorithms for subspace-design codes.
Appendix~\ref{sec:fast} adapts the linear-algebraic method of Guruswami
and Wang~\cite{GW} along these lines.

\paragraph{Subspace-evasive sets.}
Besides the constructions discussed in Appendix~\ref{sec:evasion-context},
Sudakov and Tomon~\cite{ST} reprove by the random algebraic method a result
of Dvir and Lovett on evasive sets of optimal size in fixed dimension, and
apply evasive sets to problems in combinatorial geometry. Lower bounds on
the intersections were proved by Ben-Aroya and
Shinkar~\cite[Theorem~1.3]{BS} and by Sudakov and
Tomon~\cite[Theorem~1.1]{ST}; they are listed in Table~\ref{tab:evasion}.
The construction proved in~\cite[Theorem~2]{B} composes
subspace-design codes with a local evasive set. Appendix~\ref{sec:graph}
provides an algebraic construction for the supporting ingredient, in the
tradition of~\cite{DL}.

\subsection{Organization}

The paper has two parts, and Figure~\ref{fig:deps} shows the dependencies.
Part~\ref{part:lr} proves Theorem~\ref{thm:main}:
Section~\ref{sec:overview} is the technical overview,
Section~\ref{sec:prelim} contains the preliminaries, and
Section~\ref{sec:construction} the construction and its analysis.
Part~\ref{part:further} contains two further results: the grouping of whole
packets (Section~\ref{sec:clouds}) and the binary subspace designs
(Section~\ref{sec:design}). Neither is needed for
Theorem~\ref{thm:main}. Appendix~\ref{sec:graph} proves the evasive-set
ingredient and gives its sharp intersection bounds;
Appendix~\ref{sec:converse} proves the asymptotic converse, which is not
needed for list recovery. These two appendices do not depend on
Sections~\ref{sec:construction}--\ref{sec:design}. The remaining
appendices contain the benchmarks and the fast recovery algorithms.

\part{List recovery via separation}\label{part:lr}

\section{Technical overview}\label{sec:overview}

This section explains the proof of Theorem~\ref{thm:main}.
Section~\ref{sec:overview-frame} derives the list bound from four steps.
Section~\ref{sec:overview-count} carries out the count behind the third
step and shows that the list size is governed by one ratio, the number of
clouds per row of a packet. Section~\ref{sec:overview-separation} explains
why whole packets make this ratio a squared logarithm and projected packets
a single one, and Section~\ref{sec:overview-params} traces the parameters
and describes the decoder. The formal development starts in
Section~\ref{sec:prelim} and does not depend on this overview.

\subsection{The framework: four steps}\label{sec:overview-frame}

\begin{figure}[t]
\centering
\begin{tikzpicture}[font=\footnotesize, >={Stealth[length=5pt]},
  blk/.style={draw=figgrey, rounded corners=2pt, align=center, inner sep=4pt, fill=white},
  enc/.style={draw=ink, line width=0.9pt, fill=ink!7, rounded corners=2pt, align=center, inner sep=5pt},
  pk/.style={draw=figgrey, minimum size=3mm, inner sep=0pt, fill=white},
  cld/.style={draw=figorange, line width=0.8pt, fill=figorange!12, rounded corners=5pt, inner sep=3pt, minimum width=1.2cm},
  note/.style={align=left},
  flow/.style={->, semithick, draw=figgrey}]
\def\px#1{2.1+0.45*#1}
\node[blk, text width=8.2cm] (msg) at (7.3,4.3)
  {message in a subspace-evasive set $A\subseteq\F_2^{N}$ (Lemma~\ref{lem:evasive-ingredient})};
\draw[flow] (msg.south) -- (7.3,2.98);
\node[note, anchor=west] at (7.45,3.45) {packet code (Lemma~\ref{lem:outer})};
\foreach \i in {0,...,23} {\node[pk] (p\i) at ({\px{\i}},2.7) {};}
\node[pk, fill=figblue!45] at (p4) {};
\node[note, anchor=west] at (12.75,2.7) {outer codeword:\\ $mF$ packets in $\F_q^{\tau\times k}$};
\node[cld] (y1) at (8.2,1.5) {cloud};
\node[cld] (y2) at (10.0,1.5) {cloud};
\node[cld] (y3) at (11.8,1.5) {cloud};
\foreach \a/\b in {12/y1,14/y1,15/y1,15/y2,18/y2,19/y2,20/y3,22/y3,23/y3}
  {\draw[figorange, thin] (p\a.south) -- (\b.north);}
\node[note, anchor=west] at (12.75,1.5) {one row per port,\\ each cloud has $B$ ports};
\node[enc] (c) at ({\px{4}},0.2) {primary encoder\\ $c\colon\F_q^k\to\F_q^{D}$};
\node[enc] (f) at (10.0,0.2) {auxiliary encoder\\ $f\colon(\F_q^k)^{B}\to[Q']^{D'}$};
\draw[flow] (p4.south) -- (c.north);
\node[note, anchor=west] at (4.1,1.5) {applied to every\\ row separately};
\draw[flow] (y1.south) -- (f.north west);
\draw[flow] (y2.south) -- (f.north);
\draw[flow] (y3.south) -- (f.north east);
\node[note, anchor=west] at (12.75,0.2) {applied to the\\ label of every cloud};
\foreach \i in {0,...,23} {
  \draw[draw=figblue, fill=figblue!22] ({\px{\i}-0.15},-2.05) rectangle ({\px{\i}+0.15},-1.45);
  \draw[draw=figorange, pattern=north east lines, pattern color=figorange] ({\px{\i}-0.15},-2.3) rectangle ({\px{\i}+0.15},-2.05);
}
\foreach \i in {1,6,13,21} {\draw[figblue, thin] (c.south) -- ({\px{\i}},-1.43);}
\foreach \i in {3,10,17,23} {\draw[figorange, thin, densely dashed] (f.south) -- ({\px{\i}},-1.43);}
\node[note, anchor=east, text=figblue] at (2.75,-0.6) {sampler $G_1$};
\node[note, anchor=west, text=figorange] at (11.6,-0.6) {sampler $G_2$};
\node[note, anchor=west] at (12.75,-1.87) {codeword: $n_0$ symbols\\ in $(\F_q^\tau)^{d}\times[Q']^{d'}$};
\node[note, anchor=east, text=figblue] at (1.8,-1.72) {$d$ primary};
\node[note, anchor=east, text=figorange] at (1.8,-2.2) {$d'$ auxiliary};
\end{tikzpicture}
\caption{The code of Theorem~\ref{thm:main}. A message from an evasive set
is encoded by the packet code into packets with $\tau$ rows. The primary
encoder $c$ acts on every row. Each orange edge from a packet to a cloud
carries one linear combination of the rows of the packet, and the
auxiliary encoder $f$ acts on all the rows that arrive at a cloud. Two
sampler graphs distribute the resulting entries over the same $n_0$
positions, so that every output symbol consists of $d$ primary entries and
$d'$ auxiliary entries. The auxiliary entries occupy a
$\Theta(\varepsilon/u)$ fraction of its width. Only a few edges are
drawn.}
\label{fig:architecture}
\end{figure}
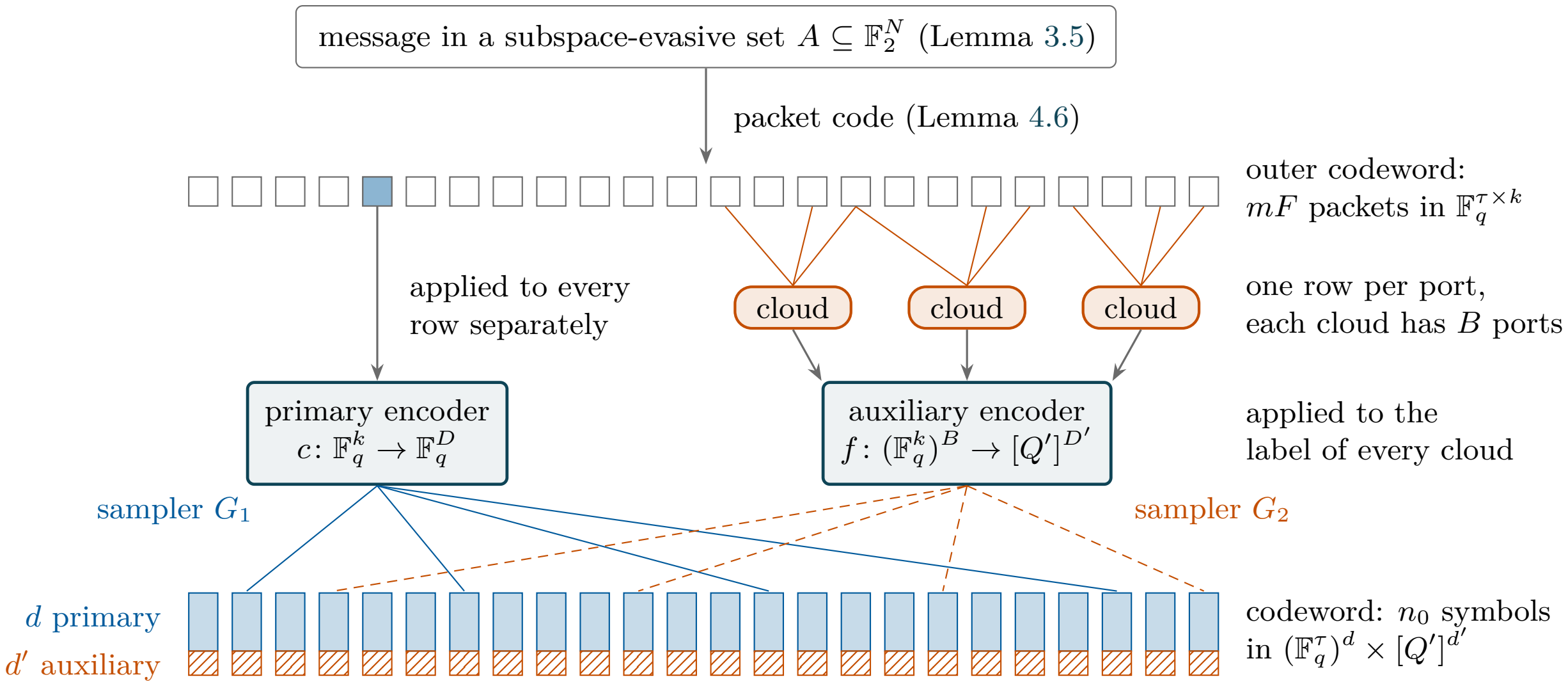

Fix the rate $R$, the gap $\varepsilon$ and the input list size $\ell$, and
write $u=R+\varepsilon$ and $g=\Theta(\varepsilon/u)$. The code has three
layers (Figure~\ref{fig:architecture}). An \emph{outer code} of rate
$1-O(g)$ encodes a message from a subspace-evasive set into packets. The
packets are grouped into overlapping \emph{clouds}, and every cloud
receives a \emph{label} computed from its packets. Two finite encoders
bring the rate down to $R$: a \emph{primary encoder} acts on single
packets, and a short \emph{auxiliary encoder} acts on the labels of the
clouds. The list bound follows from four steps.
\begin{enumerate}[label=(\arabic*)]
\item \emph{Evasion gives rank.} Every set of $M$ distinct messages of the
evasive set spans a flat of dimension at least $g(M-1)$
(Lemma~\ref{lem:rank-density}).
\item \emph{Rank gives distinct labels.} Any such set of $M$ messages has
at least $7M/8$ distinct labels at an average cloud. This is a property of
the outer code alone, established before any received lists are specified.
\item \emph{A local test admits few labels.} For arbitrary lists, fewer
than $J$ labels pass two tests at a cloud: the primary encodings of their
packets agree with the lists up to a small mean deficit, and the auxiliary
encoding of the label has agreement at least $u/2$ with the lists.
\item \emph{Qualifying codewords pass.} The label of a codeword of
agreement at least $u$ passes both tests at $7/8$ of the clouds, by
sampling.
\end{enumerate}
If $2J$ codewords qualified, steps (1), (2) and (4) would give a cloud
with at least $3J/2$ distinct labels that pass, contrary to step (3). Thus
the list size is less than $2J$.

Pruning uses evasion for a bound from above, on the number of candidates
in the envelope. Steps (1) and (2) use it for a bound from below, on the
number of distinct labels. Two quantities remain to be determined: the
threshold $J$ of step (3), and the number $s$ of clouds that a packet must
enter for step (2) to hold. They are linked, because $J$ grows in
proportion to $s$. The next two subsections treat them in turn.

\subsection{The count: what a label costs}\label{sec:overview-count}

A packet is a matrix $v_x\in\F_q^{\tau\times k}$ with $\tau$ rows. In the
simplest scheme $\tau=1$ and a cloud receives its packets whole. In general
the $i$th of the $s$ clouds through a packet $x$ receives one row, the
linear combination $h_{x,i}^{\mathsf T}v_x$ of the rows of $v_x$ with a
coefficient vector $h_{x,i}\in\F_q^\tau$, and the label of a cloud is the
tuple of the rows that it receives. There are $m$ clouds and
$n_{\rm out}=mF$ packets, so a cloud has $B=sF$ \emph{ports}, one for each
row that it receives.

The primary encoder is a linear map $c\colon\F_q^k\to\F_q^D$ that is
applied to every row of a packet, and a primary entry is a column of the
resulting $\tau\times D$ matrix. Under a coefficient vector $h_{x,i}$, a
list of such columns projects to a list of at most the same size for the
corresponding entry of $c(h_{x,i}^{\mathsf T}v_x)$. So every port inherits
lists for the encoding of its row. The auxiliary encoder $f$ is a random
function of the label of a cloud, with a short output over a second small
alphabet $[Q']$: its width is a $\theta=\Theta(g)$ fraction of the primary
width.

Now count in units of one encoded row. A union bound over the lists at the
$B=sF$ ports of a cloud costs about $2B\ell=2sF\ell$ units. The auxiliary
word of the cloud has width $\theta\tau F$ units, because there are $F$
packets of $\tau$ rows for every cloud and the auxiliary entries occupy a
$\theta$ fraction of the width. A label passes the auxiliary test only if
its random auxiliary word agrees with the lists on a $u/2$ fraction of the
positions, so every label that passes pays for a constant fraction of
$u\theta\tau F$ units. The union bound is beaten once the number of labels
exceeds a constant multiple of the ratio of these two costs, and
Lemma~\ref{lem:check} shows accordingly that fewer than
\[
              J=O\!\left(\frac{sF\ell}{u\theta\tau F}\right)
               =O\!\left(\frac{s\ell}{\tau\varepsilon}\right)
\]
labels pass the two tests of step (3); here $u\theta=\Theta(\varepsilon)$.
A cloud that receives whole packets pays for the lists of all $\tau$ rows
at every port, which amounts to $\tau=1$ in this bound. The list size is
therefore governed by a single ratio, the number $s/\tau$ of clouds per row
of a packet.

The count is over whole arrays of projected rows, which may be linearly
dependent (Lemma~\ref{lem:volume}). It also allows the primary agreement to
fall below its threshold $R+\varepsilon/2$ at some ports, and the deficits
are charged to the auxiliary encoder. This permits a smaller alphabet than
would be needed to make almost all local deficits vanish.

\subsection{Separation: from a squared logarithm to one}\label{sec:overview-separation}

It remains to carry out step (2), and to see how small the ratio $s/\tau$
can be made.

\paragraph{Whole packets.}
The simplest label of a cloud is the tuple of its packets, with $\tau=1$.
If the outer code is a subspace-design code, then by step (1) every set $T$
of its codewords has on average at least $1+\delta(|T|-1)$ distinct packets
at a coordinate, where $\delta=\Theta(g^2)$
(Lemma~\ref{lem:evasion-distinguish}). The grouping theorem
(Theorem~\ref{thm:clouds}) turns this weak, hereditary form of
distinguishability into step (2), for clouds defined by tuples of neighbors
in an expander, as soon as every packet lies in
$s=O(\log^2(2/\delta))=O(\log^2(2/g))$ clouds
(Corollary~\ref{cor:cloud-codes}). This route is valid, but with $\tau=1$
it leads to a list size with a squared logarithm. In the abstract problem
of that theorem, where the labels are arbitrary, no better grouping removes
it: the number of clouds per coordinate cannot be reduced by more than a
constant factor (Proposition~\ref{prop:cloud-lower}). The reason is that
the labels are adversarial and a coordinate inherits the collisions of
\emph{all} the clouds through it. Section~\ref{sec:clouds} proves these
statements. They are not used in the proof of Theorem~\ref{thm:main}.

\paragraph{Projected packets.}
To save a logarithm we do not reduce $s$, which remains of order
$\log^2(2/g)$. Instead a packet has $\tau=\Theta(\log(2/g))$ rows and a
cloud receives less than a whole packet, one row per port, so that
$s/\tau=O(\log(2/g))$. The coefficient vectors $h_{x,i}\in\F_q^\tau$ are
part of the graph: the coordinates at a center of an expander are all
ordered $s$-tuples of incident edges and coefficient vectors.

In the abstract grouping problem the labels are arbitrary. Here they are
linear in the message, and we show that they have loss at
most $\alpha=\Theta(1/\log(2/g))$ through rank $M$, in the sense of
subspace designs (Lemma~\ref{lem:outer}). For this, take a violating space
of minimum dimension and look at its kernels $K_y$ at the clouds. At a
packet, the conditions imposed by these kernels have the form
$h_{x,i}\otimes K_{y_i}$. A rank estimate for sums of independent random
tensor products (Lemma~\ref{lem:tensor}) shows that $s=\Theta(\tau/\alpha)$
of them leave almost no freedom in the packet, once
$\tau=\Theta(\log(2/g))$.

Small loss then gives distinct labels (Lemma~\ref{lem:separation}, stated
informally as Lemma~\ref{lem:separation-informal}). If many messages
collide at the clouds, select at every cloud a matching of colliding pairs.
On sets of $O(1/g)$ messages, the entropy form of the design inequality
bounds the expected number of matched pairs inside the set. Independent
matchings therefore merge the messages into few components within
$O(\log(2/g))$ steps. By step (1) the differences along the matched pairs
then span a space of large dimension. But each of them lies in the kernel
of a cloud label, contrary to the small loss.

\subsection{Parameters and decoding}\label{sec:overview-params}

\paragraph{Where the parameters come from.}
The list size is less than $2J=O(s\ell/(\tau\varepsilon))$. The factor
$\ell/\varepsilon$ is the list size of a random code, which the two finite
encoders inherit, and $s/\tau=O(\log(2u/\varepsilon))$ is the cost of
separation. An output symbol consists of $d$ primary entries of
$\tau\log q$ bits each, and of auxiliary entries that add only a $\theta$
fraction to its width. One row of a primary entry has
$\log q=\Theta((u/\varepsilon)\log(8\ell/u))$ bits, which is comparable to
the symbol size of a random code. The number of primary entries is
$d=\Theta((s/\tau)z^2\ln(e/z)/\varepsilon^2)$, where $z=\min\{u,1-R\}$:
the mean primary deficit of a codeword must stay below the budget
$\nu=\Theta(\varepsilon\tau/s)$, and an exponential-moment estimate for
the sampler (Lemma~\ref{lem:rare}) bounds this mean deficit by a quantity
of order $z^2\ln(e/z)/(d\varepsilon)$. A second-moment bound would give
$u(1-R)/(d\varepsilon)$, which is of the same order at interior rates but
much larger when the hits or the errors of a codeword are sparse. The
$\tau d$ rows of an output symbol, each of the size computed above, give
the exponent $O(u\,z^2\ln(e/z)\log^2(2u/\varepsilon)/\varepsilon^3)$ of
Theorem~\ref{thm:main-refined}. The number of entries is thus where the alphabet
exponent departs from the random-code value $O(1/\varepsilon)$: at a fixed
interior rate $\tau d$ is of order $s/\varepsilon^2$, whereas it is only
polylogarithmic in $1/\varepsilon$ when $R=O(\varepsilon)$ or
$1-R=O(\varepsilon)$.

\paragraph{Decoding.}
The decoder enumerates the labels that pass both tests at every cloud,
which is constant work per cloud. At a coordinate, any $\tau$ ports with
linearly independent coefficient vectors, together with one suggested row
at each of them, determine a packet. This gives lists of constant size
that contain the correct packet at almost all coordinates, and a
list-recovery algorithm for the outer code finishes.

\section{Preliminaries}\label{sec:prelim}

\subsection{Notation and conventions}\label{sec:notation}

All logarithms are base two except $\ln$. We write $[m]=\{1,\ldots,m\}$,
$x_+=\max\{x,0\}$ and $\rk T=\dim\spn T$. Subspaces are linear unless they
are called affine: a \emph{$t$-space} is a linear subspace of dimension $t$
and a \emph{$t$-flat} is an affine subspace of dimension $t$. An affine
$t$-flat lies in the linear space that it spans, of dimension at most $t+1$.
A map from messages to words is \emph{systematic} if the message can be read
off from a fixed set of coordinates of the word.

\begin{definition}[List recovery]\label{def:lr}
For a code $\mathcal C\subseteq\Sigma^n$ the \emph{rate} is
$n^{-1}\log_{|\Sigma|}|\mathcal C|$. For lists
$S_1,\ldots,S_n\subseteq\Sigma$ and a word $w\in\Sigma^n$ put
$\ag(w,S)=n^{-1}|\{i:w_i\in S_i\}|$, the \emph{agreement} of $w$ with the
lists. The code is \emph{$(\rho,\ell,L)$-list recoverable} if, for any
lists of size at most $\ell$, at most $L$ codewords have agreement at least
$1-\rho$. It is $(\rho,\ell,L)$-list recoverable \emph{in average radius}
if, for any such lists, every $L+1$ distinct codewords have mean agreement
below $1-\rho$.
\end{definition}

The symbols of a code are often vectors, for instance in $\F_2^b$ or in
$[Q]^{d}$. We then call a symbol a \emph{packet} and its coordinates
\emph{entries}, and all lengths that count individual entries are announced
as such. For lists $S_1,\ldots,S_n$ and a word $w$, a \emph{hit} is a
position $i$ with $w_i\in S_i$, and a word \emph{qualifies} if its agreement
$\ag(w,S)$ reaches the threshold under discussion.

\paragraph{Global and local symbols.}
Table~\ref{tab:notation} lists the symbols that keep their meaning
throughout the paper; none of them is used with another meaning. The proofs
need many auxiliary parameters, and these are local to their sections.
Tables~\ref{tab:params} and~\ref{tab:evasion-params} record the values
and roles of the two longer parameter sequences, those of
Section~\ref{sec:construction} and of Appendix~\ref{sec:graph}.
The appendices use self-contained notation, and they reuse some letters of
Sections~\ref{sec:construction}--\ref{sec:design} for unrelated local quantities.
In the coding construction we distinguish the outer length $n_{\rm out}$,
the number $s$ of clouds per packet, and the two redistribution widths
$d,d'$.

\begin{table}[htbp]
\centering\small
\begin{tabular}{@{}ll@{}}
\toprule
Symbol & Meaning\\
\midrule
$\F_q$, $N$ & finite field; ambient dimension of a set of messages or of a
              subspace-evasive set\\
$\eta$ & density exponent of an evasive set, $|A|\ge q^{(1-\eta)N}$, and its
         evasion parameter (Definition~\ref{def:evasive})\\
$r$, $t$ & bound on the dimension or rank; dimension of a subspace or flat\\
$\Sigma$, $n$ & alphabet and length of a code\\
$R$, $\varepsilon$, $u$ & rate and gap; codes are recovered from agreement $u=R+\varepsilon$\\
$\ell$, $L$ & sizes of the input lists and of the output list\\
$\ag(w,S)$ & fraction of positions at which the word $w$ agrees with the lists $S$\\
$\Lambda$ & $\log(2u/\varepsilon)$\\
$\E$ & expectation over a uniformly random index, vertex or edge\\
$\widetilde O(\ell/\varepsilon)$ & hides a factor $O(\log(2/\varepsilon))$; in the alphabet exponent, $O(\log^2(2/\varepsilon))$\\
$\widetilde O(n)$, $\widetilde O(N)$ & hide polylogarithmic factors in length or dimension, for fixed parameters\\
\bottomrule
\end{tabular}
\caption{Symbols with a fixed meaning.}
\label{tab:notation}
\end{table}

\paragraph{Running times.}
The constructions have very large thresholds and parameter-dependent costs,
including finite exhaustive searches, and they do not give uniform
$O(n\ell)$ recovery as $\ell$ grows. In running-time bounds the soft
notation allows polylogarithmic factors in the length for fixed parameters.
Rate and gap parameters may be taken rational; for arbitrary real targets
one chooses rational internal parameters with the indicated slack, rounds
numerical choices conservatively, and uses the required integer number of
hits for exact final filtering.

\subsection{Subspace designs, loss and evasive message sets}\label{sec:designs-prelim}

A subspace-design code is a linear code whose coordinate maps have kernels
that meet every low-dimensional space of messages in small total
dimension~\cite{GX}. We use this property in the following quantitative
form.
\begin{definition}[Loss]\label{def:loss}
Let $\varphi=(\varphi_1,\ldots,\varphi_n)$ be a linear encoder over $\F_q$:
each coordinate map $\varphi_i$ is an $\F_q$-linear map from the message
space to the symbol space. The encoder has \emph{loss} $\beta$ through rank
$r$ if, for every subspace $W$ of its message space,
\begin{equation}\label{eq:design}
 \E_i\dim(W\cap\ker \varphi_i)\le\beta\dim W
 \qquad(\dim W\le r).
\end{equation}
\end{definition}
Loss $\beta<1$ through rank one already makes the encoder injective, with
relative distance at least $1-\beta$: a nonzero message is annihilated by at
most a $\beta$ fraction of the coordinate maps. The following consequence
for list recovery is used throughout.

\begin{lemma}[Hits of independent messages]\label{lem:hits}
Let $\varphi$ have loss $\beta$ through rank $r$, and let $S_1,\ldots,S_n$
be lists of size at most $\ell$. For linearly independent messages
$x_1,\ldots,x_v$ with $v\le r$,
\begin{equation}\label{eq:hits}
       \sum_{j=1}^v\ag(\varphi(x_j),S)\le \ell+\beta v.
\end{equation}
In particular, if $a>\beta$ and $\ell/(a-\beta)<r$, then the messages $x$
with $\ag(\varphi(x),S)\ge a$ span a space of dimension at most
$\ell/(a-\beta)$.
\end{lemma}
\begin{proof}
Fix a coordinate $i$ and let $H_i$ be the set of indices $j$ with
$\varphi_i(x_j)\in S_i$. The images $\varphi_i(x_j)$, $j\in H_i$, take at
most $\ell$ values, so they span a space of dimension at most $\ell$. By
rank--nullity on the span $W_i$ of the independent messages $x_j$,
$j\in H_i$,
\[
 |H_i|-\ell\le\dim(W_i\cap\ker\varphi_i)\le\dim(W\cap\ker\varphi_i),
 \qquad W=\spn\{x_1,\ldots,x_v\}.
\]
Averaging over $i$ and using~\eqref{eq:design} gives~\eqref{eq:hits}. For
the last assertion, if the messages of agreement at least $a$ spanned a
space of larger dimension, then $v=\lfloor\ell/(a-\beta)\rfloor+1\le r$ of
them would be independent, and~\eqref{eq:hits} would give
$av\le\ell+\beta v$, which is false.
\end{proof}

\paragraph{Evasive message sets.}
We restrict the messages of a subspace-design code to a set with the
following property.
\begin{definition}[Evasive sets]\label{def:evasive}
Let $0<\eta\le1$ and $r\ge0$. A set $A\subseteq\F_q^N$ is
\emph{$(\eta,r)$-evasive} if every affine flat $W\subseteq\F_q^N$ of
dimension $t\le r$ satisfies
\begin{equation}\label{eq:evasive}
 |A\cap W|\le 1+t/\eta .
\end{equation}
\end{definition}
The following lemma records the binary ingredient needed in the
list-recovery construction. Explicit sets with an intersection bound of
this order were announced in~\cite[pp.~19--20]{B}. So that the paper is
self-contained, Appendix~\ref{sec:graph} gives a construction of our own.

\begin{lemma}[Evasive message-set ingredient]\label{lem:evasive-ingredient}
Fix an integer $r\ge1$ and $0<\eta<1$. For all sufficiently large $N$
there is an explicit systematic injection $\F_2^k\to\F_2^N$ with
$k\ge(1-\eta)N$, whose image is $(\eta,r)$-evasive. Its description,
evaluation, inversion on the image and membership take deterministic
$\widetilde O_{r,\eta}(N)$ time.
\end{lemma}
\begin{proof}
Apply Theorem~\ref{thm:ses} in Appendix~\ref{sec:graph} with $q=2$
and $r+1$ in place of $r$. Its affine-flat bound gives~\eqref{eq:evasive}
for all $t\le r$.
\end{proof}
More generally, the same theorem over $\F_q$ supplies sets of size at
least $q^{(1-\eta)N}$. A set that satisfies only
$|A\cap W|\le Ct/\eta$ for affine $t$-flats $W$ with $1\le t\le r$, where
$C\ge1$, is $(\eta/C,r)$-evasive.

\subsection{Tuple graphs and sampling}\label{sec:samplers}

All of our graph-based compositions use one family of unbalanced bipartite
graphs.

\begin{definition}[Tuple graph]\label{def:tuple}
Let $G_0$ be a $\Delta$-regular bipartite multigraph between a set of $m$
\emph{left vertices} and a set of $m$ \emph{centers}, with normalized second
singular value at most $\lambda$, and let $d\ge1$. The \emph{tuple graph}
of $G_0$ with right degree $d$ is the bipartite multigraph with the same
left vertices and with one right vertex $(z;e_1,\ldots,e_d)$ for every
center $z$ and every ordered $d$-tuple of edge indices $e_j\in[\Delta]$ at
$z$, repetitions allowed. This right vertex is joined, for each $j$, to the
left endpoint of the $e_j$th edge at $z$. An edge of the tuple graph is
also called a \emph{port} of each of its two endpoints, and parallel edges
are separate ports. There are $m\Delta^d$ right vertices, each with $d$
ports, and every left vertex has $D=d\Delta^d$ ports. We call
$(m,\Delta,d,\lambda)$ the parameters of the graph. Replacing every right
vertex by the same number $c\ge1$ of copies gives a tuple graph \emph{with
multiplicity $c$}, in which every left vertex has $D=cd\Delta^d$ ports.
\end{definition}

For $G_0$ we use the Margulis--Gabber--Galil graphs on $m$ vertices, $m$ a
square~\cite[Theorem 8.2]{HLW}. Laziness and a constant power give a regular
bipartite multigraph of degree $\Delta$ and normalized second singular value
at most any prescribed constant $\lambda>0$, and $\Delta$ can be made
arbitrarily large by repeating edges. For fixed parameters the tuple graph
is constructed in near-linear time. Note that the left degree $D$ can be
increased while the right degree $d$ stays fixed. For the small alphabets
of this paper this freedom is essential.

All norms and expectations use the uniform distributions on the two sides.
For a function $f$ on the right vertices let $\TT f$ be the function on the
left vertices whose value at $x$ is the average of $f$ over the neighbors of
$x$, counted with multiplicity.

\begin{lemma}[Sampling]\label{lem:sampling}
In a tuple graph with parameters $(m,\Delta,d,\lambda)$ and any
multiplicity, let $U$ be a set of right vertices of density $p$. Then
$\TT1_U$ has mean $p$ and
\begin{equation}\label{eq:sharpvar}
 \operatorname{Var}(\TT1_U)\le(\lambda^2+1/d)\,p(1-p).
\end{equation}
Consequently, for every $\alpha>0$,
\begin{equation}\label{eq:variance}
 \Pr_x\big[|\TT1_U(x)-p|>\alpha\big]\le(\lambda^2+1/d)/\alpha^2 .
\end{equation}
\end{lemma}
\begin{proof}
The adjoint $\TT^*$ maps a function $f$ on the left vertices to the function
whose value at a right vertex is the average of $f$ over its $d$ neighbors.
Let $f$ have mean zero. Given the center $z$ of a uniform right vertex, its
$d$ neighbors are independent uniform neighbors of $z$ in $G_0$. The
conditional mean of $\TT^*f$ is therefore the average $\bar f(z)$ of $f$
over the neighbors of $z$, and the conditional variance is at most the
conditional second moment of $f$ divided by $d$. Since $G_0$ is regular,
the mean over $z$ of this second moment is $\|f\|_2^2$, and
$\|\bar f\|_2\le\lambda\|f\|_2$ by the singular value bound. Hence
\[
 \|\TT^*f\|_2^2\le\|\bar f\|_2^2+\|f\|_2^2/d\le(\lambda^2+1/d)\|f\|_2^2 .
\]
Both $\TT$ and $\TT^*$ preserve means, so by duality the same bound holds
for $\TT$ on functions of mean zero on the right. Applying it to $1_U-p$,
whose squared norm is $p(1-p)$, gives~\eqref{eq:sharpvar},
and~\eqref{eq:variance} follows by Chebyshev's inequality.
\end{proof}

\paragraph{How codes use the graph.}
An outer symbol at each left vertex is encoded to $D$ edge symbols
by an inner code. The output symbol at a right vertex $y$ is the ordered
tuple of its $d$ incoming symbols. This is an unbalanced form of the
construction of Alon, Edmonds and Luby~\cite{AEL}, which we call the AEL
construction. Rates multiply, since each edge is used exactly once.
Given lists on the right, project each onto each incoming port, producing
a list on the edge. For a fixed word every edge at an agreeing right
vertex has a hit, so the inner agreement of the word at a left vertex $x$
is at least $\TT1_U(x)$, where $U$ is its set of agreeing right vertices.
Thus \eqref{eq:variance} bounds the fraction of left vertices at which the
inner agreement falls below the global agreement by more than $\alpha$. For
any fixed ratio of side sizes we may take $m$ the largest square for which
the number of right vertices is at most the prescribed length and append
zeros. The padded fraction is $o(1)$. It changes rates and agreements by
$o(1)$ and increases design loss by at most $o(1)$.

\paragraph{Sparse hits and sparse errors.}
The variance bound~\eqref{eq:sharpvar} is wasteful when $U$ or its
complement is sparse. For the main construction we bound instead the mean
amount by which the local density of $U$ falls below a threshold, using an
exponential moment. This keeps the number of entries per output symbol
small near the two ends of the rate range.

\begin{lemma}[Mean deficit]\label{lem:rare}
Let $0<\rho<\rho+\gamma\le1$, let $d\ge1$ be an integer and let $\zeta>0$,
and put $a=\rho+\gamma/2$. There is $\lambda_0>0$, depending only on these
parameters, such that the following holds in every tuple graph of right
degree $d$, with any multiplicity, whose base graph has normalized second
singular value at most $\lambda_0$. For every set $U$ of right vertices of
density $p\ge\rho+7\gamma/8$, and for each of the two values
$v=\rho+\gamma$ and $v=1-\rho$,
\begin{equation}\label{eq:rare}
 \E_x\bigl(a-\TT1_U(x)\bigr)_+
 \le\frac{8v^2\ln(e/v)}{d\gamma}+\zeta .
\end{equation}
\end{lemma}
\begin{proof}
Let $S$ be the set of left vertices $x$ with $\TT1_U(x)<a$, let $\alpha$ be
its density, and put $Y=\TT^*1_S$, where $\TT^*$ is the adjoint of $\TT$
as in the proof of Lemma~\ref{lem:sampling}. Thus $Y(y)$ is the fraction
of the $d$ neighbors of a right vertex $y$ that lie in $S$. Write $U^c$
for the complement of $U$. Since $\TT1_U=1-\TT1_{U^c}$, the left side
of~\eqref{eq:rare} equals
\begin{equation}\label{eq:rare-two}
 a\alpha-\E_y\bigl[1_U(y)Y(y)\bigr]
 =\E_y\bigl[1_{U^c}(y)Y(y)\bigr]-(1-a)\alpha .
\end{equation}

Let $0<\theta\le1$ and fix a sign. Given the center $z$ of a uniform right
vertex $y$, the $d$ neighbors of $y$ are independent uniform neighbors of
$z$ in the base graph. Hence
\[
 \E\bigl[e^{\pm d\theta Y}\mid z\bigr]
 =\bigl(1+\alpha_z(e^{\pm\theta}-1)\bigr)^d ,
\]
where $\alpha_z$ is the density of $S$ among the neighbors of $z$. As a
function of $\alpha_z\in[0,1]$, the right side is at least $e^{-d}$ and
has a derivative bounded in terms of $d$ alone, and
$\E_z|\alpha_z-\alpha|\le\lambda$ by the singular value bound. If
$\lambda$ is small enough in terms of $d$, $\theta$ and $\zeta$, it follows
that for every set $S$
\begin{equation}\label{eq:rare-mgf}
 \ln\E e^{\pm d\theta Y}
 \le d\ln\bigl(1+\alpha(e^{\pm\theta}-1)\bigr)+d\theta\zeta
 \le d\alpha(e^{\pm\theta}-1)+d\theta\zeta .
\end{equation}
Let $U'$ be a set of right vertices of density $p'>0$. By Jensen's
inequality, $\E e^{\pm d\theta Y}\ge p'\exp(\pm d\theta\,\E[Y\mid U'])$, and
with~\eqref{eq:rare-mgf} this gives
\begin{equation}\label{eq:rare-cond}
 \pm\E[Y\mid U']
 \le\alpha\,\frac{e^{\pm\theta}-1}{\theta}+\zeta+\frac{\ln(1/p')}{d\theta} .
\end{equation}
In both cases below, $\theta=\gamma/(8v)\le1/8$, and we take $\lambda_0$
small enough for~\eqref{eq:rare-mgf} with these two values of $\theta$. We
also use that $v\ln(e/v)$ increases with $v$ on $(0,1]$.

\emph{The case $v=\rho+\gamma$.} Put $p_0=\rho+7\gamma/8$, so that
$p_0\le p$ and $p_0\le v$. Since $Y\ge0$, the first expression
in~\eqref{eq:rare-two} is at most $a\alpha-p_0\E[Y\mid U]$.
By~\eqref{eq:rare-cond} with $U'=U$ and the negative sign, and by
$(1-e^{-\theta})/\theta\ge1-\theta/2$, this is at most
\[
 \alpha\bigl(a-p_0(1-\theta/2)\bigr)+\zeta+\frac{p_0\ln(1/p)}{d\theta} .
\]
Here $p_0\theta/2\le\gamma/16$, so $p_0(1-\theta/2)>a$ and the first term is
negative. Moreover $p_0\ln(1/p)\le p_0\ln(e/p_0)\le v\ln(e/v)$, so the
last term is at most $8v^2\ln(e/v)/(d\gamma)$.

\emph{The case $v=1-\rho$.} We may assume that $p<1$, since otherwise the
deficit vanishes. The set $U^c$ has density $1-p\le v-7\gamma/8$.
By~\eqref{eq:rare-cond} with $U'=U^c$ and the positive sign, and by
$(e^{\theta}-1)/\theta\le1+\theta$, the second expression
in~\eqref{eq:rare-two} is at most
\[
 \alpha\bigl((1-p)(1+\theta)-(1-a)\bigr)+\zeta
 +\frac{(1-p)\ln(1/(1-p))}{d\theta} .
\]
Here $(1-p)\theta\le\gamma/8$, so $(1-p)(1+\theta)\le v-3\gamma/4<1-a$ and the
first term is negative. As before,
$(1-p)\ln(1/(1-p))\le v\ln(e/v)$, so the last term is at most
$8v^2\ln(e/v)/(d\gamma)$.
\end{proof}

\subsection{Random tensor products}\label{sec:tensor}

The packet code of Section~\ref{sec:outer} and the designs of
Section~\ref{sec:design} rest on a rank estimate for sums of random tensor
products. For $h\in\F_q^\tau$ and a subspace $K$ of a
vector space $V$ over $\F_q$ write
\[
 h\otimes K=\{(h_1w,\ldots,h_\tau w):w\in K\}\subseteq V^\tau .
\]
All dimensions in this subsection are over $\F_q$, and
$\operatorname{Bin}(s,\alpha)$ denotes a binomial random variable.

\begin{lemma}[Random tensor products]\label{lem:tensor}
Let $V$ have dimension $v$, and let $K$ be a random subspace of $V$ with
\begin{equation}\label{eq:tensor-hyp}
 \E\dim ((K+U)/U)\ge \alpha(v-\dim U)-\xi v
 \qquad(U\le V),
\end{equation}
where $0<\alpha\le1$ and $\xi\ge0$. Let $K_1,\ldots,K_s$ be independent
copies of $K$, and let $h_1,\ldots,h_s$ be independent uniform vectors in
$\F_q^\tau$ that are also independent of the $K_i$. Then
\[
 \E\,\operatorname{codim}_{V^\tau}\sum_{i=1}^s h_i\otimes K_i
 \le v\,\E\bigl(\tau-\operatorname{Bin}(s,\alpha)\bigr)_+
     +s(\alpha/q+\xi)v .
\]
\end{lemma}
\begin{proof}
Let $U_n$ be the span of the first $n$ summands. For $0\le p\le\tau$ let
$\pi_{\le p}\colon V^\tau\to V^p$ retain the first $p$ copies of $V$, and
put $e_p(n)=pv-\dim\pi_{\le p}U_n$. Thus $e_0(n)=0$ and $e_p(0)=pv$, and
the codimension in the lemma is $e_\tau(s)$. We first show that, for
$p\ge1$,
\begin{equation}\label{eq:tensor-rec}
 \E[e_p(n+1)\mid U_n]\le
 (1-\alpha)e_p(n)+\alpha e_{p-1}(n)+(\alpha/q+\xi)v .
\end{equation}
Condition on $U_n$, let $h$ and $K$ be the next coefficient vector and the
next subspace, and put
\[
 F=\{w\in V:h_{\le p}\otimes w\in\pi_{\le p}U_n\}.
\]
The new summand adds $h_{\le p}\otimes K$ to $\pi_{\le p}U_n$, so the
dimension gained on this prefix, $e_p(n)-e_p(n+1)$, is
$\dim((K+F)/F)$. By~\eqref{eq:tensor-hyp} its conditional expectation given
$h$ is at least $\alpha(v-\dim F)-\xi v$, and it remains to bound the
expected dimension of $F$.

Let $P\le V$ consist of the vectors $w$ with
$(0,\ldots,0,w)\in\pi_{\le p}U_n$. This is the kernel of the projection
from $\pi_{\le p}U_n$ onto $\pi_{<p}U_n$, so
$\dim P=v-e_p(n)+e_{p-1}(n)$. Fix $h_{<p}$ and let $V'$ be the space of all
$w$ with $h_{<p}\otimes w\in\pi_{<p}U_n$. For $w\in V'$, the last
coordinate of a vector of $\pi_{\le p}U_n$ that begins with
$h_{<p}\otimes w$ is determined modulo $P$. This defines a linear map
$B\colon V'\to V/P$, and
\[
 F=\{w\in V':B(w)=h_pw+P\}.
\]
Choose a complement $V''$ of $P$ in $V$ and identify it with $V/P$. Then
$\dim F\le\dim P+\dim(F\cap V'')$, and $F\cap V''$ lies in the eigenspace
for the eigenvalue $h_p$ of any endomorphism of $V''$ that extends the
restriction of $B$ to $V'\cap V''$. The dimensions of the eigenspaces for
distinct eigenvalues sum to at most $v$. Since $h_p$ is uniform in $\F_q$
and independent of $h_{<p}$,
\[
 \E_h\dim F\le\dim P+v/q=v-e_p(n)+e_{p-1}(n)+v/q ,
\]
which gives~\eqref{eq:tensor-rec}.

Now let $m_p(n)=\E(p-\operatorname{Bin}(n,\alpha))_+$. Conditioning on the
first trial shows that $m_p(n+1)=(1-\alpha)m_p(n)+\alpha m_{p-1}(n)$ for
$p\ge1$, with $m_p(0)=p$ and $m_0(n)=0$. By induction on $n$,
\eqref{eq:tensor-rec} gives
$\E e_p(n)\le v\,m_p(n)+n(\alpha/q+\xi)v$ for all $p$. The case $p=\tau$,
$n=s$ is the lemma.
\end{proof}

\begin{remark}[Scalar extension]\label{rem:extension}
We apply Lemma~\ref{lem:tensor} to random subspaces that are defined over
$\F_2$, after extending scalars to $\F_q$ with $q$ a power of two. Suppose
that $V$ and all values of $K$ are binary and that~\eqref{eq:tensor-hyp}
holds for binary subspaces $U$. Then it holds for all subspaces $U$ of the
scalar extension. Indeed, \eqref{eq:tensor-hyp} says that the function
$U\mapsto\E\dim(U\cap K)-\alpha\dim U$ is at most
$\E\dim K-(\alpha-\xi)v$. This function is supermodular on the subspaces of
the extension, so its maximizers are closed under sums and intersections.
The largest maximizer is therefore unique and invariant under the
coordinatewise Frobenius map. Hence its reduced row echelon basis is
binary, and the bound at this maximizer is an instance of the binary
hypothesis.
\end{remark}

\subsection{High-rate codes with distance linear in the rate gap}\label{sec:highrate}

The outer code of our construction is built in Section~\ref{sec:outer} from
an evasive set and from binary codes of rate $1-\zeta$ whose relative
distance and list-recovery radius are linear in $\zeta$
(Lemma~\ref{lem:boost}). These codes are obtained from the high-rate codes
of Lemma~\ref{lem:high}, whose distance is cubic in the rate gap, by one
application of the AEL construction of Section~\ref{sec:samplers} with an
inner code of constant size. Lemma~\ref{lem:boost} is used again in
Section~\ref{sec:design}. The fast algorithms for the codes of
Lemma~\ref{lem:high} are given in Appendix~\ref{sec:fast}; from that
appendix we use only the statement of the lemma.

Inner codes of constant size with small loss are obtained from the
following count and are then found by exhaustive search.
\begin{lemma}[Random maps have small loss]\label{lem:randommaps}
Let $0<\gamma<\beta\le1$ and let $k,b,D,r\ge1$ be integers with
\[
 k\le(\beta-\gamma)bD,\qquad \gamma b\ge2r,\qquad \gamma bD\ge4 .
\]
Then there are linear maps $\varphi_1,\ldots,\varphi_D\colon\F_2^k\to\F_2^b$
with loss at most $\beta$ through rank $r$.
\end{lemma}
\begin{proof}
Choose the maps independently and uniformly. Suppose that a subspace $W$ of
dimension $v\le r$ violates~\eqref{eq:design}, and put
$W_i=W\cap\ker\varphi_i$, so that $\sum_i\dim W_i>\beta Dv$. Describe $W$ by
a spanning $v$-tuple, in at most $2^{kv}$ ways, and each $W_i$ by a spanning
tuple of $v$ vectors given in coordinates with respect to that tuple, in at
most $2^{v^2}$ ways. For a fixed description, the probability that
$\varphi_i$ annihilates $W_i$ for every $i$ is
$2^{-b\sum_i\dim W_i}<2^{-\beta bDv}$. By the union bound the probability
that some subspace violates~\eqref{eq:design} is at most
\[
 \sum_{v=1}^r2^{kv+Dv^2-\beta bDv}
 \le\sum_{v=1}^r2^{-Dv(\gamma b-v)}
 \le\sum_{v\ge1}2^{-\gamma bDv/2}
 \le\sum_{v\ge1}4^{-v}<1 .\qedhere
\]
\end{proof}

\begin{lemma}[High rate with linear distance in the rate gap]\label{lem:boost}
For every fixed $H\ge1$ and $0<\zeta<1/4$, for every sufficiently large
fixed packet width $b$ and all sufficiently large lengths, there is an
injective binary linear encoder of rate at least $1-\zeta$ and relative
distance at least $c_1\zeta$, where $c_1>0$ is an absolute constant. It admits
deterministic near-linear-time construction, encoding, inversion on the
image, and list recovery from a $c_1\zeta$ fraction of errors with input lists
of size $H$. The output list size is bounded for fixed parameters.
\end{lemma}
\begin{proof}
Set $\chi=\zeta/16$ and $r_0=\lceil 4H/\chi\rceil$. Let the outer code be
that of Lemma~\ref{lem:high} with rate gap $\zeta/4$ and input bound
$2^{r_0}$, and let $\omega=c(\zeta/4)^3$ be its relative distance and
list-recovery radius.
Choose $d$ and $\lambda$ so that the right side of~\eqref{eq:variance} at
tolerance $\alpha=\chi/4$ is below $\omega/2$, and take a tuple graph with
these parameters. For the inner code at a left vertex we use $D$ linear
maps to $\F_2^{b'}$, where $b'=\lfloor b/d\rfloor$ is the edge width, with
input dimension $k=\lfloor(1-2\chi)Db'\rfloor$ and loss at most $1-\chi$
through rank $r_0$. Such maps exist by Lemma~\ref{lem:randommaps} with
$\beta=1-\chi$ and $\gamma=\chi$, once $b$ is so large that
$\chi b'\ge2r_0$, and they are found by exhaustive search. The inner code
has rate at least $1-3\chi$ and relative distance at least $\chi$. By
Lemma~\ref{lem:hits}, its messages of agreement at least $1-\chi/2$ with
lists of size $H$ span a space of dimension less than $r_0$, so there are
at most $2^{r_0}$ of them. The packet width $k$ of the outer code is
sufficiently large for its prescribed parameters when $b$ is large.

Consider the code before padding. Given lists of size $H$ on the right, a
codeword with error fraction at most $\chi/4$ has inner agreement at least
$1-\chi/2$ at all but at most an $\omega/2$ fraction of the left vertices,
by~\eqref{eq:variance}, and at these vertices its outer symbol is among the
inner candidates. Enumerate the inner candidates at every left vertex,
apply the outer algorithm, and verify the answers. For the distance, a
nonzero codeword of relative weight at most $\chi/4$ would have inner
weight at most $\chi/2$, and hence outer symbol zero, at all but at most an
$\omega/2$ fraction of the left vertices, contradicting the outer distance.

To obtain exactly the prescribed packet width, append
$b-db'$ zero bits within each right symbol and discard any listed
symbol with nonzero padding. This multiplies the rate by $db'/b$,
which tends to one as $b$ grows since $d$ was chosen first. The
product $(1-3\chi)(1-\zeta/4)$ exceeds $1-\zeta$ by a fixed margin.
For sufficiently large $b$ and then sufficiently large length, both
this rounding and the length padding are absorbed. The claimed
bounds hold with $c_1=1/128$.
\end{proof}

\section{List recovery by projecting packets}\label{sec:construction}

This section proves Theorem~\ref{thm:main} in the following refined form,
which records how the list size and the alphabet depend on the rate.

\begin{theorem}[Main theorem, with the dependence on the rate]\label{thm:main-refined}
Let $0<R<R+\varepsilon\le1$ and let $\ell\ge1$ be an integer.
Write $u=R+\varepsilon$, $z=\min\{u,1-R\}$ and
$\Lambda=\log(2u/\varepsilon)$.
For all sufficiently large $n$ there is an explicit code
$\mathcal C\subseteq\Sigma^n$ of rate at least $R$, with the algorithms
stated in Theorem~\ref{thm:main}, that is
$(1-R-\varepsilon,\ell,L)$-list recoverable with
\[
    L=O\left(\frac{\ell}{\varepsilon}\Lambda\right)
    \qquad\text{and}\qquad
    |\Sigma|\le(8\ell/u)^{O(u\,z^2\ln(e/z)\,\Lambda^2/\varepsilon^3)}.
\]
The constants in these bounds are absolute.
\end{theorem}

Theorem~\ref{thm:main} follows from $z^2\ln(e/z)\le z\le u$,
$u^2\log(8\ell/u)=O(\log(\ell+1))$ and $\Lambda\le\log(2/\varepsilon)$.

\begin{corollary}[The two ends of the rate range]\label{cor:ends}
Let $C\ge1$. In Theorem~\ref{thm:main-refined}, if $R\le C\varepsilon$ then
$L=O_C(\ell/\varepsilon)$ and
$|\Sigma|\le(2\ell/\varepsilon)^{O_C(\log(2/\varepsilon))}$, and if
$1-R\le C\varepsilon$ then
$|\Sigma|\le(\ell+1)^{O_C(\varepsilon^{-1}\log^3(2/\varepsilon))}$.
\end{corollary}
Indeed, in both cases $z\le(C+1)\varepsilon$, so that
$z^2\ln(e/z)=O_C(\varepsilon^2\log(2/\varepsilon))$. In the first case also
$u\le(C+1)\varepsilon$, hence $\Lambda=O_C(1)$ and
$8\ell/u\le(2\ell/\varepsilon)^3$.

Section~\ref{sec:separation}
shows that linear maps of small loss separate the messages of an evasive
set. Section~\ref{sec:outer} constructs the packet code and shows that its
cloud labels are such maps. Section~\ref{sec:finite} constructs the two
finite encoders. Section~\ref{sec:code} defines the code
(Construction~\ref{con:code}) and computes its rate and its alphabet.
Section~\ref{sec:decode} proves the list bound, describes the decoder and
completes the proof. Figure~\ref{fig:architecture} shows the construction,
and Section~\ref{sec:overview} explains the architecture.

Throughout the section, $0<R<R+\varepsilon\le1$ and $\ell\ge1$ are fixed,
and
\[
 u=R+\varepsilon,\qquad z=\min\{u,1-R\},\qquad
 g=\frac{\varepsilon}{256u},\qquad a_0=R+\varepsilon/2 .
\]
To orient the parameter choices: the outer code loses a $\Theta(g)$
fraction of the rate; a packet has $\tau=\Theta(\log(2/g))$ rows and lies
in $s=\Theta(\log^2(2/g))$ clouds; the auxiliary-to-primary width ratio is
$\Theta(g)$; the allowed mean primary deficit in a cloud is
$\nu=\Theta(\varepsilon\tau/s)$; and the two local tests leave fewer than
$J=O(s\ell/(\varepsilon\tau))$ cloud labels. Table~\ref{tab:params}
records the exact choices. In this section and the next, $\mathsf H$
denotes entropy in bits.

\begin{table}[htbp]
\centering\small
\begin{tabular}{@{}lll@{}}
\toprule
Symbol & Value & Role\\
\midrule
$u$, $z$ & $R+\varepsilon$, $\min\{u,1-R\}$ & target agreement; sets the number of primary entries\\
$g$ & $\varepsilon/(256u)$ & rate loss and evasion parameter of the outer code\\
$a_0$ & $R+\varepsilon/2$ & agreement threshold of the primary encoder\\
$L_0$, $\alpha$ & $\lceil16/g\rceil$, $1/(2^{18}\lceil\log L_0\rceil)$ & loss of the cloud labels (Lemma~\ref{lem:separation})\\
$\tau$, $s$ & $\lceil64\log(2/g)\rceil$, $\lceil4\tau/\alpha\rceil$ & rows of a packet; clouds per packet\\
$\xi$ & $g\tau/(128s)$ & tolerance in the tensor estimate\\
$q$ & see~\eqref{eq:q} & field of the packet entries\\
$\nu$ & $\varepsilon\tau/(2^{15}s)$ & allowed mean primary deficit in a cloud\\
$J$ & $\lceil2^{15}s\ell/(\varepsilon\tau)\rceil$ & fewer than $J$ cloud labels pass both tests (Lemma~\ref{lem:check})\\
$M$, $H$ & $2J$, $\binom s\tau J^\tau$ & rank limit of the cloud labels; packet lists in decoding\\
$\Delta$, $\lambda$ & see~\eqref{eq:lambda} & degree and singular value of the base graph\\
$F$, $B$ & $(\Delta q^\tau)^s$, $sF$ & packets per center, $n_{\rm out}=mF$ in all; ports per cloud\\
$d$ & $\lceil2^{32}(s/\tau)z^2\ln(e/z)/\varepsilon^2\rceil$ & primary entries per output symbol\\
$d'$ & $\lceil2^{14}\ln(e/u)\rceil$ & auxiliary entries per output symbol\\
$Q'$ & $2^{\lceil g\tau d\log q/d'\rceil}$ & size of the auxiliary entry alphabet\\
$\theta$ & $d'\log Q'/(\tau d\log q)$ & auxiliary-to-primary width ratio, in $[g,2g]$\\
$D$, $D'$ & $dW_0$, $d'FW_0$ & lengths of the encoders $c$ and $f$, in entries\\
$k$ & $\lfloor(R+\varepsilon/3)D\rfloor$ & width of a packet row\\
$m$, $n_0$ & $n_0=mFW_0$ & number of clouds; length before padding\\
\bottomrule
\end{tabular}
\caption{Parameters of Section~\ref{sec:construction}, in the order in which
they are fixed. All of them depend only on $R$, $\varepsilon$ and $\ell$,
except $W_0$, $D$, $D'$, $k$, $m$ and $n_0$. The first four of these are
large constants, and $m$ and $n_0$ grow with the length.}
\label{tab:params}
\end{table}

\subsection{Separation by linear maps of small loss}\label{sec:separation}

The list bound rests on a consequence of the design
inequality~\eqref{eq:design}: linear maps of small loss take almost as many
distinct values on a set of vectors as the set has elements, provided that
every subset spans a flat of dimension proportional to its size. Evasive
sets have this property. We say that linear maps $\Psi_1,\ldots,\Psi_m$
have \emph{loss at most $\alpha$ on $V$}, for a vector space $V$ in their
domain, if $\E_y\dim(U\cap\ker\Psi_y)\le\alpha\dim U$ for every subspace
$U\le V$, where $y$ is uniform in $[m]$.

\begin{lemma}[Entropy form of the design inequality]\label{lem:proj}
Let $\Psi_1,\ldots,\Psi_m$ be linear maps with loss at most $\alpha<1$ on
a finite vector space $V$. Then every random variable $X$ with values in
$V$ satisfies
\[
 \E_y\mathsf H(X\mid\Psi_yX)\le\alpha\,\mathsf H(X).
\]
\end{lemma}
\begin{proof}
This is a discrete Brascamp--Lieb inequality of the kind used
in~\cite{BCDZ}, and we include its short proof. We claim that if
$\omega_1,\ldots,\omega_m\ge0$ satisfy
\begin{equation}\label{eq:bl-rank}
 \sum_y\omega_y\dim\Psi_y(U)\ge\dim U\qquad(U\le V),
\end{equation}
then $\mathsf H(X)\le\sum_y\omega_y\mathsf H(\Psi_yX)$. The lemma follows
with $\omega_y=1/(m(1-\alpha))$, for which~\eqref{eq:bl-rank} is the
hypothesis on the loss: the claim gives
$(1-\alpha)\mathsf H(X)\le\E_y\mathsf H(\Psi_yX)$, and
$\mathsf H(X\mid\Psi_yX)=\mathsf H(X)-\mathsf H(\Psi_yX)$.

We prove the claim by induction on $\dim V$. It is trivial for $V=0$. The
vectors $\omega$ that satisfy~\eqref{eq:bl-rank} form a polyhedron in the
nonnegative orthant, which is the sum of the convex hull of its vertices
and a cone of nonnegative directions. Entropies are nonnegative and the
claimed inequality is linear in $\omega$, so we may assume that $\omega$
is a vertex.

Suppose first that~\eqref{eq:bl-rank} holds with equality for some
subspace $U$ with $0<U<V$. The restrictions of the maps to $U$
satisfy~\eqref{eq:bl-rank} on $U$. So do the induced maps
$\bar\Psi_y\colon V/U\to\Psi_y(V)/\Psi_y(U)$ on $V/U$, as one sees by
subtracting the equality for $U$ from the inequality for a subspace that
contains $U$. Let $Y=X+U$ be the image of $X$ in $V/U$ and put
$Z_y=\bar\Psi_y(Y)$. By induction on $V/U$, and on $U$ for the translates
of the conditional distributions of $X$ given $Y$,
\[
 \mathsf H(Y)\le\sum_y\omega_y\mathsf H(Z_y)\qquad\text{and}\qquad
 \mathsf H(X\mid Y)\le\sum_y\omega_y\mathsf H(\Psi_yX\mid Y).
\]
Now $Z_y$ is a function of $Y$ and also of $\Psi_yX$, so
$\mathsf H(Z_y)+\mathsf H(\Psi_yX\mid Y)\le
\mathsf H(Z_y)+\mathsf H(\Psi_yX\mid Z_y)=\mathsf H(\Psi_yX)$. Adding the
two displayed inequalities gives the claim.

Otherwise the only constraints that can hold with equality at $\omega$
are $\omega_y=0$ and the case $U=V$ of~\eqref{eq:bl-rank}. A vertex is
determined by $m$ linearly independent equalities of this kind, so at most
one coefficient, say $\omega_1$, is positive. Then~\eqref{eq:bl-rank} for
$U=\ker\Psi_1$ shows that $\Psi_1$ is injective on $V$, and for $U=V$ it
shows that $\omega_1\ge1$. Hence
$\mathsf H(X)=\mathsf H(\Psi_1X)\le\omega_1\mathsf H(\Psi_1X)$.
\end{proof}

\begin{lemma}[Evasive sets are rank-dense]\label{lem:rank-density}
Let $A$ be an $(\eta,r)$-evasive set. Every set $S$ of at most $r+1$
distinct elements of $A$ spans an affine flat of dimension at least
$\eta(|S|-1)$.
\end{lemma}
\begin{proof}
The affine flat spanned by $S$ has dimension $t\le|S|-1\le r$, and
$|S|\le1+t/\eta$ by~\eqref{eq:evasive}.
\end{proof}
Apart from its size and its encoding and membership algorithms, this is
the only property of the evasive set that the construction uses. In
particular, a set that satisfies only $|A\cap W|\le Ct/\eta$ for affine
$t$-flats $W$ is $(\eta/C,r)$-evasive and, with suitable encoding and
membership algorithms, would serve as well; this is the order of the sets
announced in~\cite{B}. The fraction $g$ in the next
lemma then decreases by the factor $C$, which changes the ratio $s/\tau$
below, and with it the list size and the alphabet exponent, by constant
factors only.

\begin{lemma}[Separation]\label{lem:separation}
Let $0<g\le1$, $L_0=\lceil16/g\rceil$ and
$\alpha=1/(2^{18}\lceil\log L_0\rceil)$. Let $T$ be a nonempty finite set
of vectors over a finite field such that every subset $S\subseteq T$ spans
an affine flat of dimension at least $g(|S|-1)$, and let $V$ be the linear
span of the differences of the elements of $T$. If linear maps
$\Psi_1,\ldots,\Psi_m$ have loss at most $\alpha$ on $V$, then
\[
 \E_y|\Psi_y(T)|\ge\tfrac78|T| .
\]
\end{lemma}
\begin{proof}
\emph{A core with many collisions.} For every $y$ fix a maximal matching
$\mu_y$ on $T$ among the pairs of points with the same image under
$\Psi_y$. It leaves at most one point of every fiber of $\Psi_y$
unmatched, so it matches at least $|T|-|\Psi_y(T)|$ points. Suppose that
the lemma fails. Then the matchings match more than $|T|/8$ points on
average over $y$. For a set $S\subseteq T$ and a point $x\in S$, let the
\emph{degree} of $x$ in $S$ be the probability over $y$ that $\mu_y$
matches $x$ to a point of $S$. Starting from $S=T$, repeatedly delete from
$S$ a point whose degree in $S$ is below $1/32$. A deletion lowers the
mean number of points matched inside $S$ by less than $1/16$, so the
process stops at a set $S$ with at least two points, all of degree at
least $1/32$ in $S$. From now on we consider only the pairs of the
matchings inside this set $S$.

\emph{Small sets have few internal pairs.} Let $C\subseteq S$ with
$|C|\le L_0$, and let $X$ be uniform on $C$. A point of $C$ that $\mu_y$
matches to another point of $C$ lies in a fiber of $\Psi_y$ with at least
two points of $C$. The number of such points is therefore at most
\[
 \sum_{x\in C}\log\bigl|\{x'\in C:\Psi_y(x')=\Psi_y(x)\}\bigr|
 =|C|\,\mathsf H(X\mid\Psi_yX).
\]
The differences of the elements of $C$ lie in $V$, so
Lemma~\ref{lem:proj}, applied to a translate of $X$, bounds the mean of
the right side over $y$ by $\alpha|C|\log|C|\le|C|/64$. Since every point
of $C$ has degree at least $1/32$ in $S$, the matching $\mu_y$ matches on
average at least $|C|/64$ points of $C$ to points of $S\setminus C$.

\emph{Merging.} Let $y_1,y_2,\ldots$ be independent and uniform. Let
$\mathcal P_0$ be the partition of $S$ into singletons, and obtain
$\mathcal P_i$ from $\mathcal P_{i-1}$ by merging the classes that are
joined by pairs of $\mu_{y_i}$. Consider the potential
\[
 \Phi(\mathcal P)=\sum_{C\in\mathcal P:\,|C|<L_0}\sqrt{|C|}.
\]
For a class $C$ of $\mathcal P_{i-1}$ let $e_C$ be the number of points of
$C$ that $\mu_{y_i}$ matches to other classes. We claim that
\begin{equation}\label{eq:potential}
 \Phi(\mathcal P_{i-1})-\Phi(\mathcal P_i)
 \ge\frac14\sum_{C\in\mathcal P_{i-1}:\,|C|<L_0}\frac{e_C}{\sqrt{|C|}} .
\end{equation}
It suffices to consider one class $N$ of $\mathcal P_i$ that is the union
of $p\ge2$ classes $C_1,\ldots,C_p$ of $\mathcal P_{i-1}$, where $C_1$ is
a largest one, and the terms of these classes on both sides. Note that
$e_{C_j}\le|C_j|$. If $|N|\ge L_0$, the left side loses all the terms
$\sqrt{|C_j|}$ with $|C_j|<L_0$, and these are at least
$e_{C_j}/\sqrt{|C_j|}$. If $|N|<L_0$, then by concavity
\[
 \sqrt{|N|}\le\sqrt{|C_1|}+\sum_{j\ge2}\frac{|C_j|}{2\sqrt{|C_1|}}
 \le\sqrt{|C_1|}+\frac12\sum_{j\ge2}\sqrt{|C_j|},
\]
so the left side decreases by at least $\frac12\sum_{j\ge2}\sqrt{|C_j|}$.
On the right side, $e_{C_j}/\sqrt{|C_j|}\le\sqrt{|C_j|}$ for $j\ge2$, and
every point counted by $e_{C_1}$ is matched to a point counted by some
$e_{C_j}$ with $j\ge2$, so
$e_{C_1}/\sqrt{|C_1|}\le\sum_{j\ge2}e_{C_j}/\sqrt{|C_j|}$. This
proves~\eqref{eq:potential}. By the previous step,
$\E[e_C\mid\mathcal P_{i-1}]\ge|C|/64$ for the classes with $|C|<L_0$, and
therefore
$\E\,\Phi(\mathcal P_i)\le(1-1/256)\,\E\,\Phi(\mathcal P_{i-1})$.

\emph{The rank count.} Let $j=\lceil512\ln L_0\rceil$. Then
$\E\,\Phi(\mathcal P_j)\le e^{-j/256}|S|\le|S|/L_0^2$. A partition
$\mathcal P$ of $S$ has at most $|S|/L_0$ classes of size at least $L_0$
and at most $\Phi(\mathcal P)$ smaller ones, so
\[
 \E|\mathcal P_j|\le2|S|/L_0\le g|S|/8 .
\]
Let $V_S\le V$ be the span of the differences of the elements of $S$. By
hypothesis $\dim V_S\ge g(|S|-1)\ge g|S|/2$, and so
$\E|\mathcal P_j|\le\dim V_S/4$. Let $V_0\le V_S$ be the span of the
differences $x-x'$ over all pairs $\{x,x'\}$ of
$\mu_{y_1},\ldots,\mu_{y_j}$. Modulo $V_0$ all points of a class of
$\mathcal P_j$ coincide, so $\dim V_S-\dim V_0<|\mathcal P_j|$ and
$\E\dim V_0\ge\tfrac34\dim V_S$. On the other hand the differences from
the pairs of $\mu_y$ lie in $V_S\cap\ker\Psi_y$, whose mean dimension is
at most $\alpha\dim V_S$. Hence
$\E\dim V_0\le j\alpha\dim V_S<\dim V_S/2$, because $j\alpha<1/2$. This is
a contradiction, since $\dim V_S\ge1$.
\end{proof}

\subsection{The packet code and its cloud labels}\label{sec:outer}

Let $L_0$ and $\alpha$ be as in Lemma~\ref{lem:separation} for our $g$,
and put
\[
 \tau=\lceil64\log(2/g)\rceil,\qquad s=\lceil4\tau/\alpha\rceil,
 \qquad \xi=\frac{g\tau}{128s} .
\]
Let $q$ be the least power of four such that
\begin{equation}\label{eq:q}
 q\ge\max\bigl\{2^{16}/g,\,(8\ell/u)^{32u/\varepsilon}\bigr\}.
\end{equation}
With these parameters the bound of Lemma~\ref{lem:tensor} is small: if $K$
satisfies~\eqref{eq:tensor-hyp} in a space $V$ of dimension $v>0$, then
\begin{equation}\label{eq:codim-small}
 \E\,\operatorname{codim}_{V^\tau}\sum_{i=1}^sh_i\otimes K_i<g\tau v/2 .
\end{equation}
Indeed $4\tau\le s\alpha\le5\tau$, so
$\E(\tau-\operatorname{Bin}(s,\alpha))_+\le
\tau\Pr[\operatorname{Bin}(s,\alpha)<\tau]\le\tau e^{-9\tau/8}$ by the
Chernoff bound, while $s\alpha/q\le5\tau g/2^{16}$ and $s\xi=g\tau/128$.
Let also
\[
 \nu=\frac{\varepsilon\tau}{2^{15}s},\qquad
 J=\left\lceil\frac{2^{15}s\ell}{\varepsilon\tau}\right\rceil,\qquad
 M=2J,\qquad H=\binom s\tau J^\tau .
\]

\paragraph{Packets, ports and clouds.}
Take a $\Delta$-regular bipartite multigraph between $m$ \emph{centers}
and $m$ \emph{clouds} as in Section~\ref{sec:samplers}, where $m$ and
$\Delta$ are squares, with normalized second singular value at most
$\lambda$, where
\begin{equation}\label{eq:lambda}
 2^{M^2}\lambda<\xi c_1g/4\qquad\text{and}\qquad 64\lambda^2<c_1g^2/8 ,
\end{equation}
and $c_1=1/128$ is the constant of Lemma~\ref{lem:boost}. A
\emph{coordinate} at a center is an ordered $s$-tuple of pairs
$(e_i,h_i)$, where $e_i\in[\Delta]$ is the index of an edge at the center
and $h_i\in\F_q^\tau$. All such tuples occur, with repetitions allowed.
Thus there are $F=(\Delta q^\tau)^s$ coordinates at every center and
$n_{\rm out}=mF$ coordinates in all. The $i$th \emph{port} of a coordinate
$x$ leads to the cloud $y_i$ at the other end of the edge $e_i$ and
carries the \emph{coefficient vector} $h_{x,i}=h_i$. By regularity every
cloud has $B=sF$ ports. Every coordinate $x$ carries a \emph{packet}
$v_x\in\F_q^{\tau\times k}$, a matrix with $\tau$ rows whose width $k$ is
chosen later. The $i$th port of $x$ sends the row
$h_{x,i}^{\mathsf T}v_x\in\F_q^k$ to the cloud $y_i$, and the \emph{label}
of a cloud is the ordered tuple of the $B$ rows that arrive at its ports,
an element of $(\F_q^k)^B$.

\begin{lemma}[The packet code]\label{lem:outer}
For every sufficiently large $k$ and all sufficiently large squares $m$
there is an injective binary linear encoder into the $n_{\rm out}$
packets, of rate at least $(1-g)(1-3g)$, with the following properties.
\begin{enumerate}[label=(\roman*)]
\item As linear functions of the message over $\F_2$, the cloud labels
have loss at most $\alpha$ through rank $M$.
\item Given a list of at most $H$ packets at every coordinate, all
messages whose packets lie in their lists at all but a $c_1g^2/2$ fraction
of the coordinates can be found in deterministic time $\widetilde O(m)$,
and their number is bounded for fixed parameters.
\item Construction, encoding and inversion on the image take
deterministic time $\widetilde O(m)$.
\end{enumerate}
\end{lemma}
\begin{proof}
\emph{The code at a center.} A packet has $b_1=\tau k\log q$ bits. Put
$b_0=\lfloor(1-2g)Fb_1\rfloor$. One fixed binary linear map $G$ encodes
$b_0$ bits into the $F$ packets at a center, in the same order of edge
indices and coefficient vectors at every center. We require three
properties of $G$. The first is injectivity. For the second, let
$1\le v\le M$, take $v$ linearly independent inputs and index their linear
combinations by $\F_2^v$. For every coordinate $x$ at the center and every
$i\le s$ let $K_{x,i}\le\F_2^v$ be any subspace on which the row sent to
the $i$th port of $x$ vanishes, and let $\overline K_{x,i}$ be its scalar
extension to $\F_q$. We require that
\begin{equation}\label{eq:inner}
 \frac1F\sum_x\dim_{\F_q}\Bigl(\sum_{i=1}^s
 h_{x,i}\otimes\overline K_{x,i}\Bigr)\le(1-g)\tau v
\end{equation}
for all such inputs and subspaces. The third property is that, for any
lists of at most $H$ packets at the $F$ coordinates, the inputs whose
packets lie in their lists at no fewer than $(1-g)F$ coordinates span a
space of dimension less than $v_0=\lceil4H/g\rceil$.

A uniform binary matrix $G$ has all three properties with probability
$1-o(1)$ as $k\to\infty$. It is injective with this probability because
$b_0\le(1-2g)Fb_1$. The packets of linearly independent inputs are
independent and uniform. Fix $v$ independent inputs and subspaces
$K_{x,i}$, in at most $2^{b_0v+Fsv^2}$ ways. For a fixed $x$ and each of
the $k$ columns, the entries of the $v$ packets in this column form a
uniform vector of $(\F_q^v)^\tau$, and the rows sent to the ports vanish on
the prescribed subspaces exactly when this vector is orthogonal to
$\sum_ih_{x,i}\otimes\overline K_{x,i}$. Hence all prescribed subspaces
are killed with probability $q^{-k}$ raised to the sum over $x$ of the
dimensions in~\eqref{eq:inner}, and a union bound over the violations
of~\eqref{eq:inner} gives at most
\[
 \sum_{v=1}^M 2^{b_0v+Fsv^2}\,q^{-kF(1-g)\tau v}
 \le\sum_{v=1}^M2^{Fsv^2}q^{-gF\tau kv}=o(1).
\]
For the third property, the probability that some $v_0$ independent inputs
all have at least $(1-g)F$ packets in common lists is at most
\[
 2^{b_1FH+b_0v_0}
 \left(2^F(H/2^{b_1})^{(1-g)F}\right)^{v_0}=o(1),
\]
because $b_0\le(1-2g)Fb_1$ and $gv_0\ge4H$. We fix $G$ by exhaustive
search.

\emph{The outer code.} Encode the message by the code of
Lemma~\ref{lem:boost} of length $m$ with $\zeta=g$, packet width $b_0$ and
input list size $2^{v_0}$, one symbol per center, and then apply $G$ at
every center. The rate is at least $(1-g)\,b_0/(Fb_1)\ge(1-g)(1-3g)$ for
large $k$. For (ii), enumerate at every center the at most $2^{v_0}$
inputs of $G$ whose packets lie in their lists at no fewer than $(1-g)F$
of its coordinates. If the packets of a message lie in their lists at all
but a $c_1g^2/2$ fraction of the coordinates, then its symbol is
enumerated at all but a $c_1g/2$ fraction of the centers, and the
list-recovery algorithm of Lemma~\ref{lem:boost} finds it. The algorithms
of (iii) are those of Lemma~\ref{lem:boost}, with constant work per
center.

\emph{The loss of the cloud labels.} Suppose that (i) fails, and let $W$
be a binary space of messages of minimum dimension that violates it, with
$\dim W\le M$. Let $K_y\le W$ be the kernel of the label of a cloud $y$ on
$W$. Subtracting the design inequality for a proper subspace $U$ from the
violation for $W$ gives
\begin{equation}\label{eq:outer-kernels}
 \E_y\dim((K_y+U)/U)\ge\alpha(\dim W-\dim U)\qquad(U\le W).
\end{equation}
There are at most $2^{M^2}$ subspaces of $W$. By the singular value bound,
the frequency of each of them as $K_y$ among the neighbors $y$ of a center
differs from its global frequency by at most $\lambda$ in mean absolute
value over the centers. By~\eqref{eq:lambda}, at all but a $c_1g/4$
fraction of the centers these differences sum to at most $\xi$. The outer
code has relative distance at least $c_1g$, so the image of $W$ in the
symbol at a center is nonzero for at least a $c_1g$ fraction of the
centers. Fix a center $z$ with both properties.

Let $P\colon W\to V$ be the map onto the image of $W$ in the symbol at
$z$, and put $v=\dim V>0$. For a uniform neighbor $y$ of $z$, the random
subspace $P(K_y)$ of $V$ satisfies the
hypothesis~\eqref{eq:tensor-hyp} with our $\alpha$ and $\xi$: for a
subspace of $V$, apply~\eqref{eq:outer-kernels} to its preimage in $W$,
and pass from the global to the local frequencies at a cost of at most
$\xi v$. By Remark~\ref{rem:extension} the hypothesis also holds after
scalar extension. Now apply~\eqref{eq:inner} to a basis of $V$ and the
subspaces $K_{x,i}=P(K_{y_i})$, on which the rows sent to the ports indeed
vanish. For a uniform coordinate $x$ at $z$, the clouds $y_1,\ldots,y_s$
are independent uniform neighbors of $z$, and the coefficient vectors are
independent and uniform. So the left side of~\eqref{eq:inner} is the
expected dimension of the sum in Lemma~\ref{lem:tensor}, and
by~\eqref{eq:codim-small} it exceeds $(1-g/2)\tau v$. This
contradicts~\eqref{eq:inner}.
\end{proof}

\subsection{Two finite encoders}\label{sec:finite}

A \emph{local list assignment} of length $w$ over an alphabet is a
sequence of $w$ subsets of the alphabet, each of size at most $\ell$. The
alphabet is $\F_q$ unless another one is named. Both encoders are random
objects of constant size.

\paragraph{The primary encoder.}
The primary encoder is a linear map $c\colon\F_q^k\to\F_q^D$, which is
applied to every row of a packet. For a matrix $X\in\F_q^{k\times j}$ with
columns $X_1,\ldots,X_j$ define its \emph{deficit}
\[
 b_c(X)=\min_S\sum_{i=1}^j\bigl(a_0-\ag(c(X_i),S)\bigr)_+ ,
\]
where $S$ ranges over the local list assignments of length $D$. The
following lemma bounds the number of $j$-tuples of rows of a given
deficit, for all lists at once. The tuples may be linearly dependent. This
is essential, because the rows that a cloud receives from different
packets need not be independent.

\begin{lemma}[Primary encoder: counting projected inputs]\label{lem:volume}
For all sufficiently large $D$, with $k=\lfloor(R+\varepsilon/3)D\rfloor$,
there is an injective linear map $c\colon\F_q^k\to\F_q^D$ such that, for
every $1\le j\le J$,
\[
 \sum_{X\in\F_q^{k\times j}}q^{-D\,b_c(X)}\le q^{2D\ell}.
\]
\end{lemma}
\begin{proof}
Choose $c$ uniformly among the $D\times k$ matrices. Fix $j$, a subspace
$W\le\F_q^j$ of dimension $r\ge1$, and a set $I$ of $r$ coordinates such
that the projection of $W$ onto these coordinates is an isomorphism. Let
$X$ have row space $W$. The rows of $cX$ are independent and uniform in
$W$, so the entries of the columns of $cX$ indexed by $I$, the \emph{pivot
columns}, are independent and uniform in $\F_q$.

Let $S$ attain the minimum in $b_c(X)$, and index the elements of each of
its lists by $[\ell]$. Record, at every entry of a pivot column, a miss or
the index of the list element that the entry equals. If the resulting
pattern has $h_p$ hits in the pivot column $p$, then
$D\,b_c(X)\ge\sum_{p\in I}(Da_0-h_p)_+$. Moreover a given pattern can
arise from some lists only if the entries with the same index at the same
position are equal, which has probability at most $q^{D\ell-\sum_ph_p}$,
since there are at most $D\ell$ pairs of a position and an index. A pivot
column has at most $\binom Dh\ell^h$ patterns with $h$ hits. Summing over
the patterns, we get
\[
 \E\,q^{-D\,b_c(X)}\le q^{D\ell}\Bigl(\sum_{h=0}^D\binom Dh\ell^h
 q^{-\max\{Da_0,h\}}\Bigr)^r
 \le q^{D\ell}\bigl((D+1)q^{-D(a_0-\varepsilon/32)}\bigr)^r .
\]
For the last step write $h=aD$. As $a\log(e\ell/a)$ is increasing in
$a\in(0,1]$, we have
$\binom Dh\ell^h\le2^{Da\log(e\ell/a)}\le2^{D\max\{u,a\}\log(8\ell/u)}$,
and $\log q\ge(32u/\varepsilon)\log(8\ell/u)$ by~\eqref{eq:q}. Hence
$\binom Dh\ell^h\le q^{D\varepsilon\max\{u,a\}/(32u)}$, which is at most
$q^{D\varepsilon/32}$ for $a\le u$ and at most
$q^{D(a-a_0+\varepsilon/32)}$ for $a>u$.

There are at most $q^{kr}$ matrices with row space $W$, and
$k\le(a_0-\varepsilon/6)D$. For large $D$ the matrices with row space $W$
therefore contribute at most $q^{D\ell}$ to the expected sum, and so does
the zero matrix. There are at most $q^{J^2}$ subspaces $W$, so the
expected sum is at most $q^{D\ell+J^2+1}$. By Markov's inequality and a
union bound over $j$, the bound of the lemma holds with probability
$1-o(1)$, and so does injectivity.
\end{proof}

\paragraph{The auxiliary encoder.}
The auxiliary encoder acts on the label of a cloud. It need not be
injective, since the primary encodings already determine the outer word,
and its entries come from a second alphabet $[Q']$.

\begin{lemma}[Auxiliary encoder]\label{lem:check}
Let $Q'$ be an integer with $\log Q'\ge16\log(8\ell/u)$, let
$g\le\theta\le2g$, and let $D$ be sufficiently large, with $k$ and $c$ as
in Lemma~\ref{lem:volume}. Let $D'\ge1$ be an integer with
\begin{equation}\label{eq:auxwidth}
 D'\log Q'=D^{*}\log q,\qquad\text{where}\quad D^{*}=\theta\tau DF .
\end{equation}
There is a function $f\colon(\F_q^k)^B\to[Q']^{D'}$ with the following
property. For any local list assignments $S_1,\ldots,S_B$ of length $D$
and $S'$ of length $D'$ over $[Q']$, fewer than $J$ tuples
$w=(w_1,\ldots,w_B)\in(\F_q^k)^B$ satisfy both
\begin{equation}\label{eq:localtest}
 \frac1B\sum_{i=1}^B(a_0-\ag(c(w_i),S_i))_+\le\nu
 \qquad\text{and}\qquad \ag(f(w),S')\ge u/2 .
\end{equation}
\end{lemma}
Thus $D^{*}$ is the length of the auxiliary word in units of one entry of
$\F_q$. It need not be an integer.
\begin{proof}
Consider $J$ distinct tuples that pass the first test for some lists
$S_1,\ldots,S_B$, in a fixed order, and let $X_i\in\F_q^{k\times J}$
collect their entries at the port $i$. Then $\sum_ib_c(X_i)\le BJ\nu$. By
Lemma~\ref{lem:volume}, the number of arrays $(X_1,\ldots,X_B)$ with this
property is at most
\[
 q^{DBJ\nu}\prod_{i=1}^B\sum_{X_i}q^{-D\,b_c(X_i)}
 \le q^{2DB\ell+DBJ\nu}.
\]
This bounds the number of ordered families of $J$ tuples that pass the
first test, for all primary lists at once.

Choose the values of $f$ independently and uniformly. For fixed auxiliary
lists, the image of a tuple has agreement at least $u/2$ with probability
at most
\[
 \binom{D'}{h}(\ell/Q')^{h}\le(Q')^{-uD'/3}=q^{-uD^{*}/3},
 \qquad h=\lceil uD'/2\rceil ,
\]
because $\binom{D'}{h}\ell^{h}\le2^{h\log(e\ell D'/h)}$ and
$\log(e\ell D'/h)\le\log(8\ell/u)\le(\log Q')/16$. We may enlarge the
auxiliary lists to size exactly $\ell$, so there are at most
$(Q')^{D'\ell}=q^{D^{*}\ell}$ of them. A union bound over these lists and
over the families above gives failure probability at most
\[
 q^{2DB\ell+DBJ\nu+D^{*}\ell-uD^{*}J/3}<1 .
\]
Indeed $D^{*}\le DB$, $uD^{*}J\ge128DB\ell$ and $DB\nu\le uD^{*}/128$, so
the exponent is at most $3DB\ell-uD^{*}J(1/3-1/128)<0$. Both finite
encoders can be fixed by exhaustive search, independently of the eventual
block length.
\end{proof}

\subsection{The construction, its rate and its alphabet}\label{sec:code}

\begin{construction}[The code]\label{con:code}
Let $R$, $\varepsilon$, $\ell$ and the parameters of
Table~\ref{tab:params} be as above.
\begin{enumerate}[label=(\roman*)]
\item \emph{Outer code.} Take the packets, ports and clouds of
Section~\ref{sec:outer} and the packet code of Lemma~\ref{lem:outer}.
Restrict the message space $\F_2^N$ of the packet code to a
$(g,M)$-evasive set $A$ of size at least $2^{(1-g)N}$ that has a
near-linear-time systematic encoder and membership test;
Lemma~\ref{lem:evasive-ingredient}, applied with $\eta=g$ and $r=M$,
supplies such a set. The result is the \emph{outer code}.
\item \emph{Samplers.} Let
\[
 d=\left\lceil\frac{2^{32}s\,z^2\ln(e/z)}{\tau\varepsilon^2}\right\rceil,
 \qquad d'=\lceil 2^{14}\ln(e/u)\rceil,\qquad
 Q'=2^{\lceil g\tau d\log q/d'\rceil},\qquad
 \theta=\frac{d'\log Q'}{\tau d\log q} .
\]
Let $G_1$ be a tuple graph with the $n_{\rm out}$ coordinates as left
vertices and right degree $d$, and let $G_2$ be a tuple graph with the $m$
clouds as left vertices and right degree $d'$. Take their base singular
values small enough for Lemma~\ref{lem:rare}, with
$(\rho,\gamma,\zeta)=(R,\varepsilon,\nu/64)$ for $G_1$ and
$(\rho,\gamma,\zeta)=(3u/8,u/2,u/512)$ for $G_2$. Choose their
multiplicities so that both have the same number $n_0=mFW_0$ of right
vertices, and identify the two right sides by a fixed bijection. The left
degrees are then
\[
             D=dW_0\qquad\text{and}\qquad D'=d'FW_0,
\]
so that $D'\log Q'=\theta\tau DF\log q$.
\item \emph{Finite encoders.} Let $k=\lfloor(R+\varepsilon/3)D\rfloor$,
and choose $W_0$ so large that Lemmas~\ref{lem:outer}, \ref{lem:volume}
and~\ref{lem:check} apply and $k\ge(R+\varepsilon/4)D$. Let
$c\colon\F_q^k\to\F_q^D$ and $f\colon(\F_q^k)^B\to[Q']^{D'}$ be the
encoders of the last two lemmas.
\item \emph{Encoding.} Encode the message by the outer code into packets
$v_x\in\F_q^{\tau\times k}$, one for each coordinate $x$. Apply $c$ to
each of the $\tau$ rows of $v_x$, and write the $D$ columns of the
resulting $\tau\times D$ matrix, the \emph{primary entries}, on the ports
of $x$ in $G_1$. For each cloud $y$, apply $f$ to the label of $y$ and
write the $D'$ resulting \emph{auxiliary entries} on the ports of $y$ in
$G_2$. The symbol of the codeword at a right vertex is the ordered tuple
of its $d$ incoming primary entries and its $d'$ incoming auxiliary
entries, an element of $\Sigma=(\F_q^\tau)^{d}\times[Q']^{d'}$. For a
prescribed length $n$, use the largest square $m$ with $n_0\le n$ and pad
with $n-n_0$ zero symbols.
\end{enumerate}
\end{construction}

We record why the choices in Construction~\ref{con:code} are possible, and
the separation property of the outer code.

\emph{Squares.} The base graphs of Section~\ref{sec:samplers} need a
square number of vertices. Since $m$ and $\Delta$ are squares and $q$ is a
power of four, $n_{\rm out}=m(\Delta q^\tau)^s$ is a square, as $G_1$
requires.

\emph{The alphabet $[Q']$ and the ratio $\theta$.} Since
$\varepsilon\le z\le u$, we have $z^2\ln(e/z)\ge\varepsilon^2\ln(e/u)$, and
hence $d\ge2^{32}(s/\tau)\ln(e/u)\ge2^{17}(s/\tau)d'$. By~\eqref{eq:q},
$g\log q\ge\log(8\ell/u)/8$. So the number $g\tau d\log q/d'$ is at least
$2^{14}s\log(8\ell/u)$, and rounding it up to an integer at most doubles
it. Therefore $\log Q'\ge16\log(8\ell/u)$ and $g\le\theta\le2g$, as
Lemma~\ref{lem:check} requires.

\emph{The order of the choices.} All parameters except $W_0$, $D$, $D'$,
$k$, $m$ and $n_0$ are explicit functions of $R$, $\varepsilon$ and
$\ell$. The multiplicities in step~(ii) exist whenever $W_0$ is a multiple
of a fixed integer, so $D$ and $k$ can be made as large as the three
lemmas require, and $k/D$ tends to $R+\varepsilon/3$.

\emph{The outer code.} Its rate is at least $(1-g)^2(1-3g)\ge1-5g$. By
Lemma~\ref{lem:rank-density}, every set $S$ of at most $M$ distinct
messages of $A$ spans an affine flat of dimension at least $g(|S|-1)$.
The differences of at most $M$ messages span a binary space of dimension
less than $M$, and by Lemma~\ref{lem:outer}(i) the cloud labels have loss
at most $\alpha$ on this space. Thus Lemma~\ref{lem:separation} applies to
every collection of $M'\le M$ distinct codewords of the outer code: if
$\pi'_y(i)$ denotes the label of the $i$th of them at a cloud $y$, then
\begin{equation}\label{eq:grouped}
 \E_y\bigl(M'-|\pi'_y([M'])|\bigr)\le M'/8 .
\end{equation}

\begin{lemma}[Rate and alphabet]\label{lem:rate}
The encoding of Construction~\ref{con:code} is injective. For all
sufficiently large $n$ the code has rate at least $R$, and its alphabet has
size
\begin{equation}\label{eq:alphabet}
 q^{\tau d}(Q')^{d'}=q^{(1+\theta)\tau d}
 =(8\ell/u)^{O\left(u\,z^2\ln(e/z)\Lambda^2/\varepsilon^3\right)} .
\end{equation}
Moreover, every word that has agreement at least $u$ with given lists on
the padded length $n$ has agreement at least $R+7\varepsilon/8$ on the
first $n_0$ positions.
\end{lemma}
\begin{proof}
All primary entries are retained and $c$ is injective, so the packets, and
with them the message, can be read off from the codeword. A coordinate
carries at least $(1-5g)\tau k\log q$ message bits on average and occupies
$D$ primary entries of $\tau\log q$ bits, and the auxiliary entries add
the factor $1+\theta$ to the width in bits. Before padding the rate is
therefore at least
\[
        \frac{(1-5g)(R+\varepsilon/4)}{1+2g}>R,
\]
with a margin that does not depend on $n$, because $7gu<\varepsilon/4$.
The padded fraction is $o(1)$. It changes the rate by $o(1)$, so the rate
remains at least $R$, and it changes agreements by $o(1)$, which gives the
last assertion. For the alphabet,
$\log q=O((u/\varepsilon)\log(8\ell/u))$ by~\eqref{eq:q}, and
$\tau d=O(s\,z^2\ln(e/z)/\varepsilon^2)$ with
$s=O(\tau\log L_0)=O(\log^2(2/g))=O(\Lambda^2)$.
\end{proof}

\subsection{The list bound, the decoder and the proof of the main theorem}\label{sec:decode}

Fix lists $S_1,\ldots,S_n\subseteq\Sigma$ of size at most $\ell$, and
project them onto each entry: for a right vertex and one of its $d+d'$
entries, the projected list is the set of values that this entry takes in
the list of the vertex. Through $G_2$ this gives a local list assignment
of length $D'$ over $[Q']$ at every cloud. Through $G_1$ it gives, at
every coordinate $x$, a list of at most $\ell$ elements of $\F_q^\tau$ for
each of the $D$ columns of the encoding of $v_x$. At the $i$th port of
$x$, apply the functional $h_{x,i}$ to the elements of these lists. This
gives a local list assignment of length $D$ at the port. Since $c$ is
linear and acts on rows, $h_{x,i}$ maps the $j$th column of the encoding
of $v_x$ to the $j$th entry of $c(h_{x,i}^{\mathsf T}v_x)$. So every hit of a
primary entry of $x$ gives a hit for the row at each of its ports.

A tuple $w\in(\F_q^k)^B$ \emph{passes} at a cloud $y$ if it satisfies both
tests in~\eqref{eq:localtest} with these local list assignments at the $B$
ports of $y$ and the projected auxiliary lists at $y$. By
Lemma~\ref{lem:check}, fewer than $J$ tuples pass at any cloud. A codeword
\emph{qualifies} if its agreement with the lists is at least $u$.

\begin{lemma}[Qualifying codewords pass the tests]\label{lem:tests-pass}
The cloud label of a qualifying codeword passes at no fewer than $7/8$ of
the clouds.
\end{lemma}
\begin{proof}
Let $U$ be the set of the first $n_0$ positions at which the codeword
agrees with the lists. Its density $p$ is at least $R+7\varepsilon/8$ by
Lemma~\ref{lem:rate}. Every entry at a position of $U$ is a hit for the
projected lists, so the fraction $a_x$ of the primary entries of a
coordinate $x$ that are hits is at least $\TT1_U(x)$ in $G_1$.
Lemma~\ref{lem:rare} with $(\rho,\gamma,\zeta)=(R,\varepsilon,\nu/64)$ has
threshold $a_0$, and the smaller of its two bounds gives
\[
 \E_x(a_0-a_x)_+
 \le \frac{8z^2\ln(e/z)}{d\varepsilon}+\frac{\nu}{64}
 \le\frac{\nu}{32} ,
\]
by the choice of $d$. The row at a port of $x$ has agreement at least
$a_x$ with its local list assignment. Every cloud has the same number of
ports and every coordinate has the same number of ports, so the mean over
the clouds of the average deficit in~\eqref{eq:localtest} is at most the
left side. By Markov's inequality the label fails the first test at no
more than a $1/32$ fraction of the clouds. In $G_2$, the auxiliary
agreement $a'_y$ of the codeword at a cloud $y$ is at least $\TT1_U(y)$.
Since $p\ge7u/8$, Lemma~\ref{lem:rare} applies with
$(\rho,\gamma,\zeta)=(3u/8,u/2,u/512)$. Its threshold is $5u/8$, and with
$v=7u/8$ it gives
\[
 \E_y(5u/8-a'_y)_+
 \le\frac{16u\ln(e/u)}{d'}+\frac{u}{512}\le\frac{u}{256} ,
\]
because $(49/4)\ln(8e/(7u))\le16\ln(e/u)$ and $d'\ge2^{14}\ln(e/u)$. By
Markov's inequality, $a'_y<u/2$ at no more than a $1/32$ fraction of the
clouds.
\end{proof}

\begin{lemma}[List bound]\label{lem:listbound}
Fewer than $2J$ codewords qualify.
\end{lemma}
\begin{proof}
Suppose that $M=2J$ distinct codewords qualify. By~\eqref{eq:grouped},
their cloud labels take at least $7M/8$ distinct values at an average
cloud. By Lemma~\ref{lem:tests-pass}, the number of these codewords whose
label does not pass at a cloud is at most $M/8$ on average, and discarding
them removes at most $M/8$ distinct values per cloud on average. Hence
some cloud has at least $3M/4=3J/2$ distinct labels that pass,
contradicting Lemma~\ref{lem:check}.
\end{proof}

\begin{lemma}[Decoder]\label{lem:decoder}
There is a deterministic algorithm that, given the lists, outputs all
qualifying codewords in time $\widetilde O_{R,\varepsilon,\ell}(n)$.
\end{lemma}
\begin{proof}
\emph{Enumeration.} At every cloud enumerate the tuples that pass. There
are fewer than $J$, and the work per cloud is constant for fixed
parameters. Each of them suggests a row at every port of the cloud. At
every coordinate $x$, consider every set of $\tau$ ports of $x$ whose
coefficient vectors are linearly independent and every choice of one
suggested row at each of these ports. Such a choice determines a unique
packet with these projections. This gives a list of at most
$H=\binom s\tau J^\tau$ packets at every coordinate.

\emph{Completeness.} Fix a qualifying codeword and let $Z$ be the set of
clouds at which its label does not pass, of density at most $1/8$ by
Lemma~\ref{lem:tests-pass}. The density of $Z$ among the neighbors of a
uniform center has variance at most $\lambda^2/8$ by the singular value
bound of the base graph, so by Chebyshev's inequality it exceeds $1/4$ for
at most an $8\lambda^2$ fraction of the centers. At every other center, the
$s$ ports of a uniform coordinate lead to independent clouds, and more
than $s/2$ of them lie in $Z$ with probability at most $e^{-s/8}$, by
Hoeffding's inequality. Given the edge indices, the coefficient vectors at
the other ports are independent and uniform, and at least $s/2$ such vectors fail to span $\F_q^\tau$
with probability at most $q^{\tau-s/2}$, by a union bound over the
hyperplanes. Hence the lists contain the packets of the codeword at all
but a fraction
\[
 8\lambda^2+e^{-s/8}+q^{\tau-s/2}<c_1g^2/2
\]
of the coordinates, by~\eqref{eq:lambda} and the choice of $s$.

\emph{Outer decoding and exact filtering.} Run the algorithm of
Lemma~\ref{lem:outer}(ii) on these lists. Retain only the messages in the
evasive set, re-encode them, and check agreement on the full padded word.
This returns exactly the qualifying codewords, with duplicates removed.
All tables, degrees and enumerations per vertex are constants for fixed
$R,\varepsilon,\ell$, and the outer recovery and membership algorithms are
near-linear.
\end{proof}

\begin{proof}[Proof of Theorems~\ref{thm:main-refined} and~\ref{thm:main}]
Take the code of Construction~\ref{con:code}. Lemma~\ref{lem:rate} gives
the rate and the alphabet size. By Lemma~\ref{lem:listbound} the code
is $(1-R-\varepsilon,\ell,L)$-list recoverable with
\[
 L<2J=O\!\left(\frac{s\ell}{\tau\varepsilon}\right)
 =O\bigl((\ell/\varepsilon)\Lambda\bigr),
\]
because $s/\tau=O(\log L_0)=O(\Lambda)$. The base graph, the two samplers
and the packet code are constructed in near-linear time, the evasive
restriction is encoded in near-linear time by Lemma~\ref{lem:evasive-ingredient}, and
the finite maps are found by exhaustive search in time that does not
depend on $n$. This gives construction and encoding, and
Lemma~\ref{lem:decoder} gives list recovery. This proves
Theorem~\ref{thm:main-refined}, and Theorem~\ref{thm:main} follows as
noted after its statement.
\end{proof}

\part{Further results: grouping and binary subspace designs}\label{part:further}

\section{Grouping whole packets}\label{sec:clouds}

In Section~\ref{sec:construction} a cloud receives one row from each of
its packets. This section studies the simpler scheme in which a cloud
receives its packets whole, in an abstract setting.
Theorem~\ref{thm:clouds} shows that $O(\kappa^{-1}\log^2(2/\delta))$
clouds per coordinate turn a weak, hereditary form of distinguishability
into near-perfect distinguishability of the joint labels.
Proposition~\ref{prop:cloud-lower} shows that this number is optimal, and
Section~\ref{sec:cloud-codes} applies the theorem to subspace-design
codes. The section is not used in the proof of Theorem~\ref{thm:main}.

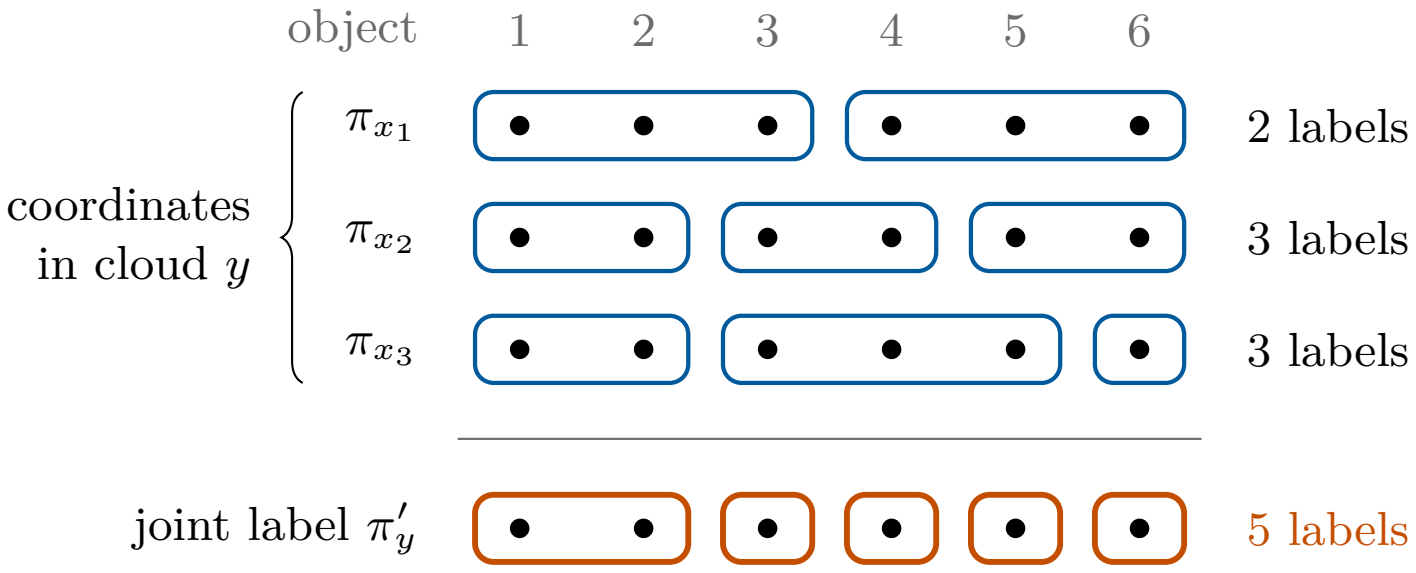
\begin{figure}[t]
\centering
\begin{tikzpicture}[font=\footnotesize, x=0.82cm, y=0.74cm,
  obj/.style={circle, fill=black, inner sep=1.3pt},
  cls/.style={draw=figblue, rounded corners=3.5pt, line width=0.8pt},
  jcls/.style={draw=figorange, rounded corners=3.5pt, line width=1.1pt}]
\node[anchor=east, text=figgrey] at (0.35,3.85) {object};
\foreach \c in {1,...,6} {\node[text=figgrey] at (\c,3.85) {\c};}
\foreach \y in {3,2,1,-0.6} {\foreach \c in {1,...,6} {\node[obj] at (\c,\y) {};}}
\foreach \a/\b/\y in {1/3/3, 4/6/3, 1/2/2, 3/4/2, 5/6/2, 1/2/1, 3/5/1, 6/6/1}
  {\draw[cls] (\a-0.36,\y-0.3) rectangle (\b+0.36,\y+0.3);}
\foreach \a/\b in {1/2, 3/3, 4/4, 5/5, 6/6}
  {\draw[jcls] (\a-0.36,-0.9) rectangle (\b+0.36,-0.3);}
\node[anchor=east] at (0.35,3) {$\pi_{x_1}$};
\node[anchor=east] at (0.35,2) {$\pi_{x_2}$};
\node[anchor=east] at (0.35,1) {$\pi_{x_3}$};
\node[anchor=east] at (0.35,-0.6) {joint label $\pi'_y$};
\node[anchor=west] at (6.7,3) {2 labels};
\node[anchor=west] at (6.7,2) {3 labels};
\node[anchor=west] at (6.7,1) {3 labels};
\node[anchor=west, text=figorange] at (6.7,-0.6) {5 labels};
\draw[figgrey] (0.5,0.2) -- (6.5,0.2);
\draw[decorate, decoration={brace, amplitude=4pt}] (-0.75,0.7) -- (-0.75,3.3);
\node[anchor=east, align=right] at (-1.0,2) {coordinates\\ in cloud $y$};
\end{tikzpicture}
\caption{Labels and joint labels. Six objects are labelled at three
coordinates of a cloud $y$; objects in the same box have the same label.
The joint label is the common refinement. Each coordinate has two or
three distinct labels, and the cloud has five.
Conversely, every coordinate label is constant on the classes of every
cloud that contains the coordinate.}
\label{fig:clouds}
\end{figure}

Suppose that $M$ objects have labels at many coordinates. We would like
to group the coordinates so that the mean number of distinct joint labels
is close to $M$. We call each group a \emph{cloud}.
A coordinate may occur in several clouds, and the number of these
occurrences is the parameter we need to keep small. Figure~\ref{fig:clouds}
illustrates the terminology, and Section~\ref{sec:overview-clouds} gives an
informal account of the proof.

The clouds are defined by the tuple graphs of Section~\ref{sec:samplers},
with the roles of the two sides chosen as follows.

\begin{definition}[Cloud system]\label{def:cloudsystem}
A \emph{cloud system} with parameters $(m,\Delta,s,\lambda)$ is a tuple
graph with these parameters (Definition~\ref{def:tuple}) whose left
vertices are called \emph{clouds} and whose right vertices are called
\emph{coordinates}. Thus there are $m$ clouds and $m\Delta^s$ coordinates.
A coordinate $x=(z;e_1,\ldots,e_s)$ consists of a center $z$ and an ordered
$s$-tuple of its neighbor indices, with repetitions allowed, and it belongs
to the $s$ indicated clouds, counting multiplicities. Every cloud has
$s\Delta^s$ ports, one for each occurrence of a coordinate in it.
\end{definition}

The number $m$ of clouds can be any square, by the construction of the base
graph recalled in Section~\ref{sec:samplers}. All expectations on each side
are uniform.

\begin{theorem}[Grouping into clouds]\label{thm:clouds}
For all $0<\delta,\kappa<1$ there are
\[
 s_0=O\bigl(\kappa^{-1}\log^2(2/\delta)\bigr)
\]
and $\lambda_0>0$ such that the following holds for every cloud system with
parameters $(m,\Delta,s,\lambda)$, where $s\ge s_0$ and
$\lambda\le\lambda_0$, and for every $M\ge1$.
Let $\pi_x$ label $[M]$ arbitrarily at each coordinate $x$, and let the
joint label $\pi'_y(i)$ of an object $i$ at a cloud $y$ be the tuple of its
labels $\pi_x(i)$ at all ports of $y$. If
\begin{equation}\label{eq:cloud-input}
 \E_x\bigl(|\pi_x(T)|-1\bigr)\ge\delta(|T|-1)
 \qquad(\varnothing\ne T\subseteq[M]),
\end{equation}
then
\begin{equation}\label{eq:cloud-output}
 \E_y\bigl(M-|\pi'_y([M])|\bigr)\le\kappa M .
\end{equation}
\end{theorem}

The point of the quantifiers is that $s_0$ and $\lambda_0$, and hence the
incidence degree and the degree of the base graph, do not depend on $M$ or
on the labels. We refer to~\eqref{eq:cloud-input} as hereditary
distinguishability: the condition is imposed on every nonempty restriction,
not just on the whole collection.

\subsection{Proof overview}\label{sec:overview-clouds}

Since clouds are large, the issue is not whether a cloud has enough
coordinates. The labels are adversarial and are chosen after the grouping,
and a coordinate inherits the collisions of \emph{all} the clouds through
it. Its label is constant on every class of every such cloud. If the
mean number of distinct joint labels falls below $(1-\kappa)M$, then
for large $s$ these collisions force the mean number of coordinate
labels on some nonempty $T$ below the assumed bound.
Theorem~\ref{thm:clouds} shows that
$s=O(\kappa^{-1}\log^2(2/\delta))$ clouds per coordinate suffice for this
collapse, for clouds defined by tuples of neighbors in an expander.

\paragraph{The two halves.}
To a cloud and a set $T$ of objects we attach the orthogonal projection onto
the functions on $T$ that are constant on the classes of the joint label.
A function that is constant on the classes of a coordinate label is fixed
by the projections of all $s$ clouds through the coordinate, so the
hypothesis bounds from below the dimension of the intersection of $s$
projection ranges. Given the center, the $s$ clouds are independent.
If the conditional average projection has $k$ eigenvalues near one,
the expected intersection dimension is at most $k$ plus a term
decaying geometrically in $s$. Expansion transfers the resulting
eigenvalue bound to the global average. This holds for every set $T$
and, importantly, for every reweighting of $T$ by a probability vector.
The weights are essential because the entropy maximization below produces
a distribution that need not be uniform.

The second half of the proof shows that such a statement is incompatible with
an average loss of more than $\kappa M$ distinct labels. It localizes to a set
of $O(1/\delta)$ objects on which the cloud labels leave a constant amount
of conditional entropy, and then maximizes an entropy functional over
distributions on this set. The second-order optimality condition at the
maximizer is a spectral gap for the average projection under the maximizing
weights, which contradicts the first half. The gap that the entropy
argument produces is of order $\kappa/\log(1/\delta)$, and each coordinate
needs about $\log(1/\delta)$ divided by this gap many clouds. This is the
source of the squared logarithm.
Lemma~\ref{lem:cloud-modes} is the first half, and
Lemmas~\ref{lem:cloud-localize}--\ref{lem:cloud-variational} are the second.

\paragraph{The limit of whole packets.}
The number of clouds per coordinate in Theorem~\ref{thm:clouds} cannot be
reduced by more than a constant factor
(Proposition~\ref{prop:cloud-lower}). On a cube of $2^d$ objects with
$d\approx\frac12\log(1/\delta)$, labels that forget the bits named by the
clouds through a coordinate defeat every grouping with fewer incidences.

For the rest of this section assume $M\ge2$ (the case $M=1$ is immediate),
and fix the parameters
\[
\begin{gathered}
 N_0=\lceil4096/\delta\rceil,\qquad
 \xi=\kappa/1024,\qquad
 j_0=\left\lceil\frac{2\ln(128/\delta)}{\xi}\right\rceil,\\
 \gamma=\frac1{8j_0},\qquad
 s_0=\left\lceil\frac{\ln(8/\delta)}{\gamma}\right\rceil,\qquad
 \lambda_0^2=\frac{\delta\gamma^2}{64} .
\end{gathered}
\]
Here $\ln$ is the natural logarithm. Fix a cloud system with $s\ge s_0$ and
$\lambda\le\lambda_0$, and labels $\pi_x$ that
satisfy~\eqref{eq:cloud-input}.

\subsection{A spectral constraint for every weighted restriction}
For any nonempty $T\subseteq[M]$, strictly positive probability vector
$p$ on $T$, and cloud $y$, let $P_y^{T,p}$ be the
orthogonal projection in $\mathbb R^T$ onto the vectors
$(\sqrt{p_i}f_i)_{i\in T}$ where $f$ is constant on each class
of $\pi'_y$ on $T$. Its entries within a class $C$ are
$\sqrt{p_i p_j}/p(C)$, and all other entries vanish.
Write $\AP_{T,p}=\E_y P_y^{T,p}$. Each projection fixes
$\sqrt p=(\sqrt{p_i})_{i\in T}$.
For uniform $p$ abbreviate $\AP_{T,p}$ to $\AP_T$.

\begin{lemma}[Near-invariant directions]\label{lem:cloud-modes}
For every $T\subseteq[M]$ with $|T|\ge2$ and every strictly positive
probability vector $p$ on $T$, the number $k$ of eigenvalues of
$\AP_{T,p}$ exceeding $1-2\gamma$ on the orthogonal complement of
$\sqrt p$, counted with multiplicity, satisfies
\begin{equation}\label{eq:cloud-modes}
 k>\delta(|T|-1)/4.
\end{equation}
\end{lemma}
\begin{proof}
Fix $T$ and $p$ as in the statement and let $k$ be the eigenvalue count.
For a center $z$ put $\AP_z=\E_{y\sim z}P_y^{T,p}$, the average over the
clouds adjacent to $z$ in the base graph. Applying the singular value bound
of the base graph entry by entry gives, in squared Frobenius norm,
\[
 \E_z\|\AP_z-\AP_{T,p}\|_F^2\le\lambda^2\E_y\|P_y^{T,p}\|_F^2
 \le\lambda^2 |T| .
\]
Let $k_z$ count the eigenvalues of $\AP_z$ exceeding $1-\gamma$ on
the same complement. Then
\[
 k_z\le k+\|\AP_z-\AP_{T,p}\|_F^2/\gamma^2 .
\]
Indeed, within the complement of $\sqrt p$, the span of the corresponding
eigenvectors of $\AP_z$ meets the orthogonal complement of the span of the
$k$ counted eigenvectors of $\AP_{T,p}$ in dimension at least $k_z-k$. On
each unit vector $v$ in this intersection we have
$\langle v,\AP_zv\rangle>1-\gamma$ and
$\langle v,\AP_{T,p}v\rangle\le1-2\gamma$, so
$\|(\AP_z-\AP_{T,p})v\|\ge\gamma$. Summing the squares over an orthonormal
basis of the intersection gives the bound.

Now sample a coordinate $x=(z;e_1,\ldots,e_s)$. The joint labels, and with
them the projections $P_y^{T,p}$, are determined by the whole labeling and
are fixed before $x$ is sampled. Conditionally on the center $z$, the $s$
clouds through $x$ are independent uniform neighbors of $z$.
Let $U_j$ be the intersection of the ranges of the projections of the first
$j$ of these clouds with the complement of $\sqrt p$, so that $U_0$ is the
whole complement. Given $U_j$, the dimension of $U_{j+1}$ is at most the
trace of the product of the projection $P_{U_j}$ onto $U_j$ with the next
projection: in an orthonormal basis of $U_j$ that extends a basis of
$U_{j+1}$, the vectors of $U_{j+1}$ contribute one each and all other
contributions are nonnegative. Taking the expectation over the next cloud,
\[
 \E[\dim U_{j+1}\mid U_j,z]
 \le \operatorname{tr}(P_{U_j} \AP_z)
 \le (1-\gamma)\dim U_j+\gamma k_z .
\]
The second inequality holds because, on the complement of $\sqrt p$, the
matrix $\AP_z$ has at most $k_z$ eigenvalues above $1-\gamma$ and none
above one.

If $f$ is constant on the classes of $\pi_x$ on $T$, then it is constant on
the classes of each of the $s$ joint labels at the clouds through $x$.
Multiplying these functions entrywise by $\sqrt p$ gives a space of
dimension $|\pi_x(T)|$ in the intersection of the $s$ ranges, and this
space contains $\sqrt p$.
Hence $|\pi_x(T)|-1\le\dim U_s$. Iterating the displayed inequality,
averaging over $z$ and using~\eqref{eq:cloud-input}, we obtain
\[
 \delta(|T|-1)\le e^{-\gamma s}(|T|-1)+k+\lambda^2 |T|/\gamma^2 .
\]
Since $s\ge s_0$ and $\lambda\le\lambda_0$, the first term on the right is
at most $\delta(|T|-1)/8$ and the last is at most
$\delta|T|/64\le\delta(|T|-1)/32$. This proves~\eqref{eq:cloud-modes}.
\end{proof}

\subsection{Localization and residual entropy}
The next two lemmas turn a collision deficit into a distribution of
small support with large conditional entropy. For a symmetric stochastic
matrix $\AP$ write $\mathcal E_{\AP}(f)=\langle f,(I-\AP)f\rangle$.

\begin{lemma}[Localization]\label{lem:cloud-localize}
If~\eqref{eq:cloud-output} fails, then there
are a set $S\subseteq[M]$ of size at least two and a nonnegative unit
vector $\psi$ on $S$ such that every row of $\AP=\AP_S$ has off-diagonal
mass at least $\kappa/4$, $|\operatorname{supp}\psi|\le N_0$, and
$\mathcal E_{\AP}(\psi)\le2\xi$.
\end{lemma}
\begin{proof}
For uniform weights $\AP_T$ is
symmetric, stochastic and positive semidefinite. Within each cloud
class of size $a$ the corresponding projection has entries $1/a$,
so restricting $T$ cannot decrease a surviving entry.
The trace of $\AP_T$ is $\E_y|\pi'_y(T)|$.
If~\eqref{eq:cloud-output} fails, $\AP_{[M]}$ has total off-diagonal
mass greater than $\kappa M$. Repeatedly delete objects whose
off-diagonal row mass to the remaining objects is below $\kappa/4$,
using the original weights. Each deletion removes less than
$\kappa/2$ total directed mass, so fewer than $M$ deletions leave some
off-diagonal mass in place. The surviving set $S$ therefore has at least
two elements, and in $\AP=\AP_S$ every off-diagonal row mass is at least
$\kappa/4$.

By~\eqref{eq:cloud-modes} and $(1-2\gamma)^{2j_0}\ge1/2$,
$\operatorname{tr}(\AP^{2j_0})\ge\delta |S|/128$.
For some standard basis vector $\mathbf e_i$ we have
$\|\AP^{j_0}\mathbf e_i\|_2^2\ge\delta/128$. There is a $j<j_0$ such that
$f=\AP^j\mathbf e_i$ satisfies $\|\AP f\|_2^2\ge(1-\xi)\|f\|_2^2$, since
$(1-\xi)^{j_0}<\delta/128$. All eigenvalues of $\AP$ lie in $[0,1]$, so
\[
 \mathcal E_{\AP}(f)=\langle f,(I-\AP)f\rangle
 =\tfrac12\sum_{i,j} \AP_{ij}(f_i-f_j)^2
 \le \xi\|f\|_2^2 .
\]
Here $f$ is nonnegative with sum one. Put $\psi_i=(f_i-1/N_0)_+$.
Then $|\operatorname{supp} \psi|\le N_0$ and
$\|\psi\|_2^2\ge\|f\|_2^2-2/N_0\ge\|f\|_2^2/2$ since
$\|f\|_2^2\ge\delta/128$. Also
$\mathcal E_{\AP}(\psi)\le\mathcal E_{\AP}(f)$
by the squared-difference formula. Normalize $\psi$ to have norm one.
Now $\mathcal E_{\AP}(\psi)\le 2\xi$, as required.
\end{proof}

For a probability distribution $p$ on objects, let $\mathsf H(p)$ be its
entropy in bits, and $\mathsf H_y(p)$ its conditional entropy given the
cloud label $\pi'_y$. A cloud label induces a partition of the support;
conditional entropy measures the uncertainty remaining within its classes.

\begin{lemma}[Residual entropy]\label{lem:cloud-entropy}
If $S,\psi$ satisfy Lemma~\ref{lem:cloud-localize}, then the distribution
$p_i=\psi_i^2$ has support of size at most $N_0$ and satisfies
$\E_y\mathsf H_y(p)\ge\kappa/16$.
\end{lemma}
\begin{proof}
Take $\AP=\AP_S$ and $p_i=\psi_i^2$ on $S$. We keep the classes on all of
$S$, including the zero-weight elements outside the support of $\psi$. The
expected mass of nonsingleton classes on $S$ is at least
$\sum_i p_i(1-\AP_{ii})\ge\kappa/4$. For a nonsingleton class $C$
of size $a$ and positive mass, write $\mu_i=p_i/p(C)$ on $C$.
The contribution of $C$ to the squared distance from $\psi$ to the
uniform-weight projection range for this cloud is
\[
 p(C)\left(1-\frac{(\sum_{i\in C}\sqrt{\mu_i})^2}{a}\right).
\]
If $v=\max_i \mu_i>3/4$, Cauchy--Schwarz gives
\[
 \frac{\sum_{i\in C}\sqrt{\mu_i}}{\sqrt a}
 \le \sqrt{v/a}+\sqrt{(1-v)(1-1/a)}
 \le \frac{\sqrt{3}+1}{2\sqrt{2}} .
\]
The last expression bounds the preceding one since $1/a\le1/2$
and $v\ge3/4$, with the maximum at $1/a=1/2$ and $v=3/4$.
Thus such a class contributes at least $p(C)/16$ to the squared
distance. Averaging over clouds shows that their total expected mass
is at most $16\mathcal E_{\AP}(\psi)\le\kappa/32$. On the remaining
nonsingleton classes $\mathsf H(\mu)\ge\log(4/3)>1/3$.
Their expected mass is at least $\kappa/4-\kappa/32$, so the expected
conditional entropy is at least $(\kappa/4-\kappa/32)/3>\kappa/16$.
\end{proof}

\subsection{The variational contradiction}

\begin{lemma}[Entropy gives a weighted spectral gap]\label{lem:cloud-variational}
Suppose there is a distribution $p_0$ supported on at most $N_0$ objects
with $\E_y\mathsf H_y(p_0)\ge\kappa/16$. For
$\alpha=\kappa/(32\log N_0)$, there exist a set $T$ of size at least two
and a strictly positive probability vector $p$ on $T$ for which every
eigenvalue of $\AP_{T,p}$ orthogonal to $\sqrt p$ is at most $1-\alpha$.
\end{lemma}
\begin{proof}
Maximize
\[
            \E_y\mathsf H_y(p)-\alpha\mathsf H(p)
\]
over all distributions supported on $\operatorname{supp}p_0$.
The maximum exists by continuity and is positive by the hypothesis since
$\mathsf H(p)\le\log N_0$ there. Let $p$ now denote a maximizer,
with support $T$ of size at least two. For any $f$ with
$\sum_{i\in T}p_i f_i=0$, perturb $p_i$ to $p_i(1+\tau f_i)$ for
small positive and negative $\tau$. The second derivative of the
objective at zero is nonpositive. Using
$\mathsf H_y(p)=\mathsf H(p)-\mathsf H((p(C))_C)$ and multiplying
by $\ln 2$ gives
\[
  \E_y\sum_{C}\frac{(\sum_{i\in C}p_i f_i)^2}{p(C)}
         \le(1-\alpha)\sum_{i\in T}p_i f_i^2 ,
\]
where the classes are taken on $T$. The left side is the quadratic
form of $\AP_{T,p}$ on $(\sqrt{p_i}f_i)_{i\in T}$.
Thus every eigenvalue on the complement of $\sqrt p$ is at most
$1-\alpha$, as required.
\end{proof}

\begin{proof}[Proof of Theorem~\ref{thm:clouds}]
If the conclusion fails, Lemmas~\ref{lem:cloud-localize}
and~\ref{lem:cloud-entropy} provide the distribution required by
Lemma~\ref{lem:cloud-variational}. Since $j_0>8\log(N_0)/\kappa$,
we have $\alpha=\kappa/(32\log N_0)>1/(4j_0)=2\gamma$.
The matrix $\AP_{T,p}$ of Lemma~\ref{lem:cloud-variational} then has no
eigenvalue exceeding $1-2\gamma$ on the complement of $\sqrt p$, which
contradicts Lemma~\ref{lem:cloud-modes}. The parameters give
\[
 s_0=O\left(\underbrace{\log(2/\delta)}_{\text{intersection amplification}}
          \cdot\underbrace{\kappa^{-1}\log(2/\delta)}_{\text{inverse spectral gap}}\right).
\]
This accounts for the two logarithmic factors. The parameters are
independent of $M$ and of the labels.
\end{proof}

\subsection{The incidence degree is optimal}\label{sec:cloud-lower}

We close the section by showing that the number of clouds per coordinate
in Theorem~\ref{thm:clouds} cannot be reduced by more than a constant
factor.

\begin{proposition}[A cube obstruction]\label{prop:cloud-lower}
Let $0<\kappa\le1/4$ and $0<\delta\le2^{-8}$, put
$d=\lfloor\tfrac12\log(1/\delta)\rfloor$, and suppose that
\begin{equation}\label{eq:cube-degree}
                 s\le \frac{d\ln(1/\delta)}{32\kappa}.
\end{equation}
In every cloud system with parameters $(m,\Delta,s,\lambda)$ in which $m$
is sufficiently large, there are labels on $M=2^d$ objects that
satisfy~\eqref{eq:cloud-input} and violate~\eqref{eq:cloud-output}. Thus
the degree $O(\kappa^{-1}\log^2(2/\delta))$ in Theorem~\ref{thm:clouds}
is optimal up to a constant factor in this range.
\end{proposition}
\begin{proof}
Color each cloud independently, giving it color $j$ with probability
$4\kappa/d$ for each $j\in[d]$, and leaving it uncolored otherwise.
Write $I_x$ for the set of colors of the clouds through a coordinate $x$.
For each $j$ the expected fraction of coordinates missing color $j$ is at
least
\[
 (1-4\kappa/d)^s\ge \exp(-8\kappa s/d)\ge\delta^{1/4},
\]
since repeated clouds can only increase the probability of missing a
color. Changing the color of one cloud changes this fraction by at most
$s/m$, because a cloud is incident with at most $s\Delta^s$ of the
$m\Delta^s$ coordinates, and it changes the fraction of colored clouds
by at most $1/m$. By the
bounded-difference inequality and a union bound, the probability that
fewer than $3\kappa m$ clouds are colored, or that some color is missing
at less than a $\delta^{1/4}/2$ fraction of the coordinates, is at most
$\exp(-2m\kappa^2)+d\exp(-m\delta^{1/2}/(2s^2))$. For large $m$ we can
therefore fix a coloring with neither defect.

Identify the objects with $\F_2^d$ and let $\pi_x$ retain the bits outside
$I_x$. Every set $T$ of at least two objects has a bit $j$ on which two
of them differ, and these two have distinct labels at every coordinate
that misses $j$. Since $|T|\le2^d\le\delta^{-1/2}$,
\[
 \E_x(|\pi_x(T)|-1)\ge \delta^{1/4}/2
       \ge \delta^{1/2}\ge\delta(|T|-1).
\]
Singletons give equality in~\eqref{eq:cloud-input}. At a cloud of color
$j$, every coordinate label ignores bit $j$, so the joint label takes at
most $M/2$ values. The mean loss is at least $3\kappa M/2>\kappa M$.
\end{proof}

\subsection{Subspace-design codes}\label{sec:cloud-codes}

The hypothesis of Theorem~\ref{thm:clouds} holds for the codewords of a
subspace-design code whose messages come from an evasive set.

\begin{lemma}[Evasion gives hereditary distinguishability]\label{lem:evasion-distinguish}
Let $\varphi=(\varphi_x)$ be a linear encoder over $\F_q$ with loss at most
$\beta$ through rank $r$, and let $A$ be an $(\eta,r)$-evasive set of
messages. Let $\pi_x$ label a collection of at most $r+1$ distinct messages
of $A$ by their symbols at coordinate $x$. Then, for every nonempty
subcollection $T$,
\[
 \E_x\bigl(|\pi_x(T)|-1\bigr)\ge(1-\beta)\,\eta\,(|T|-1).
\]
\end{lemma}
\begin{proof}
Let $V_T$ be the span of the differences of the members of $T$ from one
fixed member. Its dimension is at most $|T|-1\le r$, and $T$ lies in an
affine flat of the same dimension, so $|T|\le1+\dim V_T/\eta$
by~\eqref{eq:evasive}; that is, $\dim V_T\ge\eta(|T|-1)$. At a coordinate $x$, the differences of the
labels of the members of $T$ from the label of the fixed member span
$\varphi_x(V_T)$, so $|\pi_x(T)|-1\ge\dim\varphi_x(V_T)$.
By~\eqref{eq:design},
\[
 \E_x\bigl(|\pi_x(T)|-1\bigr)\ge\E_x\dim \varphi_x(V_T)
 =\dim V_T-\E_x\dim(V_T\cap\ker\varphi_x)
 \ge (1-\beta)\dim V_T\ge (1-\beta)\eta(|T|-1).\qedhere
\]
\end{proof}

\begin{corollary}[Whole packets of a design code]\label{cor:cloud-codes}
Let $0<g<1/4$, and let $\varphi$ be a linear encoder over $\F_q$ with loss
at most $1-3g$ through rank $r$ whose coordinates are the coordinates of a
cloud system with parameters $(m,\Delta,s,\lambda)$, where
$s\ge s_0$ and $\lambda\le\lambda_0$ for the values $s_0$ and $\lambda_0$
of Theorem~\ref{thm:clouds} with $\delta=3g^2$ and $\kappa=1/8$. Let $A$
be a $(g,r)$-evasive set of messages. Then any $M\le r+1$ distinct
codewords $\varphi(a)$ with $a\in A$ have at least $7M/8$ distinct joint
labels at an average cloud.
\end{corollary}
\begin{proof}
By Lemma~\ref{lem:evasion-distinguish} with $\beta=1-3g$ and $\eta=g$, the
symbols of these codewords satisfy~\eqref{eq:cloud-input} with
$\delta=3g^2$. Apply Theorem~\ref{thm:clouds}.
\end{proof}
Thus whole packets achieve the separation of Section~\ref{sec:separation}
with $s=O(\log^2(2/g))$ clouds per packet, where the projected packets of
Section~\ref{sec:construction} need $s/\tau=O(\log(2/g))$ clouds per row.
By Proposition~\ref{prop:cloud-lower}, for arbitrary labels of
distinguishability $3g^2$ the squared logarithm cannot be avoided.

\section{Binary subspace designs}\label{sec:design}

This section constructs binary subspace-design codes and proves
Theorem~\ref{thm:design}. The first design has a flexible packet width.

\begin{proposition}[Design with flexible packet width]\label{prop:wide}
Let $0<g<1/4$, $0<\rho<1-g$ and $r\ge1$.
For all sufficiently large lengths there is a binary linear code of rate
at least $\rho$ and loss at most $\rho+g$ through rank $r$, over packets of
\[
                  O(r^3/g^4)\quad\text{bits}.
\]
Construction, encoding and inversion on the image take deterministic
near-linear time. For any fixed integer $\ell'\ge1$ with $\ell'\le gr/4$, the
same code supports deterministic near-linear-time list recovery
from input lists of size $\ell'$ at agreement $\rho+2g$ when $\rho+2g\le1$,
and the qualifying messages span a space of dimension less than $r$.
More generally, there is $d_0=O(r^2/g^3)$ such that all of the above holds,
for every integer $d\ge d_0$, with packets of exactly $d\lceil16r/g\rceil$
bits in place of the bound $O(r^3/g^4)$.
\end{proposition}

The construction adapts that of Goyal, Guruswami and Hsieh~\cite{GGH}.
For comparison, the packet width
in~\cite[Theorem~1.1]{GGH} is $q^{r^2}\operatorname{poly}(r,1/g)$ over
$\F_q$. The second design uses the first as a preliminary code, and its
packet width is linear in the rank.

\thmdesign*

The dependence on the rank cannot be improved. By~\eqref{eq:design}, the
images of an $r$-dimensional space of messages under the coordinate maps of
such a code have mean dimension at least $(1-\rho-g)r$, so its packets have
at least $(1-\rho-g)r$ bits.

For comparison, Liu~\cite[Main Theorem~1 and Remark~3.4]{Liu} constructed
subspace-design codes over $\F_q$ with packet width $40r$ field elements
using algebraic geometry codes. The guaranteed loss at rate $\rho$ is
\[
 \beta_{\mathrm{Liu}}=\frac{1}{r}\log_q\left(
  1+(q^r-1)\left(\rho+\frac{1}{q^{20r}-1}\right)
 \right).
\]
For fixed $q$ and $\rho\in(0,1)$, this bound tends to one as $r$ grows, since
\[
 \beta_{\mathrm{Liu}}=1+\frac{\log_q\rho}{r}
    +O_{q,\rho}(q^{-r}/r).
\]
Theorem~\ref{thm:design} achieves
packet width $O(r/g^3)$ bits and loss at most $\rho+g$ over the binary
field, retaining linear dependence on the rank for fixed $g$. It also
provides deterministic near-linear-time list recovery under the stated
conditions, for fixed parameters.

\paragraph{Outline.}
The proof of Proposition~\ref{prop:wide} applies the AEL construction of
Section~\ref{sec:samplers} twice. The first application is
Lemma~\ref{lem:boost} of Section~\ref{sec:highrate}, which turns the
high-rate code of Lemma~\ref{lem:high}, whose distance is cubic in its rate
gap, into one with distance linear in the rate gap. The
second passes the design inequality from an inner code of constant size to
the whole code. Both applications use inner codes obtained from random maps
(Lemma~\ref{lem:randommaps}), and the second needs a sampling lemma for a
finite family of tests (Lemma~\ref{lem:tests}). That lemma is the source of
the polynomial packet width: a violating space induces, at every output
symbol, one of at most $2^{r^2}$ kernel subspaces, and the lemma handles all
of them with a right degree that is only logarithmic in their number.

Sections~\ref{sec:rank-transfer}--\ref{sec:pair-alg} then prove
Theorem~\ref{thm:design}. Each packet of the code of
Proposition~\ref{prop:wide} is sent to two clouds, and a cloud computes
additional linear measurements of all the packets that it receives. A
large loss at the final coordinates would leave few possibilities for the
inputs to those measurements. Lemma~\ref{lem:rank-pairs} makes the rank of
the measurements large enough to rule out all of them, even when many of
the preliminary packets have small rank.

\subsection{Sampling a finite family of tests}
\begin{lemma}[Sampling a finite family of tests]\label{lem:tests}
Let $0<\omega,\xi<1$ and $I\ge2$, and consider a tuple graph with
parameters $(m,\Delta,d,\lambda)$, of any multiplicity, such that
\[
 d\ge\frac{8\ln(2I)}{\omega\xi^2}
 \qquad\text{and}\qquad
 \lambda\le\frac{\xi\omega}{2\sqrt I} .
\]
Let $f_1,\ldots,f_I$ be functions on the left vertices with values in
$[0,1]$, supported on a common set of density $p\ge\omega$, and give each
right vertex $y$ an arbitrary label $b_y\in[I]$. Then, for a uniform edge
$(x,y)$,
\[
       \E_{(x,y)} f_{b_y}(x)
           \ \ge\ \E_y\E_{x'} f_{b_y}(x')-\xi p ,
\]
where $x'$ is a uniform left vertex independent of $y$.
\end{lemma}
The label of a right vertex may depend on the vertex in an arbitrary way,
in particular on its whole tuple of neighbors. The price is only the factor
$\ln(2I)$ in the degree.
\begin{proof}
Write $\mu_i=\E_{x'}f_i(x')$ for the global means. For a center $z$ let
$m_i(z)$ be the mean of $f_i$ over the neighbors of $z$ in the base graph,
and let $p_z$ be the density of the common support among these neighbors.
For a right vertex $y$ let $\bar f_i(y)$ be the mean of $f_i$ over the $d$
neighbors of $y$. The left side of the claim is $\E_y\bar f_{b_y}(y)$, so it
suffices to show that the two terms on the right of
\[
 \E_y\bigl(\mu_{b_y}-\bar f_{b_y}(y)\bigr)
 \le\E_z\max_i\bigl(\mu_i-m_i(z)\bigr)
    +\E_y\max_i\bigl(m_i(z_y)-\bar f_i(y)\bigr)
\]
sum to at most $\xi p$, where $z_y$ denotes the center of $y$.

For the first term, the singular value bound applied to each $f_i$ gives
\[
 \E_z\max_i|m_i(z)-\mu_i|
 \le\Bigl(\sum_i\E_z(m_i(z)-\mu_i)^2\Bigr)^{1/2}
 \le\lambda\sqrt I\le\xi\omega/2\le\xi p/2 .
\]
For the second term, condition on the center $z$ of $y$; the $d$ neighbors
of $y$ are then independent uniform neighbors of $z$. Let $0<\tau\le1$. A
random variable $X$ with values in $[0,1]$ and mean $\mu$ satisfies
$\E\exp(\tau(\mu-X))\le\exp(\tau^2\mu/2)$, by the bound
$e^{-\theta}\le1-\theta+\theta^2/2$ for $\theta\ge0$ and $X^2\le X$. Applying this to the $d$
samples of each $f_i$, whose mean $m_i(z)$ is at most $p_z$, and taking the
logarithm of the sum of the $I$ exponential moments, we get
\[
 \E\big[\max_i(m_i(z)-\bar f_i(y))\mid z\big]
 \le\frac{\ln I}{d\tau}+\frac{\tau p_z}{2}.
\]
Take $\tau=\xi/2$. The first summand is at most $\xi\omega/4\le\xi p/4$ by
the bound on $d$, and the second has mean $\xi p/4$ over $z$, since
$\E_zp_z=p$. Altogether the two terms sum to at most $\xi p$.
\end{proof}

\subsection{Passing the design inequality to the right side}

We now prove Proposition~\ref{prop:wide}. The main argument is a
minimal-violating-subspace reduction. If the design bound fails, choose a
counterexample $W$ of minimum dimension, so that all proper subspaces of
$W$ satisfy the bound. Comparing $W$ with the kernel of the outer code at
each left vertex, and normalizing by the dimension that survives there,
shows that the kernels at the right vertices must cut out a large fraction
of the surviving dimension on average. The sampling lemma transfers this
average to the edges, where it contradicts the design property of the inner
code.

\begin{proof}[Proof of Proposition~\ref{prop:wide}]
\emph{Parameters.} Let the outer code be that of Lemma~\ref{lem:boost} with
$\zeta=g/16$ and input bound $2^r$; its relative distance and list-recovery
radius are at least $\omega=c_1 g/16$. Put $\xi=g/8$ and $I=2^{r^2}$, which
is enough to label all subspaces of a binary space of dimension at most $r$
by spanning tuples. Let $d_0=O(r^2/g^3)$ be so large that every $d\ge d_0$
satisfies the hypothesis of Lemma~\ref{lem:tests} and
$1/d<\omega(g/4)^2/4$. Fix any $d\ge d_0$, and then let $\lambda$ be small
enough for Lemma~\ref{lem:tests} and such that the right side
of~\eqref{eq:variance} at tolerance $g/4$ is below $\omega/2$. Take a tuple
graph with these parameters, with $\Delta$ so large that $D$ is as large as
required below.

For the inner code let the edge width be $b'=\lceil 16r/g\rceil$ and the
input dimension $k=\lceil(\rho+g/4)Db'\rceil$; this $k$ is also the packet
width of the outer code. By Lemma~\ref{lem:randommaps} with
$\beta=\rho+g/2$ and $\gamma=g/8$ there are $D$ linear maps
$\F_2^k\to\F_2^{b'}$ with loss at most $\rho+g/2$ through rank $r$; indeed
$k\le(\rho+3g/8)Db'$ for large $D$, and $\gamma b'\ge2r$. Fix such an inner
code by exhaustive search. It is injective, and the rate of the composed
code is at least $(1-g/16)(\rho+g/4)>\rho$. The symbols of the composed
code are packets of $db'$ bits, which is $O(r^3/g^4)$ for $d=d_0$.

\emph{The design inequality.} Let $\varphi_y$ denote the coordinate map of
the composed code at a right vertex $y$, before padding, and let
$\varphi^{\rm out}_x$ denote the coordinate map of the outer code at a left
vertex $x$. Suppose that the design inequality fails with loss
$\beta=\rho+3g/4$, and among the violating spaces choose one, $W$, of
minimum dimension $v\le r$. Write
\[
 V_y=W\cap\ker\varphi_y\qquad\text{and}\qquad
 U_x=W\cap\ker\varphi^{\rm out}_x .
\]
Call $x$ \emph{active} if $U_x\ne W$. Applying the outer distance to any
nonzero vector of $W$ shows that the density $p$ of the active vertices is
at least $\omega$. For each subspace $V\le W$ define, on active vertices,
\[
       f_V(x)=\frac{\dim V-\dim(V\cap U_x)}{v-\dim U_x},
\]
and set $f_V(x)=0$ elsewhere. These functions take values in $[0,1]$, and
there are at most $I$ of them.

Fix an active $x$. The space $U_x$ is a proper subspace of $W$, so by
minimality it satisfies the design bound,
$\E_y\dim(U_x\cap V_y)\le\beta\dim U_x$, while $\E_y\dim V_y>\beta v$
because $W$ violates it. Subtracting, $\E_y f_{V_y}(x)>\beta$, where $y$ is
uniform and independent of $x$. Hence $\E_y\E_{x'}f_{V_y}(x')>\beta p$, and
Lemma~\ref{lem:tests} with the labels $V_y$ gives
\[
              \E_{(x,y)} f_{V_y}(x)>(\beta-g/8)p .
\]
On the other hand, let $(x,y)$ be an edge with $x$ active. The map
$\varphi_y$ contains the inner coordinate map of this edge composed with
$\varphi^{\rm out}_x$, so that inner map annihilates
$\varphi^{\rm out}_x(V_y)$. This is a subspace of $\varphi^{\rm out}_x(W)$,
and its dimension divided by $\dim\varphi^{\rm out}_x(W)=v-\dim U_x$ is
exactly $f_{V_y}(x)$. By the loss of the inner code on
$\varphi^{\rm out}_x(W)$, the average of $f_{V_y}(x)$ over the edges at $x$
is at most $\rho+g/2$. Averaging over $x$ bounds the edge average by
$(\rho+g/2)p$, a contradiction since $\beta-g/8=\rho+5g/8$. Hence the code
has loss at most $\rho+3g/4$ before padding, and the remaining slack
absorbs the padding.

\emph{Algorithms.} For recovery from input lists of size $\ell'\le gr/4$,
the inner candidates at agreement $\rho+g$ span a space of dimension less
than $r$ by Lemma~\ref{lem:hits}, so there are at most $2^r$ of them. A
qualifying word has agreement at least $\rho+7g/4$ before padding for large
lengths. By \eqref{eq:variance} its outer symbol occurs among these inner
candidates except on at most an $\omega/2$ fraction of the left vertices.
Apply the outer algorithm and verify the answers. All inner work is
constant per vertex. Encoding and inversion on the image follow from those
of the two component codes. Finally, Lemma~\ref{lem:hits} applied to the
padded code shows that the qualifying messages span a space of dimension
less than $r$.

\emph{Larger packets.} Every condition imposed on $d$ above is a lower
bound, and $\lambda$, $\Delta$ and the inner code are chosen after $d$. The
argument therefore applies with every $d\ge d_0$ and gives packets of
exactly $db'=d\lceil16r/g\rceil$ bits. This is the last assertion of the
proposition.
\end{proof}

\subsection{Rank estimates for two successive samplers}\label{sec:rank-transfer}

We turn to Theorem~\ref{thm:design} and begin with two estimates for the
ranks of linear maps that are sampled through a tuple graph. Let $(P_x)$
be a finite family of binary linear maps on a common space $W$ of dimension
$v\ge1$, and suppose that
\begin{equation}\label{eq:rank-floor}
 \mu(U):=\E_x\rk(P_x|_U)\ge\gamma\dim U\qquad(U\le W),
\end{equation}
where $0<\gamma\le1$ and $x$ is uniform. Starting from $U_0=0$, choose
$U_i\supsetneq U_{i-1}$ so as to minimize the slope
\[
 \alpha_i=\frac{\mu(U_i)-\mu(U_{i-1})}{\dim U_i-\dim U_{i-1}},
\]
and stop when $U_a=W$. The slopes are nondecreasing, since a decrease
would lower the preceding slope by combining two steps, and therefore
$\gamma\le\alpha_i\le1$. Put $V_i=U_i/U_{i-1}$, $v_i=\dim V_i$ and
\[
 H=\sum_{i=1}^a\sqrt{\alpha_i}\,v_i ,\qquad\text{so that}\qquad
 \mu(W)=\sum_{i=1}^a\alpha_i v_i\quad\text{and}\quad H\ge\sqrt\gamma\,v .
\]
Write $P_{x,i}$ for the map from $V_i$ to $P_xU_i/P_xU_{i-1}$ induced by
$P_x$. Applying the minimizing rule to the preimage in $U_i$ of a subspace
$C\le V_i$ gives
\begin{equation}\label{eq:rank-slopes}
 \E_x\dim P_{x,i}C\ge\alpha_i\dim C,
 \qquad \E_x\rk P_{x,i}=\alpha_i v_i.
\end{equation}

\begin{lemma}[Neighbor labels]\label{lem:tv}
In a tuple graph of right degree $d$ and any multiplicity, whose base graph
has normalized second singular value at most $\lambda$, let every left
vertex carry a label from a set of size $I$. The joint law of the labels of
the $d$ neighbors of a uniform right vertex is within total variation
distance $d\lambda\sqrt I/2$ of the law of the labels of $d$ independent
uniform left vertices.
\end{lemma}
\begin{proof}
If a label has global frequency $p$, its frequency among the neighbors of a
uniform center has variance at most $\lambda^2p$, by the singular value
bound. By the Cauchy--Schwarz inequality, the sum over the labels of the
mean absolute deviations of these frequencies is at most $\lambda\sqrt I$.
Hence the label of a uniform neighbor of a center $z$ is within total
variation distance $\lambda\sqrt I/2$ of a global sample, on average over
$z$. Given the center, the $d$ neighbors of a right vertex are
independent, and coupling them one at a time costs at most $d$ times this
distance.
\end{proof}

\begin{lemma}[Rank transfer]\label{lem:rank-transfer}
Let the maps $P_x$ be indexed by the left vertices of a tuple graph of
right degree $d$, and let $K_y\le W$ be subspaces indexed by its right
vertices such that, for some $0\le\beta\le1$,
\begin{equation}\label{eq:transfer-hyp}
 \E_y\dim((K_y+U)/U)\ge\beta(v-\dim U)\qquad(U\le W).
\end{equation}
If the base singular value is small enough in terms of $v$, $\gamma$ and
$d$, then a uniform edge $(x,y)$ satisfies
\[
 \E_{(x,y)}\dim P_xK_y\ge\beta\mu(W)-4H/\sqrt d .
\]
\end{lemma}
\begin{proof}
For $L\le W$ let $L_i$ be the image of $L\cap U_i$ in $V_i$ and put
$l_i=\dim L_i$. Filtering $P_xL$ by the subspaces $P_x(L\cap U_i)$ shows
that
\begin{equation}\label{eq:transfer-filter}
 \dim P_xL\ge\sum_i\dim P_{x,i}L_i ,
\end{equation}
since passing to the quotient by $P_xU_{i-1}$ can only decrease each
increment.

\emph{Independent samples.} Let $x_1,\ldots,x_d$ be independent and
uniform, and fix $i$. The row space of $P_{x,i}$ is a random subspace of
the dual space $V_i^*$. By~\eqref{eq:rank-slopes}, applied to annihilators,
it satisfies the hypothesis~\eqref{eq:tensor-hyp} of
Lemma~\ref{lem:tensor} with the parameters $\alpha_i$ and $\xi=0$. Extend
scalars to $\F_q$, where $q\ge\sqrt d$ is a power of two
(Remark~\ref{rem:extension}), and set $b_i=\lfloor d\alpha_i\rfloor$.
If $b_i=0$, take $(V_i^*)^0=\{0\}$ and $e_i=0$. Otherwise apply the
lemma to the $d$ samples with $b_i$ tensor copies and auxiliary
coefficient vectors, and let $e_i$ be the codimension of the resulting
span in $(V_i^*)^{b_i}$. In both cases,
\[
 \E e_i\le v_i\,\E\bigl(b_i-\operatorname{Bin}(d,\alpha_i)\bigr)_+
            +d\alpha_iv_i/q
 \le v_i\bigl(\sqrt{d\alpha_i}+d\alpha_i/q\bigr),
\]
by the variance of the binomial law. Restricting all functionals to $L_i$
maps this span onto a subspace of $(L_i^*)^{b_i}$ of codimension at most
$e_i$, and the image of the summand of the sample $x_j$ has dimension at
most $\dim P_{x_j,i}L_i$. Hence $\sum_j\dim P_{x_j,i}L_i\ge b_il_i-e_i$,
simultaneously for all $L$. With~\eqref{eq:transfer-filter} and
$d\alpha_i-b_i\le\sqrt{d\alpha_i}$ this gives
\[
 \E\max_{L\le W}\Bigl(\sum_i\alpha_il_i
        -\frac1d\sum_{j=1}^d\dim P_{x_j}L\Bigr)
 \le\sum_i\frac{v_i\sqrt{d\alpha_i}+\E e_i}{d}\le\frac{3H}{\sqrt d} .
\]

\emph{The tuple graph.} The maximum above lies in $[0,v]$ and depends
only on the kernels of the sampled maps, of which there are at most
$I=2^{v^2}$. By Lemma~\ref{lem:tv}, if
$d\lambda\sqrt I/2\le\sqrt{\gamma/d}$ then replacing the independent
samples by the $d$ neighbors of a uniform right vertex changes its
expectation by at most $v\sqrt{\gamma/d}\le H/\sqrt d$. Taking $L=K_y$ at
every right vertex $y$, we obtain
\[
 \E_{(x,y)}\dim P_xK_y\ge\E_y\sum_i\alpha_i\,l_i(K_y)-4H/\sqrt d ,
\]
where $l_i(K_y)$ refers to $L=K_y$. Finally, summation by parts
and~\eqref{eq:transfer-hyp} give
\[
 \E_y\sum_i\alpha_i\,l_i(K_y)
 =\alpha_1\E_y\dim K_y+
 \sum_{i<a}(\alpha_{i+1}-\alpha_i)\,\E_y\dim((K_y+U_i)/U_i)
 \ge\beta\mu(W),
\]
because the slopes are nondecreasing.
\end{proof}

\begin{lemma}[Pairs of clouds]\label{lem:rank-pairs}
Suppose now that the maps $P_x$ are indexed by the right vertices of a
tuple graph of right degree two, whose left vertices we call clouds. For a
cloud $z$ let $B_z$ be the stacked map of all $P_x$ at the ports of $z$. If
the base singular value is small enough in terms of $v$ and $\gamma$, then
\[
                    \E_z\rk B_z\ge H/2 .
\]
\end{lemma}
\begin{proof}
Let $B_{z,i}$ denote the map from $V_i$ to $B_zU_i/B_zU_{i-1}$ induced by
$B_z$. Fix $i$ and choose a nonzero $C\le V_i$ that minimizes
$\vartheta=\E_z\dim B_{z,i}C/\dim C$. Write $T_z\le C^*$ for the row space
of the restriction of $B_{z,i}$ to $C$. Then
$\E_z\dim T_z=\vartheta\dim C$, and for every $F\le C^*$ with annihilator
$F^\perp\le C$,
\[
 \E_z\dim(T_z\cap F)
 =\vartheta\dim C-\E_z\dim B_{z,i}(F^\perp)
 \le\vartheta\dim F ,
\]
by the choice of $C$. For independent uniform clouds $z,z'$ this gives
$\E\dim(T_z\cap T_{z'})\le\vartheta^2\dim C$. For the two clouds of a
uniform right vertex the bound increases by at most $(\gamma/2)\dim C$, by
Lemma~\ref{lem:tv} with the labels $T_z$, $I=2^{v^2}$ and
$\lambda\sqrt I\le\gamma/2$.

If $x$ is at a port of $z$, then $P_x$ is a coordinate projection of
$B_z$, so $P_{x,i}$ factors through $B_{z,i}$. Thus the row space of the
restriction of $P_{x,i}$ to $C$ lies in $T_z\cap T_{z'}$ when $z,z'$ are
the two clouds of $x$. By~\eqref{eq:rank-slopes},
\[
 \alpha_i\dim C\le\E_x\dim P_{x,i}C
 \le(\vartheta^2+\gamma/2)\dim C .
\]
As $\alpha_i\ge\gamma$, this gives $\vartheta\ge\sqrt{\alpha_i/2}$, and
hence $\E_z\rk B_{z,i}\ge\vartheta v_i\ge\sqrt{\alpha_i/2}\,v_i$ by the
choice of $C$. Sum over $i$ and use $\rk B_z=\sum_i\rk B_{z,i}$.
\end{proof}

\subsection{A design with packet width linear in the rank}\label{sec:pair-design}

We now construct the code of Theorem~\ref{thm:design} and prove its design
property. Fix $g$, $\rho$ and $r$ as in the theorem and put
\[
 u_0=\rho+g,\qquad \beta=\rho+3g/4,\qquad A=\rho+g/2,\qquad
 \gamma=\frac{g}{256u_0},
\]
\[
 d=\lceil 2^{120}/g^2\rceil,\qquad d'=\lceil\gamma d\rceil,\qquad
 \theta=d'/d\in[\gamma,2\gamma],\qquad b=\lceil 2^{40}r/g\rceil .
\]
All graph degrees, tables and iteration counts below are fixed before the
length grows.

\paragraph{Graphs.}
Take a tuple graph of right degree two with $m$ left vertices, the
\emph{clouds}, where $m$ is a square. Its $mF$ right vertices, where
$F=\Delta^2$, carry the packets of a preliminary code, and each cloud has
$P=2F$ ports. Choose its base singular value $\lambda$ small enough for
Lemma~\ref{lem:rank-pairs} in dimensions up to $r$, with
$\lambda^2\le2^{-20}\gamma^2$. Take two further tuple graphs, one with the
$mF$ packets as left vertices and right degree $d$, and one with the $m$
clouds as left vertices and right degree $d'$. Choose their multiplicities
so that both have the same number $n_0=mFW_0$ of right vertices, the
\emph{output positions}, and identify the two right sides. Their left
degrees are
\[
 D=dW_0\qquad\text{and}\qquad D'=d'FW_0=\theta DF .
\]
Their base singular values are small enough for
Lemma~\ref{lem:rank-transfer} in dimensions up to $r$, with the lower bound
$\gamma$ in~\eqref{eq:rank-floor}, and their squares are at most $1/d$ and
$1/d'$, respectively. Here $W_0$ can be any sufficiently large multiple of
a fixed integer. Finally let $k=\lfloor(\rho+g/4)Db\rfloor$.

\paragraph{Two finite linear maps.}
Each packet has $k$ bits. A binary linear map
$c=(c_i)_{i\le D}\colon\F_2^k\to(\F_2^b)^D$ encodes a packet into $D$
\emph{primary} entries of $b$ bits, and a binary linear map
$f=(f_j)_{j\le D'}\colon(\F_2^k)^{P}\to(\F_2^b)^{D'}$ encodes the packets
at the ports of a cloud into $D'$ \emph{auxiliary} entries. For a linear
map $X$ from a binary space to $\F_2^k$ define the \emph{cost}
\[
 e(X)= A\rk X-\frac1D\sum_{i=1}^D\dim(\operatorname{im}X\cap\ker c_i).
\]

\begin{lemma}[The two maps]\label{lem:pair-local}
For all sufficiently large $D$ the maps $c$ and $f$ can be chosen so that
the following holds for every $1\le v\le r$ and all linear maps
$X_1,\ldots,X_P\colon\F_2^v\to\F_2^k$, with stacked map
$B=(X_1,\ldots,X_P)$.
\begin{enumerate}[label=(\roman*)]
\item Every cost $e(X_a)$ is nonnegative. In particular $c$ is injective.
\item The auxiliary map satisfies
\begin{equation}\label{eq:pair-local}
 \frac1{D'}\sum_{j=1}^{D'}\dim(\operatorname{im}B\cap\ker f_j)
 \le \frac{D}{D'}\sum_{a=1}^{P}e(X_a)+\frac{g}{16}\rk B .
\end{equation}
\end{enumerate}
\end{lemma}
\begin{proof}
Choose $c$ uniformly. There are at most $2^{kj+v^2}$ maps
$X\colon\F_2^v\to\F_2^k$ of rank $j\ge1$, since such a map is determined
by a basis of its image and by the coordinates in it of the images of the
basis vectors of $\F_2^v$. There are at most $2^{Dj^2}$ ways to prescribe
subspaces of this image on which the respective $c_i$ vanish. If the
dimensions of these subspaces sum to $l$, then all the $c_i$ vanish as
prescribed with probability $2^{-bl}$. Hence the expected number of maps
$X$ of rank $j$ for which the sum in $e(X)$ equals $l$ is at most
\[
 2^{kj+v^2+Dj^2-bl}
 \le 2^{Db(Aj-l/D)-gDbj/8}
\]
for sufficiently large $D$, because $k\le(A-g/4)Db$ and
$j\le r\le gb/16$. By Markov's inequality and a union bound over $v$, $j$
and $l$, with probability $1-o(1)$ the number of such maps is at most
$2^{Db(Aj-l/D)}$ for all $v,j,l$ simultaneously. In particular there is no
such map when $Aj<l/D$, which is~(i), and injectivity is the case of rank
one.

Fix such a map $c$ and choose $f$ uniformly. For prescribed ranks and sums
at the $P$ ports, the bound just proved leaves at most
$2^{Db\sum_ae(X_a)}$ tuples $(X_a)$. For a tuple with $h=\rk B>0$, there
are at most $2^{D'h^2}$ ways to prescribe subspaces of
$\operatorname{im}B$ on which the respective $f_j$ vanish. If their
dimensions violate~\eqref{eq:pair-local}, then all the $f_j$ vanish as
prescribed with probability less than
$2^{-Db\sum_ae(X_a)-bD'gh/16}$. Since $h\le r\le gb/32$ and the number of
profiles of ranks and sums is polynomial in $D$ for fixed $P$ and $r$, the
union bound is $o(1)$. For $h=0$ there is nothing to prove.
\end{proof}

\paragraph{The code.}
Let $r_0\ge r$ be a fixed integer, specified in
Section~\ref{sec:pair-alg}. For the design property $r_0=r$ suffices.
Take the code of Proposition~\ref{prop:wide} of length $mF$ with rate
$1-4\gamma$, gap $\gamma$ and rank limit $r_0$, so that its loss is at most
$1-3\gamma$ through rank $r_0$. Use the largest packet width that the
proposition permits and that is at most $k$, and add zero bits to reach
$k$. For large $W_0$ this costs $o(1)$ in the rate. The resulting
\emph{preliminary code} over packets of $k$ bits has rate at least
$1-5\gamma$, and it keeps the loss and the decoder, which ignores words
with invalid padding. Apply $c$ to every packet and write the $D$
resulting entries on the ports of the packet in the first sampler. Apply
$f$ to the $P$ packets at the ports of every cloud, with repetitions, and
write the $D'$ resulting entries on the ports of the cloud in the second
sampler. The symbol at an output position consists of its $d$ primary and
$d'$ auxiliary entries, that is, of
\[
 (d+d')b=O(r/g^3)\quad\text{bits}.
\]
All primary entries are present and $c$ is injective, so the encoding is
invertible on its image. For large $W_0$ its rate is at least
\[
 \frac{(1-5\gamma)(\rho+g/5)}{1+2\gamma}>\rho,
\]
since $7\gamma u_0<g/5$. For a prescribed length $n$, use the largest
square $m$ with $n_0\le n$ and append zero symbols. The padded fraction is
$o(1)$.

\paragraph{The design inequality.}
We show that the unpadded code has loss at most $\beta$ through rank $r$.
The remaining slack absorbs the padding. Suppose not, and let $W$ be a
violating space of minimum dimension $v\le r$. Identify $W$ with $\F_2^v$,
and let $K_y\le W$ be the kernel on $W$ of the coordinate map at an output
position $y$. Subtracting the design inequality for a proper subspace $U$
from the violation for $W$ shows that
\[
 \E_y\dim((K_y+U)/U)\ge\beta(v-\dim U)\qquad(U\le W),
\]
which is the hypothesis~\eqref{eq:transfer-hyp}.

Let $X_x\colon W\to\F_2^k$ be the map to the preliminary packet $x$, and
let $B_z$ be the stack of these maps at the ports of a cloud $z$. Both
families satisfy~\eqref{eq:rank-floor} with the lower bound $\gamma$: the
first by the loss of the preliminary code, and the second because the rank
of a stack on a subspace is at least the average rank of its components.
Let $H$ be the sum of the square roots of the slopes of the first family,
as in Section~\ref{sec:rank-transfer}, and put $T=\E_z\rk B_z$. Then
$T\ge H/2$ by Lemma~\ref{lem:rank-pairs}, and $T\ge\gamma v>0$.

At a port of a packet $x$ in the first sampler, the corresponding map
$c_i$ kills $X_xK_y$, where $y$ is the output position of the port. By
Lemma~\ref{lem:rank-transfer},
\[
 \E_x e(X_x)\le (A-\beta)\,\E_x\rk X_x+4H/\sqrt d
                       \le 8T/\sqrt d .
\]
Similarly, at a port of a cloud $z$ in the second sampler the
corresponding map $f_j$ kills $B_zK_y$. The sum of the square roots of the
slopes of the family $(B_z)$ is at most $\sqrt{vT}\le T/\sqrt\gamma$, by
the Cauchy--Schwarz inequality. Lemma~\ref{lem:rank-transfer} for this
family and the second sampler, then~\eqref{eq:pair-local} and regularity,
give
\[
 \left(\beta-\frac4{\sqrt{\gamma d'}}\right)T
 \le \E_{(z,y)}\dim B_z K_y
 \le \frac{2}{\theta}\,\E_x e(X_x)+\frac{g}{16}T
 \le \left(\frac{16}{\gamma\sqrt d}+\frac{g}{16}\right)T .
\]
This is impossible, because $\beta\ge3u_0/4$, $g\le u_0$,
$d'\ge\gamma d$ and $\gamma\sqrt d\ge2^{52}/u_0$.

\subsection{Recovery for the design with paired clouds}\label{sec:pair-alg}

It remains to prove the recovery assertion of Theorem~\ref{thm:design}. A
separate algorithm is needed because the right degree $d$ is too small to
discard all packets of low primary agreement at once. Assume that
$\rho+2g\le1$ and $l=\lfloor gr/4\rfloor\ge1$, and project the input
lists, of size at most $l$, onto every primary and auxiliary entry. For a
value $w\in\F_2^k$ of a packet, let $a$ be the agreement of $c(w)$ with the
projected primary lists of that packet, and call $(A-a)_+$ the
\emph{deficit} of the value. Put
\[
 \tau=2^{-20}g,\qquad j_0=\lceil2^{20}r\rceil .
\]

\begin{lemma}[Extensions at a cloud]\label{lem:pair-extend}
The maps of Lemma~\ref{lem:pair-local} can be chosen so that, in addition,
the following holds for any projected lists at a cloud. For every set of
its ports and every assignment of values to these ports, at most $2^{j_0}$
assignments of values to all $P$ ports extend it in such a way that
\begin{enumerate}[label=(\roman*)]
\item the deficits at the other ports sum to at most $P\tau$, and
\item the auxiliary encoding has agreement at least $u_0/2$ with the
auxiliary lists.
\end{enumerate}
\end{lemma}
\begin{proof}
We first require that every set of rows of the $Db\times k$ binary matrix
of $c$ has rank at least the smaller of its size and $k$, minus
$\lceil(Db)^{2/3}\rceil$. For a uniform matrix this holds with probability
$1-o(1)$. Indeed, $\F_2^n$ has at most $4\cdot2^{j(n-j)}$ subspaces of
dimension $j$. Hence a fixed set of rows has a rank deficiency of at least
$j$ with probability at most $4\cdot 2^{-j^2}$, by a union bound over the
$j$-dimensional subspaces of its left or right kernel, whichever lives in
the smaller dimension. Sum over the $2^{Db}$ sets of rows.

By monotonicity we may enlarge all lists to size $l$. Subtract the
prescribed values, extended by zero, from all extensions, and translate
the auxiliary lists accordingly, which is possible because $f$ is linear.
The translated extensions vanish at the prescribed ports. It therefore
suffices to show that, with probability $1-o(1)$ over $f$, no $j_0$
linearly independent tuples that vanish on a common set of ports satisfy
(i) and (ii) for common lists, where the auxiliary lists are now
arbitrary. Describe such a configuration as follows. The primary lists at
the $P$ ports take at most $bDPl$ bits. For each of the $j_0P$ values,
record at every entry a miss or the index of the list element that it
hits, in $D\log(1+l)$ bits. The values at the prescribed ports are known
zeros and require no further bits. At each remaining port, the rank
condition determines a value of deficit $e$ using at most $Dbe+o(D)$
further bits, because $k\le ADb$. The auxiliary lists take $bD'l$ bits. In total the
configurations are described by at most
\[
 bDPl + DPj_0\log(1+l)+bDPj_0\tau + bD'l+o(D)
\]
bits, where the term $o(D)$ includes the choice of the ports and the
numbers of hits. For a uniform $f$, the outputs on $j_0$ independent
tuples are independent and uniform, and they all satisfy (ii) with
probability at most
\[
 \bigl[2^{D'}(l/2^b)^{u_0D'/2}\bigr]^{j_0}
 \le 2^{-bu_0D'j_0/3},
\]
as $bu_0\ge2^{40}r$ and $\log(1+l)\le r$. Dividing the number of
description bits by $bDPj_0$ gives at most
$2l/j_0+r/b+\tau+o(1)<g/2^{16}$, whereas
$u_0D'/(3DP)=u_0\theta/6\ge g/1536$. Hence the union bound is $o(1)$, and
all requirements on $c$ and $f$ can be imposed simultaneously by a finite
search. The translated extensions then span a space of dimension less than
$j_0$.
\end{proof}

\paragraph{Successive rounds.}
The decoder keeps a list of suggested values at every packet, initially
empty. In each round, at every cloud, it tries every set of ports and every
assignment of earlier suggestions to these ports, enumerates the extensions
of Lemma~\ref{lem:pair-extend}, and adds their values to the lists of the
packets at the ports. Earlier suggestions are retained. After $i$ rounds
the lists have size at most $K_i$, where
\[
 K_0=0,\qquad
 K_{i+1}=K_i+2(1+K_i)^P2^{j_0}.
\]
Let $T_0$ be the least integer with $4^{-T_0}<\gamma/4$, and fix the rank
limit $r_0=\max\{r,\lceil4K_{T_0}/\gamma\rceil\}$ of the preliminary code.
It does not depend on $k$ or $W_0$.

Fix a qualifying word. Its agreement before padding is at least
$\rho+7g/4$ for large lengths. Let $e_x$ be the deficit of its true value
at a packet $x$. By~\eqref{eq:sharpvar}, $\E_xe_x^2\le2/d$, and the
fraction of clouds at which its auxiliary agreement is below $u_0/2$ is at
most $8/(u_0d')\le2^{-30}\gamma$, because $u_0d'\ge gd/256$ and
$\gamma\ge g/256$. Suppose that before some round a fraction $p$ of the
packets lack the true value among their suggestions. By the Cauchy--Schwarz
inequality, the mean over the clouds of the sum of the deficits $e_x$ at
the ports of these packets is at most $P\sqrt{2p/d}$. Hence, except at a
fraction
\[
             \phi\le 2^{-30}\gamma+\tau^{-1}\sqrt{2p/d}
\]
of the clouds, the true values at the other ports extend to the true tuple
within the bounds of Lemma~\ref{lem:pair-extend}, and the round adds the
true value at every port of the cloud. A packet stays unresolved only if
both of its clouds are exceptional. By the second moment of the density of
the exceptional clouds among the neighbors of a center, this happens for
at most a fraction $\phi^2+\lambda^2\le p/4+\gamma/8$ of the packets. After
$T_0$ rounds the unresolved fraction is therefore less than $\gamma$.

Now run the decoder of the preliminary code at agreement $1-2\gamma$ on the
lists of suggestions, which is legitimate by the choice of $r_0$, and
verify its answers on the whole word. All other operations take constant
time per vertex for fixed parameters. Finally, by Lemma~\ref{lem:hits} for
the padded code, the qualifying messages span a space of dimension at most
$l/g<r$. This completes the proof of Theorem~\ref{thm:design}.

\section*{Acknowledgments}
We thank Nikhil Shagrithaya and Jonathan Mosheiff for enjoyable and insightful discussions on list-recovery with AEL.

\section*{AI Disclosure}

Successive Pro versions of GPT-5, and more recently GPT-6 Astra Pro and GPT-6.3 Astra Ultra (OpenAI), were used to assist in developing and verifying mathematical arguments and refining the exposition. Claude Fable~5.2 (Anthropic) was used for editorial assistance. The author takes responsibility for the mathematical correctness and other aspects of the paper.

\phantomsection

\clearpage
\appendix

\section{Explicit evasive message sets}\label{sec:graph}

This appendix supplies the construction behind
Lemma~\ref{lem:evasive-ingredient}. Explicit sets of the optimal order
$O(r/\eta)$ were announced earlier by Brakensiek et
al.~\cite[pp.~19--20]{B}, and we do not claim priority for this order; see
Section~\ref{sec:intro-evasive}. Our list-recovery argument uses only the
order of the affine-flat intersection bound and suitable encoding and
membership algorithms; see Lemma~\ref{lem:rank-density} and the discussion
after it. Theorem~\ref{thm:ses} below is sharper: it attains the bound of
random sets with deletions, and Appendix~\ref{sec:converse} shows that the
leading term $r/\eta$ is optimal as $r\to\infty$ with
$\log(1/\eta)=o(r)$, for sufficiently large $N$
(Corollary~\ref{cor:asymptotic}). Neither refinement is needed for the
list-recovery argument.

In the statement, a $t$-space is a linear subspace of dimension $t$, a
$t$-flat is an affine subspace of dimension $t$, and an injection is
\emph{systematic} if the message can be read off from a fixed set of
coordinates of its image.

\begin{theorem}[Explicit subspace evasion]\label{thm:ses}
Fix $r\ge1$ and $0<\eta<1$. For every sufficiently large $N$ and
every finite field $\F_q$ there is an explicit systematic injection
$\F_q^k\to\F_q^N$ with $k\ge(1-\eta)N$. Its image $A$ omits zero
and satisfies
\[
\begin{aligned}
 |A\cap W|&\le 1+\lfloor(t-1)/\eta\rfloor
 &&\text{for every linear $t$-space, $1\le t\le r$,}\\
 |A\cap W|&\le 1+\lfloor t/\eta\rfloor
 &&\text{for every affine $t$-flat, $0\le t<r$.}
\end{aligned}
\]
For fixed $q$ the description, evaluation, inversion on the image
and membership take deterministic $\widetilde O_{q,r,\eta}(N)$ time.
For $q$ polynomial in $N$ they take polynomial time for fixed $r,\eta$.
The near-linear bound also holds for a choice of powers of two
$q=\Theta_{r,\eta}(N)$; see Lemma~\ref{lem:field}.
\end{theorem}

Section~\ref{sec:evasion-context} derives the random bound and compares
the theorem with earlier bounds. The proof begins with a polynomial graph
over a large extension $\KK/\F_q$. A configuration of bounded rank on the
graph imposes polynomial relations on its coefficients. To reach the bound
given by random sampling followed by deletion, we distinguish one point of
the configuration and keep its input among the variables on which a
relation is sought (Section~\ref{sec:obstruction}). We then select graph
inputs that exclude all such relations, and the selection leaves all but a
bounded number of the input coordinates free
(Section~\ref{sec:selecting}). Section~\ref{sec:specialization} specializes
the parameters, constructs the field and bounds the running time.

The notation of this section is self-contained. The letters $P$, $Q$, $J$,
$D$, $\Delta$, $M$, $C$ and $G$ denote the quantities listed in
Table~\ref{tab:evasion-params} and are unrelated to the parameters of
Section~\ref{sec:construction}. The symbols of Table~\ref{tab:notation} keep
their meaning.

\subsection{The random bound and earlier constructions}\label{sec:evasion-context}

Let $0<\eta<1$. For sets $A\subseteq\F_q^N$ of size at least
$q^{(1-\eta)N}$, whether the
subspaces are linear or affine matters at the level of precision we aim
for. An affine $t$-flat lies in a linear space of dimension at most $t+1$,
so a bound for linear $(t+1)$-spaces implies the same bound for affine
$t$-flats, and we state both.

\paragraph{What random sets achieve.}
Sample the points of $\F_q^N$ independently at density $2q^{-\eta N}$ and
fix $t\ge1$. For $m=2+\lfloor(t-1)/\eta\rfloor$, the expected number of
$m$-tuples of distinct sampled points that lie in a common linear $t$-space
is at most
\[
   q^{Nt+tm}\bigl(2q^{-\eta N}\bigr)^m=o\bigl(q^{(1-\eta)N}\bigr),
\]
because $\eta(m-1)>t-1$. In expectation, deleting one point of each
such tuple for all $t\le r$, and the origin, leaves at least
$q^{(1-\eta)N}$ points for large $N$. Hence some set of at least this size has at most
$1+\lfloor(t-1)/\eta\rfloor$ points on every linear $t$-space,
simultaneously for all $t$ up to any fixed $r$. We call this the
\emph{random bound}.

\paragraph{Comparison with earlier bounds.}
Dvir and Lovett~\cite[Theorems~1 and~3.2]{DL} gave explicit
subspace-evasive sets with at most $(r/\eta)^r$ points on every affine
$r$-flat under their divisibility, field and degree hypotheses. Ben-Aroya and
Shinkar~\cite[Theorem~1.2]{BS} obtained $(2/\eta)^r$ for $\eta<1/2$.
Both bounds grow at least exponentially in $r$. The sets of Brakensiek et
al.~\cite[Theorem~2]{B} have at most
$O((r/\eta)\min\{r,\log(r/\eta)\})$ points on every linear $r$-space, which is
within a logarithmic factor of the random bound, and the authors ask for an
explicit construction that matches the bound $O(r/\eta)$ of the
probabilistic method~\cite[Question~1]{B}. In the same
paper~\cite[pp.~19--20]{B} they announce such a construction, found by GPT-6
using a different approach, and state that the construction and its proof
will be reported in separate work; see Section~\ref{sec:intro-evasive}.

Table~\ref{tab:evasion} compares Theorems~\ref{thm:ses}
and~\ref{thm:converse} with earlier upper and lower bounds. The upper
bound of Theorem~\ref{thm:ses} need not be exact in
every finite dimension. Over $\F_2$, for example, an affine $t$-flat has
only $2^t$ points. Even over large fields, F\"uhrer and
Taranchuk~\cite[Theorem~1.1]{FT} give sets of the required size with
only $O(\eta^{-1/2})$ points per affine line for fixed $\eta$ and
sufficiently large $q,N$.

\begin{table}[t]
\centering\small
\begin{tabular}{@{}lll@{}}
\toprule
Source & Points on an $r$-space & Remarks\\
\midrule
\multicolumn{3}{@{}l}{\emph{Upper bounds for sets of size at least $q^{(1-\eta)N}$}}\\[1pt]
Random sampling with deletions & $1+\lfloor(r-1)/\eta\rfloor$ & not explicit\\
Dvir--Lovett~\cite{DL} & $(r/\eta)^r$ & see~\cite[Theorem~3.2(2)]{DL}\\
Ben-Aroya--Shinkar~\cite{BS} & $(2/\eta)^r$ & explicit, $\eta<1/2$\\
Brakensiek et al.~\cite{B} & $O\bigl((r/\eta)\min\{r,\log(r/\eta)\}\bigr)$ & explicit\\
Brakensiek et al.~\cite[pp.~19--20]{B} & $O(r/\eta)$ & explicit; announced, proof to appear\\
Theorem~\ref{thm:ses} & $1+\lfloor(r-1)/\eta\rfloor$ & explicit, near-linear time\\
\midrule
\multicolumn{3}{@{}l}{\emph{Lower bounds for all sets of size at least $q^{(1-\eta)N}$, $N$ large}}\\[1pt]
Ben-Aroya--Shinkar~\cite{BS} & $\Omega_c(r/\eta)$ & $\eta<3/5$, $1/\eta\le r^c$\\
Sudakov--Tomon~\cite[Theorem~1.1]{ST} & $(r-1-\log(1/\eta))/(8\eta)$ & $\eta<1/20$\\
Theorem~\ref{thm:converse} & $(r-d-6\sqrt{r-d})/\eta$ & $r>d$\\
\bottomrule
\end{tabular}
\caption{All bounds are on the maximum intersection with a linear $r$-space.
The Sudakov--Tomon lower bound is stated for affine flats and is transferred
by taking the linear span of an affine $(r-1)$-flat, when the bound is
positive. The upper bounds
of~\cite{DL,BS} also hold for affine flats. The bound of~\cite[Theorem~1.3]{BS} is for fixed
$c$ and sufficiently large $r$. Here $d$ is as in Theorem~\ref{thm:converse}.}
\label{tab:evasion}
\end{table}

\subsection{Proof overview: a relation through one distinguished point}
\label{sec:overview-evasion}

\paragraph{A polynomial graph.}
Let $\KK$ be an extension of $\F_q$ of degree $m$ and let $g\colon \KK^a\to \KK^b$
be a polynomial map whose coefficients $\mathbf c\in \KK^P$ are parameters to
be chosen. Written in $\F_q$-coordinates, the graph
$\{(x,g(x)):x\in \KK^a\}$ is a subset of $\F_q^{m(a+b)}$ of size
$q^{ma}$. Its density loss is $b/(a+b)=1/\sigma$, where the slope
$\sigma=(a+b)/b$ will be slightly larger than $1/\eta$.

\paragraph{A dimension count.}
Suppose that $w$ distinct points of the graph lie in an $\F_q$-linear space $W$
of dimension~$t$. Such a configuration is described by a basis of $W$, which
has $(a+b)t$ coordinates in $\KK$, and by a fixed matrix of coefficients over
$\F_q$ that expresses the $w$ points in this basis. It must satisfy $bw$
equations, one for every output coordinate of every point. A linear form
separating the inputs gives an invertible Vandermonde minor in each
output block (Proposition~\ref{prop:forbid}). We can thus solve for $bw$
coefficients in terms of the remaining $P-bw$ parameters and the basis.
The vector $\mathbf c$ is a function of only $P-bw+(a+b)t$ free
quantities. If this number is smaller than $P$, that is, if $w>\sigma t$,
the coefficient vectors that admit such a configuration satisfy a nontrivial
polynomial relation, and coefficients without such relations admit none.
This count gives the bound $\lfloor\sigma t\rfloor$.
It misses the random bound $1+\lfloor\sigma(t-1)\rfloor$
by an additive term of about $1/\eta$.

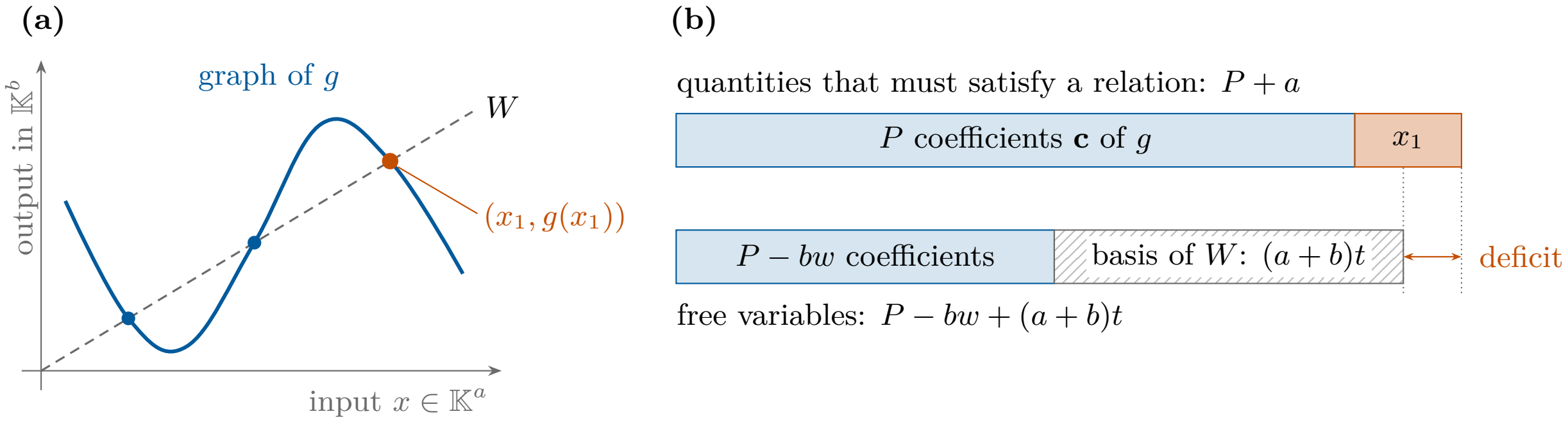
\begin{figure}[t]
\centering
\begin{tikzpicture}[font=\footnotesize]
\begin{scope}
\node[font=\footnotesize\bfseries, anchor=west] at (-0.35,3.6) {(a)};
\draw[-{Stealth[length=4pt]}, figgrey] (-0.2,0) -- (4.75,0);
\draw[-{Stealth[length=4pt]}, figgrey] (0,-0.2) -- (0,3.2);
\node[text=figgrey, anchor=north east] at (4.75,-0.05) {input $x\in \KK^a$};
\node[text=figgrey, anchor=east, rotate=90] at (-0.2,3.15) {output in $\KK^b$};
\draw[figgrey, densely dashed, semithick] (0,0) -- (4.45,2.67);
\node[anchor=west] at (4.45,2.72) {$W$};
\draw[figblue, line width=1.1pt] plot[smooth, tension=0.65] coordinates
  {(0.25,1.75) (0.9,0.54) (1.5,0.25) (2.2,1.32) (2.9,2.55) (3.6,2.16) (4.35,1.0)};
\node[text=figblue, anchor=south] at (2.35,2.75) {graph of $g$};
\fill[figblue] (0.9,0.54) circle (2pt);
\fill[figblue] (2.2,1.32) circle (2pt);
\fill[figorange] (3.6,2.16) circle (2.4pt);
\draw[figorange, thin] (3.68,2.1) -- (4.5,1.62);
\node[anchor=west, text=figorange, inner sep=1pt] at (4.52,1.58) {$(x_1,g(x_1))$};
\end{scope}
\begin{scope}[xshift=6.55cm, yshift=0.1cm]
\node[font=\footnotesize\bfseries, anchor=west] at (-0.2,3.5) {(b)};
\node[anchor=west, inner sep=0pt] at (0,2.85) {quantities that must satisfy a relation: $P+a$};
\draw[fill=figblue!16, draw=figblue] (0,2.0) rectangle (7.0,2.55);
\node at (3.5,2.275) {$P$ coefficients $\mathbf c$ of $g$};
\draw[fill=figorange!30, draw=figorange] (7.0,2.0) rectangle (8.1,2.55);
\node at (7.55,2.275) {$x_1$};
\draw[fill=figblue!16, draw=figblue] (0,0.8) rectangle (3.9,1.35);
\node at (1.95,1.075) {$P-bw$ coefficients};
\draw[draw=figgrey, pattern=north east lines, pattern color=figgrey!45] (3.9,0.8) rectangle (7.5,1.35);
\node[fill=white, inner sep=1.5pt] at (5.7,1.075) {basis of $W$: $(a+b)t$};
\node[anchor=west, inner sep=0pt] at (0,0.45) {free variables: $P-bw+(a+b)t$};
\draw[figgrey, densely dotted] (7.5,0.7) -- (7.5,2.0);
\draw[figgrey, densely dotted] (8.1,0.7) -- (8.1,2.0);
\draw[{Stealth[length=3pt]}-{Stealth[length=3pt]}, figorange] (7.5,1.075) -- (8.1,1.075);
\node[anchor=west, text=figorange] at (8.15,1.075) {deficit};
\end{scope}
\end{tikzpicture}
\caption{The distinguished point. (a)~A forbidden configuration: $w$ points
of the graph of $g$ in an $\F_q$-linear $t$-space $W$, one of which is taken
as the first basis vector of~$W$. (b)~Solving the graph equations for $bw$
coefficients expresses the $P+a$ entries of $(\mathbf c,x_1)$ through
$P-bw+(a+b)t$ free variables. A relation is forced when there are fewer
variables than entries, that is, when $w>1+\sigma(t-1)$ with
$\sigma=(a+b)/b$. Without $x_1$ the same count needs $w>\sigma t$.}
\label{fig:ledger}
\end{figure}

\paragraph{The distinguished point.}
The loss comes from insisting that no configuration exists at all. We
instead imitate alteration: identify the inputs that can occur in a
forbidden configuration, and encode systematically into the remaining
inputs. The crucial observation is that marking a point gives more
quantities on which to force a relation, without adding free variables. Choose the basis of $W$ so that its first vector is one of the $w$
points, say $(x_1,g(x_1))$. The input $x_1$ is then itself among the free
quantities, and the same elimination expresses the $P+a$ entries of the pair
$(\mathbf c,x_1)$ through $P-bw+(a+b)t$ quantities
(Figure~\ref{fig:ledger}). A polynomial relation of bounded degree on
$(\mathbf c,x_1)$ is therefore forced as soon as
\[
     P-bw+(a+b)t<P+a,\qquad\text{that is,}\qquad w>1+\sigma(t-1).
\]
So we keep only those graph points $(x,g(x))$ for which the pair
$(\mathbf c,x)$ satisfies no nonzero polynomial relation of bounded degree
over $\F_q$. No $t$-space can then contain $2+\lfloor\sigma(t-1)\rfloor$
kept points, because the first of them would be a distinguished point with
a forbidden relation. This is Proposition~\ref{prop:forbid}.

\paragraph{Keeping most inputs.}
Two things remain. Coefficients without low-degree relations are obtained
explicitly as high powers $\theta^{(D+1)^i}$ of an element $\theta$ of large
degree over $\F_q$. The more delicate point is that not every input $x$ can
be kept. For instance $x=0$ never can, and the kept inputs must form a set
that is large and easy to encode into. Lemma~\ref{lem:translations} shows
that $a+1$ fixed translations suffice: if
$(\mathbf c,\tau_1,\ldots,\tau_a)$ satisfies no relation of a larger
bounded degree, then for \emph{every} $y\in \KK^a$ at least one of
$y,y+\tau_1,\ldots,y+\tau_a$ can be kept. The reason is again a count. If
all $a+1$ points were excluded, each would lie on a hypersurface, which
leaves $a(a+1)-(a+1)=a^2-1$ degrees of freedom. This is fewer than the
$a^2$ coordinates of the differences $\tau_1,\ldots,\tau_a$, which would
therefore satisfy a relation. Reserving $a$ base-field coordinates in each
component of $y$ to record which translation was used makes the encoding
systematic and injective, at a cost of only $a^2$ of the $am$ message
coordinates.

\subsection{The obstruction at a distinguished point}\label{sec:obstruction}

Throughout the section $r$ and $\eta$ are fixed.
Choose positive integers $a,b$ such that
\begin{equation}\label{eq:choice}
 \frac1\eta<\sigma:=\frac{a+b}{b}<\min_{1\le j\le r}
                  \frac{\lfloor j/\eta\rfloor+1}{j}.
\end{equation}
The interval is nonempty. Thus $\lfloor\sigma j\rfloor=\lfloor j/\eta\rfloor$
for $0\le j\le r$. The intersection bounds depend on $\eta$ only through
these finitely many floors. The choice of $a,b$ and the dimension
threshold can also depend on the slack in~\eqref{eq:choice}.

\begin{definition}[Independence through a degree]\label{def:independent}
A tuple in $\KK^p$ is \emph{independent through degree $D$ over $F$},
for a subfield $F\subseteq \KK$, if the values of all monomials in its
entries of total degree at most $D$, including the constant monomial,
are linearly independent over $F$. Equivalently, no nonzero polynomial
over $F$ of total degree at most $D$ vanishes on the tuple.
\end{definition}

The elementary elimination lemma below gives a relation with degree
bounded solely by the number of formal variables and the degrees of the
rational functions. This uniform bound permits the finite-field
specialization in Section~\ref{sec:specialization}.

\begin{lemma}[Elimination by counting]\label{lem:elim}
Suppose $p$ rational functions over $F$ in at most $p-1$ variables
have a common nonzero denominator and all their numerators and the
denominator have total degree at most $\Delta\ge1$.
Some nonzero polynomial over $F$ of degree at most $p(2\Delta)^p$
vanishes on the tuple of their values wherever defined, over any
extension of $F$.
\end{lemma}
\begin{proof}
Set $D=p(2\Delta)^p$. Substitute the functions into all
$\binom{D+p}p$ monomials of degree at most $D$, and clear the
denominator to power $D$. The results lie in a space of dimension
at most $\binom{\Delta D+p-1}{p-1}$. The first number is larger, as
seen by comparing $D^p/p!$ with
$(2\Delta D)^{p-1}/(p-1)!$. A linear dependence gives the claim.
\end{proof}

\paragraph{The graph.}
For $1\le t\le r$ put
\[
 M_t=2+\lfloor\sigma(t-1)\rfloor,\qquad M=M_r,\qquad
 \mu=1+(a-1)\binom M2.
\]
Use parameters $\mathbf c=(z_j,c_{vje})$ in $\KK$, of total number
$P=\mu+b\mu M$, to define $g:\KK^a\to \KK^b$ by
\[
 \lambda_j(x)=\sum_{\iota=1}^a z_j^{\iota-1}x_\iota,\qquad
 g_v(x)=\sum_{j=1}^{\mu}\sum_{e=0}^{M-1}c_{vje}\lambda_j(x)^e
 \quad(1\le v\le b).
\]
With distinct $z_j$, some $\lambda_j$ separates any given set of
at most $M$ distinct inputs. Each pair excludes at most $a-1$ slopes
by the univariate root bound. Define
\[
 \Delta=2(a+1)(M+1)^2,\qquad J=(P+a)(2\Delta)^{P+a}.
\]

Table~\ref{tab:evasion-params} lists the parameters of this section for
reference. All of them depend only on $r$ and $\eta$, except the degree $m$
of the extension $\KK/\F_q$, which grows with $N$.

\begin{table}[htbp]
\centering\small
\begin{tabular}{@{}lll@{}}
\toprule
Symbol & Value & Role\\
\midrule
$a$, $b$, $\sigma$ & $\sigma=(a+b)/b$ as in~\eqref{eq:choice} & input and output dimensions of $g$; slope\\
$M_t$, $M$ & $2+\lfloor\sigma(t-1)\rfloor$, $M_r$ & excluded number of points on a $t$-space\\
$\mu$ & $1+(a-1)\binom M2$ & number of linear forms $\lambda_j$\\
$P$ & $\mu+b\mu M$ & number of parameters $\mathbf c$ of $g$\\
$\Delta$ & $2(a+1)(M+1)^2$ & degree bound in the elimination\\
$J$ & $(P+a)(2\Delta)^{P+a}$ & degree of independence required of $(\mathbf c,x)$\\
$Q$, $G$, $C$ & $P+a^2$, $(J+1)^a$, $4(a+1)JG$ & auxiliary quantities of Lemma~\ref{lem:translations}\\
$D$ & $2Q!\,C^{Q+a+1}$ & degree of independence required of $(\mathbf c,\tau_1,\ldots,\tau_a)$\\
$m$ & $[\KK:\F_q]$, in the range~\eqref{eq:taginterval} & degree of the extension field\\
\bottomrule
\end{tabular}
\caption{Parameters of Appendix~\ref{sec:graph}.}
\label{tab:evasion-params}
\end{table}

\begin{proposition}[Distinguished point]\label{prop:forbid}
Let $F\subseteq \KK$ be any subfield. Keep the graph points $(x,g(x))$
for which $(\mathbf c,x)$ is independent through degree $J$ over $F$.
The resulting set omits zero and meets each $F$-linear $t$-space in
at most $1+\lfloor\sigma(t-1)\rfloor$ points for $1\le t\le r$.
\end{proposition}
\begin{proof}
Any retained point has $x\ne0$, and its existence implies that the
slopes are distinct. Suppose $w=M_t$ distinct retained points lie
in a $t$-space. Write their coordinates in an $F$-basis of that space
as the rows of $\Gamma\in F^{w\times t}$, taking the first point as
the first basis vector. For some $X\in \KK^{t\times a}$ and
$Y\in \KK^{t\times b}$ we then have
\[
       x_i=(\Gamma X)_i,\qquad g(x_i)=(\Gamma Y)_i,
       \qquad x_1=X_1 .
\]
Here a subscript on a matrix denotes a row. The inputs are distinct
because the points lie on a graph. This is the parameterization of the
forbidden configuration; the basis contains the distinguished point.

\paragraph{Vandermonde elimination.}
Fix $\Gamma$ and a separating index $j$. For each $v$ solve the $w$
equations for the $w$ coefficients $c_{vje}$ with $0\le e<w$.
The common coefficient matrix is Vandermonde on the
$\lambda_j(x_i)$. Its determinant is nonzero at the configuration,
so it is a nonzero polynomial in the formal variables. Cramer's rule
expresses the $P+a$ entries of $(\mathbf c,X_1)$ as rational functions
over $F$ of the remaining parameters and entries of $X,Y$.
\paragraph{Dimension deficit.}
The number of variables is
\[
       P-bw+(a+b)t<P+a,
       \qquad\text{since}\qquad w>1+\sigma(t-1).
\]
The common denominator is the Vandermonde determinant, used also for
the unchanged parameters and $X_1$. Every matrix entry, including a
replacement column, has degree at most $aM+1$ in these variables.
Thus $\Delta$ bounds the numerator and denominator degrees.
Lemma~\ref{lem:elim} gives a nonzero relation of degree at most $J$
on $(\mathbf c,x_1)$, a contradiction.
\end{proof}

\subsection{Selecting inputs with a bounded number of translations}\label{sec:selecting}

We next show how to select inputs systematically. The following
lemma supplies $a+1$ fixed choices for every message. The bounded degree is essential for making the construction explicit:
it is independent of the eventual ambient dimension and field size, so
separated powers of a single field element will suffice. The count behind
the number $a+1$ of translations is given in
Section~\ref{sec:overview-evasion}. The proof implements it by weighted
monomial reduction, with an explicit degree bound.
\begin{lemma}[Translations]\label{lem:translations}
Let $\mathbf c\in \KK^P$ and $\tau_1,\ldots,\tau_a\in \KK^a$, and set
$\tau_0=0$. Put
\[
 Q=P+a^2,\qquad G=(J+1)^a,\qquad C=4(a+1)JG,\qquad
 D=2Q!\, C^{Q+a+1}.
\]
If $(\mathbf c,\tau_1,\ldots,\tau_a)$ is independent through degree
$D$ over $F$, then for every $y\in \KK^a$ there exists $0\le i\le a$
such that $(\mathbf c,y+\tau_i)$ is independent through degree $J$
over $F$.
\end{lemma}
\begin{proof}
Suppose otherwise. Write $x_i=y+\tau_i$. For every $i=0,\ldots,a$
there is a nonzero polynomial $f_i(U,X_i)$ over $F$ of total degree
at most $J$ with $f_i(\mathbf c,x_i)=0$. Here $U$ consists of $P$
indeterminates and each $X_i$ is a separate block of $a$
indeterminates. Each $f_i$ depends on its block, since no relation in
$U$ alone of that degree is possible.

We prove a relation on the $Q$ entries of
\[
            (U,X_1-X_0,\ldots,X_a-X_0)
\]
at all such simultaneous zeros where the leading coefficients
specified below are nonzero. Give the $\iota$th variable of every block
weight $(J+1)^{\iota-1}$ and the variables of $U$ weight zero.
Distinct block monomials in $f_i$ have distinct weights by base-$(J+1)$
expansion. Write its largest-weight term as
$A_i(U)X_i^{\alpha_i}$ with $\alpha_i\ne0$. The polynomial $A_i$
is nonzero of degree at most $J$, so $A_i(\mathbf c)\ne0$.

Substitute the displayed differences into all monomials of degree at
most $D$ in $Q$ variables. In each expanded term replace a factor
$X_i^{\alpha_i}$ using $f_i=0$, dividing by $A_i(U)$.
Each replacement lowers the total block weight along each resulting
term by at least one. The initial weight is at most $DG$. Thus all
terms reduce to ones with no block divisible by its specified leading
monomial. Multiply all reduced expressions by the same factor
$\prod_{i=0}^a A_i(U)^{DG}$. The entries are now polynomials, and
their degrees in $U$ are at most $D+(a+1)DGJ$. Indeed each division
replaces one factor of a leading coefficient in the common multiplier
by a coefficient of degree at most $J$.

There are at most $(CD)^P$ possible monomials in $U$ at this bound.
For each block the remaining monomials have exponents at most $DG$
and at least one exponent strictly smaller than the corresponding
entry of $\alpha_i$. Their number is at most
$J(DG+1)^{a-1}$ by summing over the deficient coordinate.
Consequently the dimension of the resulting polynomial space is at most
\[
 (CD)^P\big[J(DG+1)^{a-1}\big]^{a+1}
 \le C^{Q+a}D^{Q-1} < \binom{D+Q}{Q}.
\]
Here $P+(a-1)(a+1)=Q-1$ and $J\le C$. The last inequality uses
$D>Q! C^{Q+a}$. A nontrivial linear dependence over $F$ supplies a
nonzero polynomial in the original $Q$ variables of degree at most
$D$. Evaluating at the simultaneous zero and canceling the common
nonzero multiplier gives a relation on
$(\mathbf c,x_1-x_0,\ldots,x_a-x_0)=(\mathbf c,\tau_1,\ldots,\tau_a)$.
This is the desired contradiction.
\end{proof}

\subsection{Specialization, rate and running time}\label{sec:specialization}

We use the following field implementation, proved in Section~\ref{sec:field}.
\begin{lemma}[Extension field and basis]\label{lem:field}
Fix constants $0<\alpha_1<\alpha_2$, $\alpha_0\in\mathbb R$, and an integer $H\ge1$.
For every finite field $\F_q$ and all sufficiently large $N$ there is an
extension $\KK/\F_q$ of degree $m\in[\alpha_1N+\alpha_0,\alpha_2N]$ with an element
$\theta$ of degree greater than $H$, and a basis containing the powers
$1,\theta,\ldots,\theta^H$.
The field, basis and arithmetic needed for a bounded number of
operations on field elements can be implemented in deterministic
$\widetilde O_q(N)$ time for fixed $q$, in polynomial time when $q$ is
polynomial in $N$, and in near-linear time for a choice of powers of two
$q=\Theta(N)$.
\end{lemma}
Here the additive lower-end term may be any fixed constant; in the proof
below take $\alpha_1=(1-\eta)/a$, $\alpha_2=1/(a+b)$ and that constant to be $a$.

\begin{proof}[Proof of Theorem~\ref{thm:ses}]
Use the constants of Lemma~\ref{lem:translations} with $F=\F_q$.
Choose $m=[\KK:\F_q]$ satisfying
\begin{equation}\label{eq:taginterval}
      (1-\eta)N/a+a\le m\le N/(a+b).
\end{equation}
The interval has fixed relative slack for large $N$ by
\eqref{eq:choice}. We construct $\KK$ with an element $\theta$ of
degree greater than $(D+1)^Q$ over $\F_q$. Set entry $i+1$ of the
joint tuple $(\mathbf c,\tau_1,\ldots,\tau_a)$ to
$\theta^{(D+1)^i}$ for $0\le i<Q$. Monomials of total degree at
most $D$ give distinct exponents below $(D+1)^Q$ by base-$(D+1)$
expansion. This proves the independence hypothesis.

\paragraph{The encoding.}
For each component of $\KK^a$ reserve $a$ base-field coordinates
supporting the $a$ entries of the translations in this component.
These entries are distinct powers of $\theta$ with exponents at most
$(D+1)^{Q-1}$, so the basis of Lemma~\ref{lem:field} already contains
them. Fill the remaining $k=a(m-a)$ coordinates with the message
and the reserved ones with zeros, obtaining $y$. In order
$i=0,\ldots,a$, test $(\mathbf c,y+\tau_i)$ for independence
through degree $J$ by computing the rank of the matrix of its
monomials in base-field coordinates. Use the first successful input
$x=y+\tau_i$, which exists by Lemma~\ref{lem:translations}.
Transmit $(x,g(x))$ in base-field coordinates, padded with zeros to
length $N$. Placing the free coordinates first makes the encoding
systematic. They give the message directly, and re-encoding checks
membership. By \eqref{eq:taginterval}, $k\ge(1-\eta)N$.
Proposition~\ref{prop:forbid} applies to the selected points.
Intersecting a space with the unpadded coordinate space can only
decrease its dimension.

\paragraph{Implementation and running time.}
Lemma~\ref{lem:field} supplies the extension and power basis with the
properties used above. Each rank test has $m$ rows and
$\binom{J+P+a}{P+a}$ columns, a number of columns depending only on
$r,\eta$. Using the arithmetic bounds of Lemma~\ref{lem:field}, forming
the columns, elimination and graph evaluation have the claimed time
bounds. The field construction is given in Section~\ref{sec:field}.
\end{proof}

\subsection{The extension field}\label{sec:field}

\begin{proof}[Proof of Lemma~\ref{lem:field}]
Choose distinct odd primes
$p_1,p_2$ different from the characteristic from among $3,5,7$.
Choose a constant $e$ with $p_1p_2\mid q^e-1$, for instance
$e=(p_1-1)(p_2-1)$. Take $m=eh$ with $h=p_1^i p_2^j$ in the interval
$[\alpha_1N+\alpha_0,\alpha_2N]$ scaled by $1/e$. Such a choice exists for all
sufficiently large $N$. In fact $\log_{p_1}p_2$ is irrational, so a
finite initial segment of its multiples modulo one meets every arc
of any prescribed fixed positive length. Apply this to the logarithm
of the scaled interval and choose $i\ge0$ by integer translation.
Searching $i,j=O(\log N)$ suffices.

Let $\omega$ be primitive in $\F_{q^e}$ and take
$\KK=\F_{q^e}[Z]/(Z^h-\omega)$ with $\theta=Z\bmod (Z^h-\omega)$.
For irreducibility put $Q_0=q^e$. If a root belongs to $\F_{Q_0^f}$,
its multiplicative order has $p$-adic valuation
$\nu_p(Q_0-1)+\nu_p(h)$ for each $p=p_1,p_2$. For odd $p\mid Q_0-1$
the binomial expansion gives
$\nu_p(Q_0^f-1)=\nu_p(Q_0-1)+\nu_p(f)$, by taking steps of exponent
$p$ and exponents prime to $p$. Hence $h\mid f$. This proves
irreducibility. In particular $[\F_q(\theta):\F_q]\ge h$, and
$h>H$ for sufficiently large $N$. Use the power basis over
$\F_{q^e}$ and a basis containing $1$ for $\F_{q^e}$ over $\F_q$.

\paragraph{Running time.}
For fixed $q$ the constant extension and primitive element cost
constant time. For growing $q$, exhaustive search in degree $e$
and testing orders by powering cost $\operatorname{poly}(q)$
operations with absolute exponent. In the fast growing-field option
take $q=2^j$ with $4\mid j$, so $15\mid q-1$ and $e=1$ suffices.
We may use the smallest such $q$ above any fixed multiple of $N$.
Searching binary irreducibles and a primitive element takes
$\widetilde O(q)$ time as in Lemma~\ref{lem:frsfast}. Arithmetic
modulo the binomial takes $\widetilde O(m)$ time by fast polynomial
multiplication in these fields and for fixed $q$.
\end{proof}

\section{Sharp intersection bounds: a converse}\label{sec:converse}

This appendix establishes the converse and deduces that the leading
constant of Theorem~\ref{thm:ses} is optimal
(Corollary~\ref{cor:asymptotic}). Neither result is needed in the proof of
the list-recovery theorem.
We count tuples with prescribed common linear combinations, using a
coefficient matrix that controls the dimension cost of every subset of
a tuple. Repeated translations and a quotient reduce the general case to
a density parameter bounded away from zero.

\begin{theorem}[Converse]\label{thm:converse}
Fix $0<\eta<1$ and let $d=\max\{0,\lceil\log(1/(4\eta))\rceil\}$, the least
nonnegative integer such that $2^d\eta\ge1/4$. Let $t>d$ be an integer and put $w=t-d$.
For every sufficiently large $N$, every finite field $\F_q$, and every
$A\subseteq\F_q^N$ of size at least $q^{(1-\eta)N}$, the following holds:
for each integer $1\le h\le w$ there exists a linear $t$-space $W$ with
\[
 |A\cap W|>\frac{w-h}{\eta+2^{-d}/h}.
\]
In particular, some linear $t$-space $W$ satisfies
$|A\cap W|\ge(w-6\sqrt w)/\eta$.
\end{theorem}

\subsection{Proof overview: tuples with common sums}\label{sec:overview-converse}

We want to show that every set $A\subseteq\F_q^N$ of size $q^{(1-\eta)N}$
has about $t/\eta$ points on some $t$-dimensional linear subspace. The
principle is to accumulate many new points while spending as few new
dimensions as possible, even when the configurations used to do so overlap.

\paragraph{Constant density loss.}
Suppose first that $B\subseteq\F_q^{N'}$ has size $q^{(1-\beta)N'}$ for
a constant $0<\beta<1$. Set $k=\lceil(1-\beta)h\rceil-1$ and take a
$k\times h$ matrix $H$ of full row rank over $\F_q$. There are about
$q^{(1-\beta)hN'}$ ordered $h$-tuples of distinct points of $B$, but only
$q^{kN'}$ possible values for the $k$ linear combinations given by the
rows of $H$. An unbounded number of tuples therefore have the same sums.
Once these sums lie in a subspace, a tuple disjoint from the preceding
tuples contributes $h$ new points and at most $h-k\approx\beta h$ new
dimensions, giving about $1/\beta$ points per dimension. The tuples may
overlap. A tuple may contribute new points only in a subset $S$ of its $h$
slots, and it should then contribute at most about $\beta|S|$ new
dimensions. This holds if every set $S$ of columns of $H$ has rank at least
$(k/h)|S|$, and Lemma~\ref{lem:balanced-columns} constructs such balanced
matrices over every field. The outcome, Lemma~\ref{lem:common-sums}, is a
$w$-space with more than $(w-h)/(\beta+1/h)$ points of $B$.

\paragraph{Small $\eta$.}
The error term $1/h$ is harmless only when $h$ is much larger than
$1/\beta$, and $h$ is at most the dimension. For small $\eta$ we therefore
first increase the density loss. Replacing a set $C$ by $C\cap(C-v)$ for a
suitable vector $v$ squares the density up to a factor of two, and every
point of the new set has its translate by $v$ in the old set. After
$d\approx\log(1/(4\eta))$ such steps the density loss is
$\beta=2^d\eta\ge1/4$, and every point $x$ of the final set carries a whole
cube $x+\sum_j e_jv_j$, $e\in\{0,1\}^d$, inside $A$. Applying the constant
case in the quotient by $\spn\{v_1,\ldots,v_d\}$ and pulling back
multiplies the number of points by $2^d$ and adds only $d$ dimensions. This
gives Theorem~\ref{thm:converse}. The $d$ dimensions spent on the cube are
the reason for the hypothesis $\log(1/\eta)=o(t)$ in the asymptotic
statement.

\subsection{Proof of the converse}

Throughout the proof, $d$, $w$ and $h$ are as in Theorem~\ref{thm:converse}.

We begin with the balanced matrices of the overview.

\begin{lemma}[Balanced matrices]\label{lem:balanced-columns}
For any $0\le k\le h$ with $h\ge1$, there is a $k\times h$ matrix
$H$ of row rank $k$ over $\F_q$ such that
\[
      \rk H_S\ge(k/h)|S|\qquad(S\subseteq[h]),
\]
where $H_S$ is the submatrix with column set $S$.
\end{lemma}
\begin{proof}
Induct on $h$. The ranks zero and $h$ are immediate. For
$1\le k\le h/2$, concatenate $I_k$ with the matrix of rank $k$
and length $h-k$ from induction. If $S$ meets the two blocks in
$s_1,s_2$ columns, its rank is at least the maximum of $s_1$ and
$ks_2/(h-k)$. Their weighted mean with weights $k/h,(h-k)/h$ is
the desired bound. This proves the low-rank case at the current
length. For $h/2<k<h$, take the matrix $G$ just constructed of
rank $h-k$ at length $h$ and use a basis of its kernel for the rows
of $H$. Projection of that kernel onto $S$ has dimension
$|S|-(h-k)+\rk G_{[h]\setminus S}$ by rank-nullity. The lower bound
for $G$ finishes the proof.
\end{proof}

\begin{lemma}[Tuples with common sums]\label{lem:common-sums}
Fix $0<\beta<1$, a constant $c\ge0$, and integers $1\le h\le w$.
For all sufficiently large $N'$, any
$B\subseteq\F_q^{N'}$ with $|B|\ge q^{(1-\beta)N'-c}$ has a linear
$w$-space containing more than $(w-h)/(\beta+1/h)$ points of $B$.
\end{lemma}
\begin{proof}
Let $k=\lceil(1-\beta)h\rceil-1$ and $\delta=1-k/h$, so that
$\beta<\delta\le\beta+1/h$. Use the matrix $H$ from
Lemma~\ref{lem:balanced-columns}. Map each ordered $h$-tuple of
distinct points of $B$ to the $k$ vectors obtained by taking the
linear combinations given by the rows of $H$. There are at least
$(|B|/2)^h$ tuples for large $N'$ and at most $q^{N'k}$ possible images.
Since $(1-\beta)h>k$, some fiber has size tending to infinity,
uniformly in $q$. The union of points appearing in this fiber also
has size tending to infinity, as $m$ points support at most $m^h$
tuples.

Start with the span of the $k$ common sums. Process tuples from the
fiber one at a time, adjoining their points to the span and recording
the distinct points encountered. If the new points of a tuple occur
in slots $S$, then modulo the previous span they satisfy the homogeneous
relations given by $H_S$. Thus they increase the dimension by at most
\[
         |S|-\rk H_S\le\delta|S|\le h-k .
\]
In particular, writing $V$ for the current span, the following invariant
holds after recording $m$ distinct points:
\[
                 \dim V\le k+\delta m.
\]
Stop the first time $m>(w-h)/\delta$, which is
possible by the size of the union. Immediately before this step the
dimension was at most $k+w-h$, and the last step adds at most $h-k$.
Extend the resulting span to a $w$-space. It contains all recorded
points, proving the claim.
\end{proof}

\begin{proof}[Proof of Theorem~\ref{thm:converse}]
Set $C_0=A$, and inductively choose independent vectors
$v_1,\ldots,v_d$ with
\[
 C_{j+1}=C_j\cap(C_j-v_{j+1}),\qquad
 \frac{|C_j|}{q^N}\ge 2^{-(2^j-1)}q^{-2^j\eta N}
 \quad(0\le j\le d).
\]
For a uniform translation the expected new density equals the square
of the old density. The contribution of translations in the span of
the previous vectors is at most $q^{j-N}$. If $d>0$ then
$2^d\eta<1/2$, so for sufficiently large $N$ this contribution is
less than half the square of the displayed lower bound at each step
$j<d$. This proves the induction. Every $x\in C_d$ satisfies
\[
   x+\sum_{j=1}^d e_j v_j\in A
   \qquad\text{for all }(e_1,\ldots,e_d)\in\{0,1\}^d .
\]

Project $C_d$ to the quotient by $V=\spn\{v_1,\ldots,v_d\}$.
With $\beta=2^d\eta\in[1/4,1)$ the image has size at least
\[
   q^{-d}|C_d|\ge q^{(1-\beta)(N-d)-(d+2^d)} .
\]
Apply Lemma~\ref{lem:common-sums} at dimension $w=t-d$ in the
quotient. The inverse image of its $w$-space is a linear $t$-space.
Each counted coset contributes $2^d$ distinct points of $A$ by the
displayed translate property and independence of the $v_j$. This
gives the claimed bound. The loss from $h$ initial dimensions is balanced
against the loss from $1/h$ in the denominator by taking
$h=\lceil\sqrt w\rceil$. For this choice, use
$1/(1+x)\ge1-x$ and $2^{-d}/\eta\le4$ to obtain the final estimate.
\end{proof}

\begin{corollary}[Sharp leading constant]\label{cor:asymptotic}
Let $t\to\infty$ with $\log(1/\eta)=o(t)$ and take $N$ sufficiently
large for each $t,\eta$. Uniformly over finite fields,
\[
 \min_{\substack{A\subseteq\F_q^N\\ |A|\ge q^{(1-\eta)N}}}
 \ \max_{\substack{W\le\F_q^N\\ \dim W=t}} |A\cap W|
       =(1+o(1))\frac{t}{\eta}.
\]
The same holds with the maximum over affine $t$-flats.
\end{corollary}
\begin{proof}
Theorem~\ref{thm:converse} applies to both maxima since $d=o(t)$.
The upper bounds follow from Theorem~\ref{thm:ses} with $r=t+1$,
using the fact that every affine $t$-flat lies in a linear space of
dimension at most $t+1$.
\end{proof}

\section{Benchmarks: random codes and the alphabet size}\label{sec:benchmarks}

The random-code benchmark of the introduction holds even in average radius
(see also~\cite{RYZ} for a related random coding argument). We also record
the lower bound on the alphabet size that is quoted there. Neither
statement is used in the proofs.

\begin{proposition}[Random codes]\label{prop:random}
Let $0<R<R+\varepsilon<1$ and $\ell\ge1$, and put
$Q_0=\lceil(2\ell)^{2/\varepsilon}\rceil$ and
$L=\lceil4\ell/\varepsilon\rceil-1$. For all sufficiently large $n$,
a uniformly random subset of $[Q_0]^n$ of size $\lceil Q_0^{Rn}\rceil$ has,
with probability $1-o(1)$, the following property: for any lists of size at
most $\ell$, every $L+1$ distinct codewords have mean agreement below
$R+\varepsilon$. In particular the code is
$(1-R-\varepsilon,\ell,L)$-list recoverable.
\end{proposition}
\begin{proof}
Let $M_0=\lceil Q_0^{Rn}\rceil$ and $L'=L+1=\lceil4\ell/\varepsilon\rceil$,
and choose a uniform $M_0$-subset of $[Q_0]^n$. A violation consists of lists
of size $\ell$ and an ordered $L'$-tuple of distinct codewords with at least
$(R+\varepsilon)nL'$ hits in total. There are at most $Q_0^{n\ell}$ choices
of lists and $2^{nL'}$ choices of the hit positions of the tuple. For each
choice with at least $(R+\varepsilon)nL'$ hits there are at most
$Q_0^{nL'}(\ell/Q_0)^{(R+\varepsilon)nL'}$ tuples of words, since each hit
leaves at most $\ell$ choices for a symbol. Sampling without replacement,
the probability that a specified tuple of distinct words lies in the code is
\[
 \prod_{j=0}^{L'-1}\frac{M_0-j}{Q_0^n-j}\le (M_0/Q_0^n)^{L'} .
\]
Thus the expected number of violations is at most
\[
 Q_0^{n\ell}M_0^{L'}2^{nL'}(\ell/Q_0)^{(R+\varepsilon)nL'}
 \le 2^{L'} Q_0^{n(\ell-L'\varepsilon/2)}=o(1),
\]
where we used $M_0\le2Q_0^{Rn}$ and $2\ell\le Q_0^{\varepsilon/2}$. With
probability $1-o(1)$ there is no violation, which is the claim.
\end{proof}

\begin{proposition}[Alphabet size]\label{prop:alphabet-lower}
Let $0<R<u\le1$, put $\varepsilon=u-R$, and let $\ell\ge2$ and $L\ge1$ be
integers. Let $\mathcal C\subseteq\Sigma^n$ be a code of rate at least $R$
that is $(1-u,\ell,L)$-list recoverable, where $n>(\log L)/R$. Then
\[
 \log|\Sigma|\ \ge\ \frac{un\log\ell-\log L}{\varepsilon n+1}.
\]
In particular $\log|\Sigma|\ge(u/\varepsilon)\log\ell-o(1)$ as $n\to\infty$
for fixed $R$, $u$, $\ell$ and $L$.
\end{proposition}
\begin{proof}
Put $h=\lceil un\rceil$. If $|\Sigma|<\ell$, the lists $S_i=\Sigma$ contain
every codeword, so $|\mathcal C|\le L$. As
$|\mathcal C|\ge|\Sigma|^{Rn}\ge2^{Rn}$, this contradicts $n>(\log L)/R$.
Hence $|\Sigma|\ge\ell$. Choose the lists $S_1,\ldots,S_h$ independently
and uniformly among the $\ell$-subsets of $\Sigma$, and let the remaining
lists be empty. A given codeword lies in its lists at all of the first $h$
positions with probability $(\ell/|\Sigma|)^h$, and it then has agreement
at least $u$. For every choice of the lists at most $L$ codewords have this
agreement, so
\[
 |\Sigma|^{Rn}(\ell/|\Sigma|)^{h}\le|\mathcal C|\,(\ell/|\Sigma|)^{h}\le L .
\]
Since $un\le h\le un+1$, it follows that
$|\Sigma|^{\varepsilon n+1}\ge|\Sigma|^{h-Rn}\ge\ell^{h}/L\ge\ell^{un}/L$.
\end{proof}

\section{Deterministic near-linear-time list recovery}\label{sec:fast}

We give the algorithmic ingredients used for the high-rate codes of
Section~\ref{sec:highrate}. The notation of this appendix is local: $s$ denotes
a folding parameter, $g$ and $\zeta$ denote gaps, and $q$ is a field size
that grows with the length.
All parameters other than the length and the indicated field sizes are
fixed in the running-time bounds. We write $\widetilde O(n)$ for
$n(\log(2n))^{O(1)}$ bit operations, allowing the constant and the
logarithmic exponent to depend on those fixed parameters. We use standard
quasilinear polynomial multiplication and multipoint evaluation.
For example, a product tree for the linear factors and a downward pass
of remainders give the latter, including at repeated points. Over binary
extensions of logarithmic degree one can multiply polynomials by packing
their bivariate binary coefficient arrays into integers with enough
spacing to separate exponents and avoid carries, then reducing the
coefficients in the field.

\subsection{Fast folded Reed--Solomon recovery}
\begin{lemma}[Fast folded Reed--Solomon recovery]\label{lem:frsfast}
Fix an input bound $\ell\ge 1$ and gap $0<g<1$. Let
$s\ge 64\ell/g^2$ be a fixed integer. Let $q$ be a power of two with
$sn<q\le n(\log(2n))^{O(1)}$, and let $\gamma$ be primitive in $\F_q$.
Evaluate degree-$<k$ polynomials at the first $sn$ powers of $\gamma$,
starting with $1$, and group consecutive evaluations into $n$ symbols
of length $s$. Write $R_0=k/(sn)$, with $1\le k\le sn$.
All messages of agreement at least $R_0+g$ with lists of size at most
$\ell$ can be found deterministically in time $\widetilde O(n)$.
Their number is bounded in terms of $\ell,g$ alone. Construction,
encoding, and inversion on the image also take $\widetilde O(n)$ time.
\end{lemma}

\begin{proof}
We use the linear interpolation method of Guruswami and Wang~\cite{GW}
with fast polynomial arithmetic, as formulated for list recovery
in~\cite[Theorem~4.1]{GG}. See also~\cite{GHKS} and, for the fast
functional-equation solver,~\cite[Theorem~1.7]{GHKSdec}.
We give details to make the
field and determinism requirements explicit. Assume $R_0+g\le 1$.
There are three steps: construct a low-degree interpolation identity,
solve it as an affine space of bounded dimension, and prune that space
without enumerating all its points over the growing field.

\paragraph{Claim 1 (fast interpolation).}
Put $\mu=\lceil 4\ell/g\rceil$ and $w=s-\mu+1$.
For $0\le i<n$, $y\in S_i$, and $0\le j<w$, impose
\[
 A_0(z)+\sum_{a=0}^{\mu-1}A_{a+1}(z)y_{j+a}=0,
 \qquad z=\gamma^{is+j}.
\]
Here symbols are indexed from zero. There are $M\le n\ell w$
constraints. We seek a nonzero row $A$ of $\mu+1$ polynomials of degree
at most $\lfloor M/(\mu+1)\rfloor$.

Start with the identity matrix of polynomial rows $B_i$. For a constraint
of the form $B(z)v=0$ on a row, compute $c_i=B_i(z)v$.
If all $c_i$ vanish, do nothing. Otherwise select a minimum-degree
row $p$ with $c_p\ne 0$, breaking ties by index. Subtract
$(c_i/c_p)B_p$ from each other row $i$, then multiply row $p$ by
$X-z$. All rows satisfy the processed constraints. Their leading
coefficient vectors remain independent. Indeed, only rows tied in
degree with the pivot can have their leading vectors modified, by
elementary row operations. The pivot retains its leading vector and
gains one degree. Thus the sum of row degrees never exceeds $M$, giving
the required row.

For a general treatment of fast interpolation bases,
see~\cite[Section~3]{JNSV}. Here a recursive call takes the initial
row degrees and a sequence of pairs $(z,v)$, and returns the polynomial
matrix of row operations and the new degrees. A leaf performs the above
update using the supplied degree information and the entries of $v$,
which represent the evaluations of the current rows against the constraint.
For a split into two halves, first find the left transformation $U$,
then replace each right-hand column $v$ by $U(z)v$ and process the
right half with the new degrees. Return the right transformation times
$U$. This reproduces the sequential updates exactly. Matrix entries
have degree at most the number of constraints in the call, so multipoint
evaluation and multiplication cost quasilinear time per recursion level.

\paragraph{Claim 2 (fast affine-space recovery).}
Every qualifying message polynomial $p$ satisfies
\[
 A_0(X)+\sum_{a=0}^{\mu-1}A_{a+1}(X)p(\gamma^aX)=0.
\]
Indeed, there are at least $(R_0+g)nw$ distinct roots, and the degree
divided by $nw$ is at most $\ell/(\mu+1)+R_0s/w<R_0+g$,
since $(\mu-1)/s\le g/16$.
If every $A_{a+1}$ vanishes the answer is empty.
Otherwise take the least exponent occurring in those polynomials.
If $A_0$ has a lower nonzero coefficient, there is no solution.
Divide the identity by the corresponding common power of $X$, retaining
the notation $A_i$. In equation $j$ for the coefficient of $X^j$,
$0\le j<k$, the diagonal coefficient on $[X^j]p$ is
\[
 \sum_{a=0}^{\mu-1} A_{a+1}(0)\gamma^{aj}.
\]
This vanishes at most $\mu-1$ times. At each such index introduce a free
parameter, temporarily ignoring that equation. At other indices solve
for the coefficient as an affine function of the parameters.

These triangular substitutions take quasilinear time by dividing the
indices into consecutive halves. After solving the first half, add its
contributions to the residual equations of the second half by convolution
with the $A_{a+1}$, separately for each parameter and the constant term.
Explicitly, at an interval $[j_0,j_1)$ with midpoint $m$, multiply
$\sum_{j=j_0}^{m-1}\gamma^{aj}([X^j]p)X^{j-j_0}$ by
$A_{a+1}\bmod X^{j_1-j_0}$ and use degrees $m-j_0$ through $j_1-j_0-1$.
Every strictly lower triangular contribution is processed at exactly
one split. Substitution into the full identity, followed by elimination
on the constant number of parameters, imposes all outstanding equations
in quasilinear time. The result is empty or an affine space of
dimension at most $\mu-1$.

\paragraph{Claim 3 (deterministic pruning).}
We adapt the intersection procedure of~\cite[Section~3]{AHS}
to prune an affine space of fixed dimension.
First, given $m$ nonempty affine flats of dimension at most $h$, counted
with multiplicity, and $0<\tau\le 1$, we can cover every point lying in
at least $\tau m$ of them by a bounded number of flats, each contained
in one of the inputs. Here $m>0$, the bound depends only on $h,\tau$,
and the ambient dimension is fixed. If $m<4/\tau$, output all inputs.
Otherwise output all flats of multiplicity at least $\tau m/4$ and delete
their occurrences. Sort the others by canonical row-reduced descriptions
and distribute them cyclically among $P=\lceil\tau m/4\rceil$ buckets.
No bucket has a repeated flat and each has at most $\lceil4/\tau\rceil$
members. Form all nonempty pair intersections within each bucket.
Their dimension is at most $h-1$ and their total count $m'$ is at most
$m\lceil4/\tau\rceil$. A required point still uncovered lies in at least
$\tau m-P\ge \tau m/2$ such intersections, since $j$ occurrences in a
bucket give $\binom j2\ge j-1$ pairs. If $m'>0$ recurse with threshold
$\tau/(2\lceil4/\tau\rceil)$. For $h=0$ all intersections are empty.
The work is quasilinear in the input count.

In parameter space impose the affine constraints $\varphi_i(p)=y$ for
$y\in S_i$, where $\varphi_i$ denotes evaluation on the $i$th block. Their descriptions
are computed by evaluating the affine basis. At a positive-dimensional
current flat $B$, discard empty intersections and constraints containing
all of $B$. There are at most $R_0 n$ of the latter since two distinct
polynomials in $B$ agree on fewer than $k/s$ blocks. Every qualifying
point therefore lies in at least $gn$ remaining proper subflats, out of
at most $\ell n$. Stop if none remain. Otherwise apply the covering
procedure with $\tau=g/\ell$ and recurse on its outputs, each time
using the original constraints. Dimension strictly decreases. Test
the resulting points and remove repetitions. This proves both the time
and the output bound.

Finally, field construction can use exhaustive search through the
$q=\widetilde O(n)$ candidate monic binary polynomials of the required degree,
with irreducibility tested by successive Frobenius powers and gcds.
Factor $q-1$ by trial division and test candidate primitive elements
by powering. Encoding and inversion use fast evaluation and interpolation
at distinct points. These costs are all $\widetilde O(n)$.
\end{proof}

\subsection{High-rate codes over fixed binary packets}
\begin{lemma}[High rate over fixed binary packets]\label{lem:high}
For every positive integer $H$ and $0<\zeta<1/4$, there exists
$b_0(H,\zeta)=O(H/\zeta^2)$ such that for every fixed $b\ge b_0(H,\zeta)$ and
all sufficiently large $n$ there is an injective binary linear encoder
into $(\F_2^b)^n$ with rate at least $1-\zeta$ and relative distance
at least $c\zeta^3$, for an absolute $c>0$. It admits deterministic
construction, encoding, inversion on the image and list recovery from
a $c\zeta^3$ fraction of errors with input bound $H$ in time $\widetilde O(n)$.
The output size is constant for fixed parameters.
\end{lemma}

\begin{proof}
Put $\chi=\zeta/16$. We concatenate three codes, each with relative
distance at least $\chi/2$, list-recovery radius $\chi/2$ and rate at
least $1-3\chi$. The innermost code uses exhaustive search on a block
of $O(\log\log n)$ bits. The other two are folded Reed--Solomon codes,
following the concatenation in~\cite[Corollaries~6.5--6.6 and Remark~6.7]{KRSW}.
The long folded code has packet width $\Theta(\log n)$ bits. Each of
its packets is the input of a middle folded code whose packets have
width $\Theta(\log\log n)$ bits. These in turn are encoded by the small
binary inner code into packets of the prescribed fixed width $b$.
Decoding proceeds in the reverse order, from the finite inner lists to
the middle lists and then to the long code. The two intermediate scales
allow exhaustive search only at the smallest scale while keeping the
overall cost near-linear.

\paragraph{Innermost code.}
Let $r_0=\lceil4H/\chi\rceil$ and $b\ge4r_0/\chi$.
For a growing binary input dimension $k_0$ take
$d=\lceil k_0/((1-2\chi)b)\rceil$. By Lemma~\ref{lem:randommaps} with
$\beta=1-\chi$ and $\gamma=\chi$, for large $k_0$ there exist $d$ binary
linear maps $\F_2^{k_0}\to\F_2^b$ with loss at most $1-\chi$ through rank
$r_0$; this is a direct version of the random subspace-design argument
of~\cite[Theorem~4.1]{BCDZdesign}.
Exhaustive search and verification cost $2^{O(k_0^2)}$ for fixed parameters.
The loss through rank one gives relative distance at least $\chi$. By
Lemma~\ref{lem:hits}, the messages of all words of agreement at least
$1-\chi/2$ with lists of size $H$ span a space of dimension less than
$r_0$, so at most $H_1=2^{r_0}$ of them are found by enumeration.

\paragraph{The two larger codes.}
Choose a fixed middle folding $s_M$ for input $H_1$ and gap $\chi/2$
in Lemma~\ref{lem:frsfast}. Let $H_2$ bound its output. Choose a long
folding $s_L$ for input $H_2$ and the same gap. Define
\[
 a=\lceil\log(s_L n+1)\rceil,\qquad
 f=\lceil\log(4s_Ms_La+1)\rceil,\qquad
 m=\left\lceil\frac{s_La}{(1-2\chi)s_Mf}\right\rceil .
\]
Use a middle code of length $m$ over $\F_{2^f}$ with folding $s_M$
and polynomial dimension $\lceil s_La/f\rceil$. Restrict its input
to $s_La$ bits by zero padding in a binary basis, so that it accepts
one folded symbol of the long code. Take $k_0=s_Mf$ in the innermost code.
Use a long code of length $p=\lfloor n/(md)\rfloor$ over
$\F_{2^a}$ with folding $s_L$ and dimension
$\lceil(1-2\chi)p s_L\rceil$. Both fields have more nonzero elements than
the number of evaluation points, and their sizes are at most the respective
lengths times a polylogarithmic factor, so Lemma~\ref{lem:frsfast} applies
to both codes. For large $n$ both ambient folded rates
are at most $1-\chi$, and the rates after any input padding are at least
$1-3\chi$. Their distances are at least $\chi$ by the polynomial root bound.
The innermost rate is at least $1-3\chi$ as well.

Append $n-pmd=O(\log n)$ zero packets. The rate is at least
$(1-3\chi)^3 pmd/n\ge1-\zeta$ for large $n$. Distances multiply
before padding. For list recovery, concatenate the algorithms from
inside out, retaining only valid messages of each component. In a
two-code concatenation, if at most a fraction $v_1v_2$ of the positions
fail to agree, then at most a fraction $v_2$ of the inner blocks have
error fraction above $v_1$. This proves recovery at radius $(\chi/2)^3$
before padding. After padding both claimed bounds hold with
$c=1/(2\cdot32^3)$, by ignoring appended positions during decoding
and testing the final candidates on all $n$ positions.
All encoders and input embeddings are binary linear.
The innermost search costs $2^{O((\log\log n)^2)}=n^{o(1)}$ once,
and each innermost enumeration takes only $(\log n)^{O(1)}$ time.
The other two levels have total quasilinear cost by the preceding lemma.
\end{proof}

\end{document}